\documentclass[%
 reprint,
superscriptaddress,
 amsmath,amssymb,longbibliography,
 aps,
 prl,
]{revtex4-2}
\pdfoutput=1
\usepackage[normalem]{ulem}
\usepackage{hyperref}
\usepackage{graphicx}
\usepackage{bm}
\usepackage{color}
\usepackage{dsfont}
\usepackage{physics}
\usepackage{booktabs}
\usepackage{pifont}
\usepackage[T1]{fontenc}
\usepackage{enumitem}

\makeatletter
\AtBeginDocument{\let\LS@rot\@undefined}
\makeatother

\definecolor{purple}{RGB}{147,94,223}
\definecolor{limegreen}{rgb}{0.2, 0.8, 0.2}
\definecolor{orange}{rgb}{1.0, 0.5, 0.0}

\definecolor{emerald}{rgb}{0.31, 0.78, 0.47}
\definecolor{blue(ncs)}{rgb}{0.0, 0.53, 0.74}

\hypersetup{
     colorlinks=true,
     linkcolor=magenta,
     filecolor=blue,
     citecolor=emerald,      
     urlcolor =blue(ncs),
}

\newcommand{\kv}{{\bf k}}

\newcommand{\rv}{{\bf r}}

\newcommand{\N}{\mathbf{N}}
\newcommand{\M}{\mathbf{M}}
\newcommand{\zhat}{\hat{\mathbf{z}}}
\newcommand{\rhohat}{\hat{\bm{\rho}}}
\newcommand{\psihat}{\hat{\bm{\psi}}}
\newcommand{\Nhat}{\hat{\mathbf{N}}}

\begin{document}
\title{Ubiquitous domain-wall magnetization in altermagnets}

\author{Jannik Gondolf}
\affiliation{Niels Bohr Institute, University of Copenhagen, DK-2100 Copenhagen, Denmark} 

\author{Mercè Roig}
\affiliation{Department of Physics, University of Wisconsin–Milwaukee, Milwaukee, Wisconsin 53201, USA} 

\author{Andreas Kreisel}
\affiliation{Niels Bohr Institute, University of Copenhagen, DK-2100 Copenhagen, Denmark} 
\affiliation{Department of Physics and Astronomy, Uppsala University, Box 524, 751 20 Uppsala, Sweden}

\author{Daniel F. Agterberg}
\affiliation{Department of Physics, University of Wisconsin–Milwaukee, Milwaukee, Wisconsin 53201, USA} 

\author{Brian M. Andersen}
\affiliation{Niels Bohr Institute, University of Copenhagen, DK-2100 Copenhagen, Denmark} 

\begin{abstract}
Altermagnets unite the vanishing net magnetization of antiferromagnets with the spin-split bands of ferromagnets.
Their compensation is protected by a crystal symmetry that maps one magnetic sublattice onto the other. Domain walls break this symmetry locally, so the compensation need not hold there. Combining self-consistent microscopic calculations with a Ginzburg--Landau theory without fit parameters, we show that domain walls in $d$-wave altermagnets ubiquitously carry a net magnetic moment.
At (100) walls, a nonrelativistic coupling to gradients of the N\'eel vector gives a moment in its rotation plane.
At (110) walls, this coupling vanishes by symmetry. Instead, the moment is normal to that plane and of relativistic origin.
A spin-orbit-enabled quasi-symmetry forbids such a moment in the uniform state, but at the wall it is generated by a coupling to the $p$-wave-like order of the rotating N\'eel vector.
Domain walls act as magnetized lines in an otherwise compensated magnet, offering a route to detecting and controlling altermagnetic domains.
\end{abstract}

\maketitle

\textit{Introduction---}
Altermagnetism has been established as a third form of collinear magnetic order, complementing ferromagnetism (FM) and antiferromagnetism (AFM)~\cite{Smejkal2022Sep,Smejkal2022Dec,Gonzalez-Hernandez2021Mar,Hayami2019Nov}.
In an altermagnet (AM) the two magnetic sublattices are related not by translation or inversion, but by a rotation or mirror operation combined with time reversal.
This symmetry compensates the magnetization, while the electronic bands acquire a nonrelativistic, momentum-dependent spin splitting with $d$-, $g$-, or $i$-wave form factor.
Higher-order spatial multipoles of the spin density serve as secondary order parameters distinguishing AM from conventional AFM~\cite{McClarty2024Apr,Bhowal2024Feb,Roig2024Oct}.
The same sublattice symmetry allows effects forbidden in conventional AFMs, such as a crystal anomalous Hall effect (AHE)~\cite{Smejkal2020Jun,Smejkal2022Jun,GonzalezBetancourt2023Jan,Osin2025Nov,Attias2024Sep,Takahashi2025May,Benny2026Feb,Fakhredine2023Sep}, the spin-splitter effect and the generation of spin currents without a net moment~\cite{Gonzalez-Hernandez2021Mar,Shao2021Dec}, as well as piezomagnetism and magneto-optical responses~\cite{Ma2021May,Radhakrishnan2026Feb,Xu2025Aug}.
Combining the fast dynamics, absent stray fields and field robustness of an AFM with the exchange-generated spin-split bands of a FM, AMs are attractive for spintronics~\cite{Ma2021May,Shao2021Dec,Bai2024Dec,Song2025Jun}.

These effects are, however, properties of a \textit{single} domain and average out over length scales larger than the typical domain size, so that they are progressively diluted, or entirely lost, in multi-domain samples.
Domain walls (DW) are therefore an intrinsic part of AM phenomenology. Real-space imaging has begun to resolve AM domains and their boundaries directly~\cite{Amin2024,Gu_Realspace_2026,Mu2026Apr,Fu2025Dec,Wang2025Dec,Yang2026Mar}.
At the same time it has become clear that spatially textured AMs are of considerable interest in their own right.
Smoothly varying AM textures generate emergent electromagnetic fields and quantum-geometric effects with no analog in FM or AFM, including texture-encoded emergent Zeeman fields and a spin-dependent electron lensing effect~\cite{Schrade2026Feb,Maiani_emergent2026}.
Proximity-coupled to a conventional superconductor, DWs host spatially separated spin-triplet hotspots and support supercurrent-induced quadrupolar torques~\cite{Dar2026Jul}.
Magnon eigenmodes bind to AM DWs in a strongly orientation-dependent fashion, with additional gapped bound states and lifted chirality degeneracy for walls along the directions of maximal AM splitting~\cite{Peschanska2026Jun,Kravchuk2025Apr,Zeng2026}.
Domain walls can even activate responses that symmetry forbids in the bulk, such as the AHE and orbital magnetization of pure AMs~\cite{Sorn2025Dec}. %
Spin textures break the symmetry that enforces the AM compensation and, most consequentially, allow walls to be magnetized and seen by magnetometry.

Ginzburg--Landau (GL) theory has shown that, unlike in an AFM, the magnetization of an AM couples to gradients of the N\'eel order already in the nonrelativistic limit.
As a result, $180^\circ$ walls carry a magnetization, which makes them responsive to inhomogeneous magnetic fields and visible to magnetic force microscopy~\cite{Gomonay2024}.
In the easy-axis $g$-wave AM CrSb the wall magnetization depends on the wall orientation~\cite{Kravchuk2025Apr}.
While the origin of AM spin splitting is exchange physics, the domain walls of an AM owe their finite width to the easy axis of the N\'eel vector, which is, in turn, set by spin-orbit coupling (SOC).
The uniform FM moment of an AM is constrained by a spin-orbit-enabled quasi-symmetry, which accounts for why it is negligible in some materials and sizable in others~\cite{Roig2025Jul}.
Open questions are which relativistic contributions add to the exchange-driven wall magnetization, whether they magnetize walls of every orientation, and how the net moment of a wall scales with the SOC.

\begin{figure}
    \centering
    \includegraphics[width=1.0\linewidth]{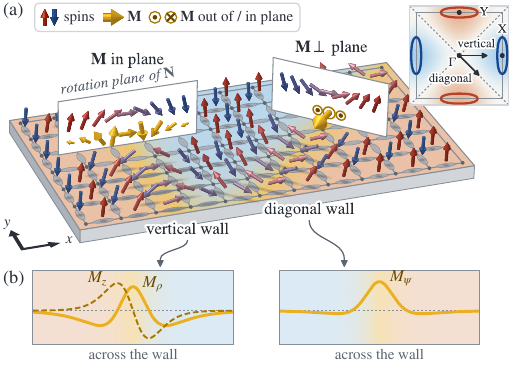}
    \caption{(a) Schematic of AM $180^\circ$ domain walls between $+\N$ (red) and $-\N$ (blue) domains. The cards show how the N\'eel vector rotates across each wall and yellow marks the induced ferromagnetic moments. Inset: Spin-polarized Fermi surface and wall directions. (b) Profiles of the induced magnetization across the vertical and diagonal domain walls.}
    \label{fig:dw-schematic}
\end{figure}

In this work we address these questions by combining a microscopically motivated symmetry-based GL analysis with self-consistent calculations for a $d$-wave AM~\cite{Roig2024Oct,Brekke2023Dec,Antonenko2025Mar,Gondolf2025May,Kaushal2025Oct,Durrnagel2025Jul,Huo2026Jan,Wang2026Apr,Wu2025Oct}.
The N\'eel vector rotates across vertical (100) and diagonal (110) walls, and we find that both carry a net magnetic moment (Fig.~\ref{fig:dw-schematic}).
At the vertical wall the moment lies in the plane of this rotation, originates from nonrelativistic gradient couplings, and grows linearly with the SOC.
At the diagonal wall, where these couplings vanish, the moment is normal to that plane, originates from relativistic gradient couplings, and grows quadratically with the SOC.
The self-consistent results agree with closed-form expressions obtained from a GL theory with microscopically derived coefficients.

\begin{figure*}
    \centering
    \includegraphics[width=\linewidth]{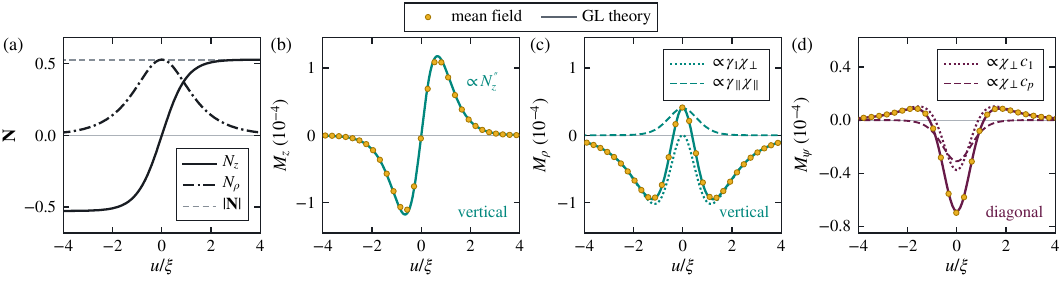}
    \caption{(a) Self-consistent profile of the N\'eel vector rotating from $-\zhat$ via the in-plane direction $\rhohat$ to $\zhat$ at nearly constant amplitude $|\N|$ (dashed). Magnetization (b) $M_z$ and (c) $M_\rho$ of the vertical (100) wall, in the rotation plane of $\N$, and (d) $M_\psi$ of the diagonal (110) wall, normal to that plane. Markers are self-consistent calculations at $\lambda = 7.65$\,meV, shown at every fifth (b,c) or fourth (d) data point. Lines are Ginzburg–Landau theory, split into its terms.}
    \label{fig:HF-GL_profiles}
\end{figure*}

\textit{Microscopic model---}
Our analysis applies to tetragonal $d$-wave AMs whose two magnetic sublattices are related by a fourfold rotation, as, e.g.,\ in the V$_2$O layers~\footnote{Whether these layers order ferro- or antiferromagnetically along $c$, and hence whether the bulk crystal is AM, is under debate~\cite{Zhang2025Mar,Sun2025Nov,Yang2025Nov}. Our results concern a single layer.} of the Lieb-lattice compounds KV$_2$Se$_2$O and Rb$_{1-\delta}$V$_2$Te$_2$O~\cite{Jiang2025Mar,Zhang2025Mar}.
The staggered magnetization of the two sublattices defines the N\'eel vector $\N$, and $\M$ denotes their uniform magnetization.
In these materials the moments point along the $c$ axis~\cite{Jiang2025Mar,Zhang2025Mar,Sun2025Nov}, so that the two domains $\N=\pm N_0\zhat$, each with $\M=0$, are separated by $180^\circ$ domain walls.
Within a single layer and one orbital sector, the mirror symmetry $z\to-z$ restricts the SOC to the spin component along $z$, so that spin rotations about $z$ remain a symmetry and $S_z$ is conserved~\cite{Roig2025Jul}.
A wall is locally planar with normal $\hat{\mathbf{n}}=(\cos\phi,\sin\phi)$ and coordinate $u=\hat{\mathbf{n}}\cdot\rv$ across it.
Its orientation enters only through $\cos2\phi$ and $\sin2\phi$, as we show below, so that the behavior of two walls determines that of all others: the vertical (100) wall, $\phi=0$, whose normal points along an antinode of the $d$-wave spin splitting, and the diagonal (110) wall, $\phi=\pi/4$, with normal along a node [Fig.~\ref{fig:dw-schematic}(a)].

We consider the minimal model Hamiltonian~\cite{Roig2024Oct}
\begin{equation}
    \mathcal{H}_0(\kv) = \varepsilon_{\kv}\tau_0
    + t_{x,\kv} \tau_x + t_{z,\kv} \tau_z
    + \lambda_{z,\kv} \tau_y\sigma_z,
\end{equation}
where $\tau_i$ and $\sigma_i$ denote Pauli matrices in sublattice and spin space, respectively, and the last term is the SOC.
One concrete realization of a $d$-wave AM model is the Lieb lattice with magnetic sites at Wyckoff position 2f of space group $P4/mmm$ (No.~123)
with site symmetry group $D_{2h}$, for which the coefficients take the form
\begin{align}
  \varepsilon_{\kv} &= -2t_2(\cos k_x+\cos k_y)-4t_3\cos k_x\cos k_y-\mu ,\notag\\
  t_{x,\kv} &=  - 4t\cos\tfrac{k_x}{2}\cos\tfrac{k_y}{2} , \quad
  t_{z,\kv} =  - 2t_4(\cos k_x-\cos k_y) , \notag\\
  \lambda_{z,\kv} &=  4\lambda\sin\tfrac{k_x}{2}\sin\tfrac{k_y}{2} .\notag
\end{align}
For concreteness, we consider a timely model relevant for V $d_{xy}$ orbitals in the V$_2$O layer of KV$_2$Se$_2$O~\cite{Roig_Multiorbital_2026}, where the hopping parameters are $t=0.525$\,eV, $t_2=-0.05$\,eV, $t_3=0.05$\,eV, and $t_4=0.15$\,eV. Here, $t_4$ quantifies the sublattice hopping anisotropy and $\lambda$ the strength of the SOC. The resulting band structure 
features spin-polarized Fermi surfaces at the $X$ and $Y$ points, as shown in Fig.~\ref{fig:dw-schematic}(a). 

On each site $i$ the moment $\mathbf{m}_i = \langle c^\dagger_{i\alpha}\bm{\sigma}_{\alpha\beta}c_{i\beta}\rangle$ is the local order parameter. It is determined self-consistently in a mean-field treatment of an on-site Hubbard interaction $U$, which acts on the electrons as an exchange field $-U\mathbf{m}_i/2$.
The sublattice moments give the N\'eel vector $\N(\rv)=(\mathbf{m}_A - \mathbf{m}_B)/2$ and magnetization $\M(\rv)=(\mathbf{m}_A + \mathbf{m}_B)/2$ as smooth fields across the wall~\cite{Supplementary}.
Here, we use $U=2$\,eV, $T=0.05$\,eV, and $n=0.96$ electrons per site, for which the uniform state has its easy axis along $z$ with $N_0\approx0.528$, and vary $\lambda$ between $0.002$\,eV and $0.05$\,eV.
All three components of $\mathbf{m}_i$ enter the self-consistency, so the calculation itself decides how $\N$ turns from $-\zhat$ to $+\zhat$ across a wall.
For the SOC range considered here it passes through a direction $\rhohat$ in the $xy$ plane.
Since $S_z$ is conserved, $\rhohat$ is arbitrary, and Bloch and N\'eel walls are degenerate.
Throughout the wall $\N$ lies in the plane of $\rhohat$ and $\zhat$, and $\psihat=\zhat\times\rhohat$ completes the frame.
The width of the wall is denoted by $\xi$, in units of the lattice constant.
The walls are computed in a slab geometry with periodic boundary conditions across the wall, which requires two walls~\cite{Supplementary}.

\textit{Domain-wall magnetization---}
In an AM, the N\'eel order parameter $\N$ transforms as a nontrivial representation of the crystal point group, $B_{1g}$ here, while the magnetization $\M$ transforms trivially.
A coupling linear in both therefore needs spatial derivatives that restore the symmetry.
The lowest-order nonrelativistic coupling of this kind carries two gradients,
\begin{equation}
  \mathcal{F}_{\mathrm{nr}} = \gamma_1\M\cdot\left(\partial_x^2-\partial_y^2\right)\N ,
  \label{eq:GL_nonrel}
\end{equation}
and reflects the different spin stiffnesses of the two sublattices~\cite{Gomonay2024}.
It has no counterpart in a conventional AFM, where a translation combined with time reversal preserves $\N$ but reverses $\M$, forbidding every term linear in $\M$.
Since $\N$ varies only along $u$, the coupling reduces to $\gamma_1\cos2\phi\,\M\cdot\partial_u^2\N$ on a wall.
It is strongest at the vertical wall, where the induced magnetization was derived for rigid sublattice moments, $\M\perp\N$~\cite{Gomonay2024}.
At the diagonal wall it vanishes identically, and Ref.~\cite{Gomonay2024} described such a wall as equivalent to an AFM domain wall.
The natural conclusion is that diagonal walls, precisely those along the nodal directions of the $d$-wave spin splitting, are magnetically silent.

Our self-consistent calculations show that they are not.
Figure~\ref{fig:HF-GL_profiles} shows the mean-field profiles of both walls at $\lambda=7.65$\,meV, where the wall width is $\xi=9.0$, together with the GL-derived profiles discussed below.
Remarkably, the diagonal wall is not silent and carries a magnetization $M_\psi$ that is normal to the plane in which $\N$ rotates, is comparable in size to $M_\rho$ at the vertical wall, and has a finite net moment [Fig.~\ref{fig:HF-GL_profiles}(d)].
The magnetic symmetry of the wall allows such a magnetization~\cite{Baryakhtar_Magnetic_1984}, but does not tell what produces it.
The vertical wall deviates from the profile that Eq.~\eqref{eq:GL_nonrel} gives for rigid moments by a finite magnetization along $\N$ at the wall center, and it carries a net moment as well [Fig.~\ref{fig:HF-GL_profiles}(c)].
The homogeneous relativistic coupling allowed by the crystal symmetry cannot account for either, as we show below.
Both observations call for gradient couplings beyond Eq.~\eqref{eq:GL_nonrel} and for a response of $\M$ along $\N$.

\textit{Ginzburg--Landau theory and quasi-symmetries---}
Deep in the ordered state the amplitude of $\N$ is fixed, $|\N|=N_0$~\cite{Andreev_Symmetry_1980}, and it stays close to $N_0$ in all but the narrowest walls computed here~\cite{Supplementary}.
Since $N_0$ is not small, we expand the free energy in $\M$ and in gradients of $\N$~\cite{Tveten_Intrinsic_2016} rather than in powers of $\N$.
The free-energy density to second order in gradients, with couplings linear in $\M$, reads
\begin{align}
  \mathcal{F} =&{} \frac{\kappa}{2}\sum_{i=x,y}(\partial_i\N)^2
  -\frac{\alpha}{2}N_z^2
   +\frac{\M_\perp^2}{2\chi_\perp}+\frac{\M_\parallel^2}{2\chi_\parallel} \notag\\
  &+\gamma_1\M\cdot D_1\N
   +\gamma_p(\M\cdot\N)\left(|\partial_x\N|^2-|\partial_y\N|^2\right) \notag\\
  &-c_1\zhat\cdot\left(\M\times D_2\N\right)
   -c_p\zhat\cdot(\M\times\N)(2\partial_x\N\cdot\partial_y\N) ,
  \label{eq:F}
\end{align}
where $\kappa$ is the stiffness, $\alpha>0$ the easy-axis anisotropy, $D_1=\partial_x^2-\partial_y^2$ and $D_2=2\partial_x\partial_y$. Here $\M_\parallel$ and $\M_\perp$ are the parts of $\M$ along and across $\Nhat=\N/|\N|$, with susceptibilities $\chi_\parallel$ and $\chi_\perp$.
As discussed in the End Matter, the form of this free energy can be justified from a standard GL theory with two additional terms.
Specifically, the $\gamma_p$ and $c_p$ terms are cubic in $\N$, and although unusual in GL theory, they are essential to describe the wall magnetization.
The longitudinal susceptibility $\chi_\parallel$ enables the response of $\M$ along $\N$ seen at the vertical wall, and $\gamma_p$ contributes to its net moment.
The diagonal wall gets its net moment from $c_p$ alone.
In the SM, we compute all coefficients of Eq.~\eqref{eq:F} from the microscopic model in the uniform state~\cite{Supplementary}.
With these coefficients, GL theory reproduces the self-consistent profiles of Fig.~\ref{fig:HF-GL_profiles} quantitatively.

We argue for the terms in Eq.~\eqref{eq:F} from a microscopic and symmetry perspective.
The coupling $\gamma_1$ is the texture-induced Zeeman field discussed in Refs.~\cite{Schrade2026Feb,Maiani_emergent2026}, and $c_1$ is its relativistic counterpart.
These studies also reveal the importance of texture-induced $p$-wave-like magnetism.
A rotating texture defines the vectors $\mathbf{p}^{(i)}=\Nhat\times\partial_i\N$, with $i\in\{x,y,u\}$, which are odd under inversion and even under time reversal, like the order parameter of a $p$-wave magnet~\cite{Schrade2026Feb,hellenes2024pwavemagnets,Yue2025}.
At constant amplitude, $|\partial_x\N|^2-|\partial_y\N|^2 = |\mathbf{p}^{(x)}|^2-|\mathbf{p}^{(y)}|^2$ and $2\partial_x\N\cdot\partial_y\N=2\mathbf{p}^{(x)}\cdot\mathbf{p}^{(y)}$.
The $\gamma_p$ and $c_p$ terms thus couple $\M$ to bilinears of this $p$-wave-like order.

The SOC enters Eq.~\eqref{eq:F} at lowest order, through the anisotropy $\alpha\propto\lambda^2$ and the couplings $c_1$ and $c_p$, which are odd in $\lambda$.
The relativistic couplings are constrained by a quasi-symmetry, an approximate symmetry that emerges when some terms of the Hamiltonian are negligible~\cite{Roig2025Jul}.
Since the SOC of a single layer contains only $\sigma_z$, the model is invariant under the spin-only rotation $[C_{4z}\|E]$, and here this quasi-symmetry is exact.
It forbids the homogeneous coupling $M_xN_x-M_yN_y$ at every order in $\lambda$, although the crystal symmetry allows it (see the End Matter).
The same rotation allows only one coupling linear in the SOC, $\mathbf{O}\cdot(\M\times\N)$, where the SOC vector $\mathbf{O}\propto\lambda\zhat$ transforms as $A_{2g}$.
This coupling transforms as $A_{2g}\otimes B_{1g}=B_{2g}$ and needs gradients that transform likewise.
By symmetry of the differential operators, $c_1$ and $c_p$ act at the diagonal wall and vanish at the vertical one, complementary to $\gamma_1$ and $\gamma_p$.

\textit{Wall profile and response---}
Since $\M$ is of first order in the gradient couplings, its effect back on $\N$ is of second order and is neglected.
The first two terms of Eq.~\eqref{eq:F} then determine the profile across the wall [Fig.~\ref{fig:HF-GL_profiles}(a)],
\begin{equation}
  \N = N_0\left[\sech(u/\xi)\rhohat+\tanh(u/\xi)\zhat\right] ,
  \label{eq:wall}
\end{equation}
with width $\xi=\sqrt{\kappa/\alpha}\propto\lambda^{-1}$, since $\alpha \propto \lambda^2$.
Minimizing Eq.~\eqref{eq:F} with respect to $\M$ gives
\begin{align}
  \M &= -\chi_\perp\mathbf{S}_\perp-\chi_\parallel\mathbf{S}_\parallel , \label{eq:response}\\
  \mathbf{S} &= \cos2\phi\left(\gamma_1\N''+\gamma_p|\N'|^2\N\right) \notag\\
  &\quad-\sin2\phi\left(c_1\N''+c_p|\N'|^2\N\right)\times\zhat , \label{eq:source}
\end{align}
where primes denote derivatives with respect to $u$, and $\mathbf{S}_\parallel$, $\mathbf{S}_\perp$ are the parts of $\mathbf{S}$ along and across $\N$.
For the wall of Eq.~\eqref{eq:wall}, the component of $\M$ that is even in $u$, $M_\rho$ at the vertical and $M_\psi$ at the diagonal wall, has the profile $aN_\rho+bN_\rho''$~\cite{Supplementary}.
The second term is a total derivative and integrates to zero since $\N'$ vanishes far from the wall. The net moment per unit length comes from the first term alone, $Q=\int M\,du=\pi aN_0\xi$.

\textit{Vertical wall---}
At a vertical wall, $\phi=0$, only the nonrelativistic couplings act, and Eqs.~\eqref{eq:response} and~\eqref{eq:source} give
\begin{equation}
  M_\rho=aN_\rho+bN_\rho'' ,\qquad M_z=bN_z'' ,\qquad M_\psi=0 ,
  \label{eq:vert}
\end{equation}
with $b=-\tfrac12 (\gamma_1\chi_\perp+\gamma_\parallel\chi_\parallel)$, $a=-\tfrac12 (\gamma_1\chi_\perp-\gamma_\parallel\chi_\parallel)/\xi^2$,
where $\gamma_\parallel=\gamma_1-\gamma_pN_0^2$ is the coupling for the part of $\M$ along $\N$.
A component of $\M$ along $\N$ lengthens the moments of one sublattice and shortens those of the other, and is absent for rigid moments.
For $\gamma_\parallel\chi_\parallel=0$, Eq.~\eqref{eq:vert} reduces to the known profile~\cite{Gomonay2024}, which vanishes at the wall center, while
for finite $\gamma_\parallel\chi_\parallel$ the center carries $M_\rho(0)=\gamma_\parallel\chi_\parallel N_0/\xi^2$.
A finite $\chi_\parallel$, as in a metallic AM, is enough for this, since $\gamma_\parallel=\gamma_1$ at $\gamma_p=0$.
The component $M_z$ is odd across the wall and has no net moment, but a finite first moment $D_z=\int uM_z\,du=-2bN_0$ independent of $\lambda$, in agreement with Ref.~\cite{Gomonay2024}.
The magnetization lies in the plane in which $\N$ rotates, and its net moment is
\begin{equation}
  Q_\rho=-\frac{\pi}{2}\left(\gamma_1\chi_\perp-\gamma_\parallel\chi_\parallel\right)\frac{N_0}{\xi}\propto\lambda .
  \label{eq:Qvert}
\end{equation}
Although the couplings are nonrelativistic, $Q_\rho$ is linear in the SOC, because the wall narrows as $\xi\propto\lambda^{-1}$.
It is finite whenever the response is anisotropic, $\chi_\perp\neq\chi_\parallel$, or $\gamma_p$ is finite.
With the computed coefficients, Eq.~\eqref{eq:vert} reproduces the self-consistent $M_z$ and $M_\rho$ in Fig.~\ref{fig:HF-GL_profiles}(b,c).

\textit{Diagonal wall---}
At a diagonal wall, $\phi=\pi/4$, the nonrelativistic couplings drop out and only $c_1$ and $c_p$ act.
The source $\mathbf{S}$ of Eq.~\eqref{eq:source} then points along $\psihat$, normal to the plane in which $\N$ rotates, and only $\chi_\perp$ enters, so that 
\begin{equation}
  M_\psi=aN_\rho+bN_\rho'' ,\qquad M_\rho=M_z=0 ,
  \label{eq:diag}
\end{equation}
with $b=-\chi_\perp(c_1-\tfrac12c_pN_0^2)$, $a=-\tfrac12\chi_\perp c_pN_0^2/\xi^2$.
The components $M_\rho$ and $M_z$ vanish, as required by the mirror symmetry of the wall.
The $c_1$ term alone gives $M_\psi\propto N_\rho''$, which has no net moment.
Only the cubic $c_p$ term generates a net moment
\begin{equation}
  Q_\psi=-\chi_\perp c_p\int |\mathbf{p}^{(u)}|^2 N_\rho\,du=-\frac{\pi}{2}\chi_\perp c_p\frac{N_0^3}{\xi}\propto\lambda^2 ,
  \label{eq:Qdiag}
\end{equation}
quadratic in the $p$-wave-like vector $\mathbf{p}^{(u)}$.
One power of $\lambda$ stems from the relativistic coupling and one from the width of the wall.
Figure~\ref{fig:HF-GL_profiles}(d) shows that Eq.~\eqref{eq:diag} reproduces the self-consistent $M_\psi$.

\textit{General orientation and scaling---}
Altogether, both vertical and diagonal walls locally induce finite FM moments.
For a wall of arbitrary orientation, Eq.~\eqref{eq:source} superposes the two cases above.
The magnetization is $\cos2\phi$ times that of the vertical wall plus $\sin2\phi$ times that of the diagonal wall, and the net moment
\begin{equation}
  \mathbf{Q}(\phi) = Q_\rho\cos2\phi\,\rhohat + Q_\psi\sin2\phi\,\psihat,
  \label{eq:Qphi}
\end{equation}
is finite at \textit{any orientation}.
A wall rotated by $90^\circ$ carries the opposite moment, reflecting the $d$-wave symmetry of the AM.
Since the stiffness $\kappa$ is isotropic, walls of all orientations have the energy $2\kappa N_0^2/\xi$ up to corrections of relative order $\lambda^2$~\cite{Supplementary}, and to this order no orientation is energetically preferred.

\begin{figure}
    \centering
    \includegraphics[width=1.0\linewidth]{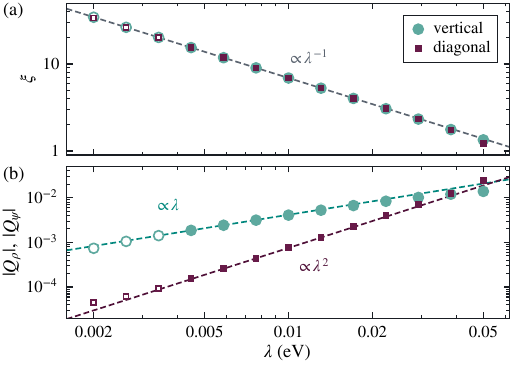}
    \caption{Scaling laws for domain walls as a function of SOC. (a) Width $\xi\propto\lambda^{-1}$, regardless of the wall orientation, and (b) net moments $|Q_\rho|\propto\lambda$ and $|Q_\psi|\propto\lambda^2$ of vertical (100) and diagonal (110) walls, respectively.
    Symbols are self-consistent calculations, and
    dashed lines are $\xi=\sqrt{\kappa/\alpha}$ and Eqs.~\eqref{eq:Qvert} and~\eqref{eq:Qdiag} with the coefficients computed in the uniform state.
    Open symbols mark walls whose tails overlap with those of the second wall in the slab~\cite{Supplementary}.}
    \label{fig:HF_scaling}
\end{figure}

Fits to the self-consistent calculations give $\xi\propto\lambda^{-1.00}$ at both walls [Fig.~\ref{fig:HF_scaling}(a)].
The net moments, summed over the lattice, scale as $Q_\rho\propto\lambda^{0.98}$ and $Q_\psi\propto\lambda^{1.99}$ for $\xi\geq6$ [Fig.~\ref{fig:HF_scaling}(b)], in agreement with Eqs.~\eqref{eq:Qvert} and~\eqref{eq:Qdiag}.
For narrower walls, where $\xi$ approaches the atomic scale, the exponents drift, 
and above $\lambda\approx0.06$\,eV, the anisotropy becomes strong enough that the free energy is lowered by changing the amplitude of $\N$ instead of rotating it.
Such a wall carries no net moment.
In the SM we treat the wall with a free amplitude and show how the two types of wall are connected~\cite{Supplementary}.
The powers of $\lambda$ and the form of the profiles are fixed by symmetry, while the values and signs of the four couplings depend on details such as the band structure, the filling and the interaction~\cite{Supplementary}. 

\textit{Extension to $g$-wave altermagnets---}
For a tetragonal $g$-wave AM, with $\N$ transforming as $A_{2g}$, the same quasi-symmetry again allows $\mathbf{O}\cdot(\M\times\N)$, which now transforms as $A_{2g} \otimes A_{2g} = A_{1g}$ and needs no gradients. Hence, every rotating wall carries a local magnetization linear in the SOC, normal to its rotation plane and independent of the orientation of the wall. Integrated over the width $\xi\propto\lambda^{-1}$, it gives a net moment of order $\lambda^0$, while the nonrelativistic couplings require four gradients.
In hexagonal $g$-wave AMs such as CrSb, symmetry forbids any coupling bilinear in $\M$ and $\N$, and the lowest-order invariant, $M_zN_y(3N_x^2-N_y^2)$, is cubic in the in-plane SOC $\lambda_\perp$~\cite{Roig2025Jul}.
At domain walls, the nonrelativistic couplings and those linear in the out-of-plane SOC $\lambda_z$ require four gradients, one along $c$ and three in the hexagonal plane. In $D_{6h}$ the two sets of gradients transform as $B_{1g}$ and $B_{2g}$, respectively.
Both couplings magnetize walls whose normal has components both in the hexagonal plane and along $c$, while $(hk0)$ and $(001)$ walls are magnetized only through $\lambda_\perp$.

\textit{Conclusions---}
Domain walls of a $d$-wave AM are magnetized lines in a compensated magnet, and no orientation is exempt.
Where the nonrelativistic gradient coupling vanishes by symmetry, a relativistic one takes over, and the net moment follows the wall orientation according to Eq.~\eqref{eq:Qphi}.
Experiments can tell the two mechanisms apart by the direction of the moment, in or normal to the rotation plane of the N\'eel vector.
The moment makes the walls accessible to magnetometry, for instance with nitrogen-vacancy centers or magnetic force microscopy, and gives inhomogeneous magnetic fields a handle on them through a force linear in the field.
Our analysis can be extended to multi-orbital and 3D models of the Lieb-lattice compounds~\cite{Roig_Multiorbital_2026}, to $g$- and $i$-wave AMs, and to superconducting AMs, where a magnetized wall acts as an intrinsic magnetic line defect in the condensate.
More broadly, the compensation of an AM is a property of the uniform state, protected by a crystal symmetry, and not of the material itself. Wherever a texture breaks that symmetry, the magnetization reappears. Domain-wall magnetization is therefore ubiquitous in altermagnets.

\begin{acknowledgments}
\textit{Acknowledgments---} 
J.G. acknowledges support by the Independent Research Fund Denmark, Grant No.~3103-00008B. B.M.A. acknowledges support from the Independent Research Fund Denmark Grant No.~5241-00007B. 
Work at UWM was supported by National Science Foundation Grant No.~DMREF 2323857 and the Simons Foundation Grant No.~SFI-MPS-NFS-00006741-02 (D.F.A. and M.R.).
The authors acknowledge the use of Anthropic's
Claude for cross-checking the analytical derivations, for independent
numerical verification of the results, and for figure preparation and
manuscript checking. All outputs of Claude were verified and validated by the authors.

\end{acknowledgments}

\bibliography{AM_Lieb}

\begin{thebibliography}{56}%
\makeatletter
\providecommand \@ifxundefined [1]{%
 \@ifx{#1\undefined}
}%
\providecommand \@ifnum [1]{%
 \ifnum #1\expandafter \@firstoftwo
 \else \expandafter \@secondoftwo
 \fi
}%
\providecommand \@ifx [1]{%
 \ifx #1\expandafter \@firstoftwo
 \else \expandafter \@secondoftwo
 \fi
}%
\providecommand \natexlab [1]{#1}%
\providecommand \enquote  [1]{``#1''}%
\providecommand \bibnamefont  [1]{#1}%
\providecommand \bibfnamefont [1]{#1}%
\providecommand \citenamefont [1]{#1}%
\providecommand \href@noop [0]{\@secondoftwo}%
\providecommand \href [0]{\begingroup \@sanitize@url \@href}%
\providecommand \@href[1]{\@@startlink{#1}\@@href}%
\providecommand \@@href[1]{\endgroup#1\@@endlink}%
\providecommand \@sanitize@url [0]{\catcode `\\12\catcode `\$12\catcode
  `\&12\catcode `\#12\catcode `\^12\catcode `\_12\catcode `\%12\relax}%
\providecommand \@@startlink[1]{}%
\providecommand \@@endlink[0]{}%
\providecommand \url  [0]{\begingroup\@sanitize@url \@url }%
\providecommand \@url [1]{\endgroup\@href {#1}{\urlprefix }}%
\providecommand \urlprefix  [0]{URL }%
\providecommand \Eprint [0]{\href }%
\providecommand \doibase [0]{https://doi.org/}%
\providecommand \selectlanguage [0]{\@gobble}%
\providecommand \bibinfo  [0]{\@secondoftwo}%
\providecommand \bibfield  [0]{\@secondoftwo}%
\providecommand \translation [1]{[#1]}%
\providecommand \BibitemOpen [0]{}%
\providecommand \bibitemStop [0]{}%
\providecommand \bibitemNoStop [0]{.\EOS\space}%
\providecommand \EOS [0]{\spacefactor3000\relax}%
\providecommand \BibitemShut  [1]{\csname bibitem#1\endcsname}%
\let\auto@bib@innerbib\@empty
\bibitem [{\citenamefont {{\ifmmode\check{S}\else\v{S}\fi}mejkal}\ \emph
  {et~al.}(2022{\natexlab{a}})\citenamefont
  {{\ifmmode\check{S}\else\v{S}\fi}mejkal}, \citenamefont {Sinova},\ and\
  \citenamefont {Jungwirth}}]{Smejkal2022Sep}%
  \BibitemOpen
  \bibfield  {author} {\bibinfo {author} {\bibfnamefont {L.}~\bibnamefont
  {{\ifmmode\check{S}\else\v{S}\fi}mejkal}}, \bibinfo {author} {\bibfnamefont
  {J.}~\bibnamefont {Sinova}},\ and\ \bibinfo {author} {\bibfnamefont
  {T.}~\bibnamefont {Jungwirth}},\ }\bibfield  {title} {\bibinfo {title}
  {{Beyond Conventional Ferromagnetism and Antiferromagnetism: A Phase with
  Nonrelativistic Spin and Crystal Rotation Symmetry}},\ }\href
  {https://doi.org/10.1103/PhysRevX.12.031042} {\bibfield  {journal} {\bibinfo
  {journal} {Phys. Rev. X}\ }\textbf {\bibinfo {volume} {12}},\ \bibinfo
  {pages} {031042} (\bibinfo {year} {2022}{\natexlab{a}})}\BibitemShut
  {NoStop}%
\bibitem [{\citenamefont {{\ifmmode\check{S}\else\v{S}\fi}mejkal}\ \emph
  {et~al.}(2022{\natexlab{b}})\citenamefont
  {{\ifmmode\check{S}\else\v{S}\fi}mejkal}, \citenamefont {Sinova},\ and\
  \citenamefont {Jungwirth}}]{Smejkal2022Dec}%
  \BibitemOpen
  \bibfield  {author} {\bibinfo {author} {\bibfnamefont {L.}~\bibnamefont
  {{\ifmmode\check{S}\else\v{S}\fi}mejkal}}, \bibinfo {author} {\bibfnamefont
  {J.}~\bibnamefont {Sinova}},\ and\ \bibinfo {author} {\bibfnamefont
  {T.}~\bibnamefont {Jungwirth}},\ }\bibfield  {title} {\bibinfo {title}
  {{Emerging Research Landscape of Altermagnetism}},\ }\href
  {https://doi.org/10.1103/PhysRevX.12.040501} {\bibfield  {journal} {\bibinfo
  {journal} {Phys. Rev. X}\ }\textbf {\bibinfo {volume} {12}},\ \bibinfo
  {pages} {040501} (\bibinfo {year} {2022}{\natexlab{b}})}\BibitemShut
  {NoStop}%
\bibitem [{\citenamefont
  {Gonz{\ifmmode\acute{a}\else\'{a}\fi}lez-Hern{\ifmmode\acute{a}\else\'{a}\fi}ndez}\
  \emph {et~al.}(2021)\citenamefont
  {Gonz{\ifmmode\acute{a}\else\'{a}\fi}lez-Hern{\ifmmode\acute{a}\else\'{a}\fi}ndez},
  \citenamefont {{\ifmmode\check{S}\else\v{S}\fi}mejkal}, \citenamefont
  {V{\ifmmode\acute{y}\else\'{y}\fi}born{\ifmmode\acute{y}\else\'{y}\fi}},
  \citenamefont {Yahagi}, \citenamefont {Sinova}, \citenamefont {Jungwirth},\
  and\ \citenamefont
  {{\ifmmode\check{Z}\else\v{Z}\fi}elezn{\ifmmode\acute{y}\else\'{y}\fi}}}]{Gonzalez-Hernandez2021Mar}%
  \BibitemOpen
  \bibfield  {author} {\bibinfo {author} {\bibfnamefont {R.}~\bibnamefont
  {Gonz{\ifmmode\acute{a}\else\'{a}\fi}lez-Hern{\ifmmode\acute{a}\else\'{a}\fi}ndez}},
  \bibinfo {author} {\bibfnamefont {L.}~\bibnamefont
  {{\ifmmode\check{S}\else\v{S}\fi}mejkal}}, \bibinfo {author} {\bibfnamefont
  {K.}~\bibnamefont
  {V{\ifmmode\acute{y}\else\'{y}\fi}born{\ifmmode\acute{y}\else\'{y}\fi}}},
  \bibinfo {author} {\bibfnamefont {Y.}~\bibnamefont {Yahagi}}, \bibinfo
  {author} {\bibfnamefont {J.}~\bibnamefont {Sinova}}, \bibinfo {author}
  {\bibfnamefont {T.}~\bibnamefont {Jungwirth}},\ and\ \bibinfo {author}
  {\bibfnamefont {J.}~\bibnamefont
  {{\ifmmode\check{Z}\else\v{Z}\fi}elezn{\ifmmode\acute{y}\else\'{y}\fi}}},\
  }\bibfield  {title} {\bibinfo {title} {{Efficient Electrical Spin Splitter
  Based on Nonrelativistic Collinear Antiferromagnetism}},\ }\href
  {https://doi.org/10.1103/PhysRevLett.126.127701} {\bibfield  {journal}
  {\bibinfo  {journal} {Phys. Rev. Lett.}\ }\textbf {\bibinfo {volume} {126}},\
  \bibinfo {pages} {127701} (\bibinfo {year} {2021})}\BibitemShut {NoStop}%
\bibitem [{\citenamefont {Hayami}\ \emph {et~al.}(2019)\citenamefont {Hayami},
  \citenamefont {Yanagi},\ and\ \citenamefont {Kusunose}}]{Hayami2019Nov}%
  \BibitemOpen
  \bibfield  {author} {\bibinfo {author} {\bibfnamefont {S.}~\bibnamefont
  {Hayami}}, \bibinfo {author} {\bibfnamefont {Y.}~\bibnamefont {Yanagi}},\
  and\ \bibinfo {author} {\bibfnamefont {H.}~\bibnamefont {Kusunose}},\
  }\bibfield  {title} {\bibinfo {title} {{Momentum-Dependent Spin Splitting by
  Collinear Antiferromagnetic Ordering}},\ }\href
  {https://doi.org/10.7566/JPSJ.88.123702} {\bibfield  {journal} {\bibinfo
  {journal} {J. Phys. Soc. Jpn.}\ }\textbf {\bibinfo {volume} {88}},\ \bibinfo
  {pages} {123702} (\bibinfo {year} {2019})}\BibitemShut {NoStop}%
\bibitem [{\citenamefont {McClarty}\ and\ \citenamefont
  {Rau}(2024)}]{McClarty2024Apr}%
  \BibitemOpen
  \bibfield  {author} {\bibinfo {author} {\bibfnamefont {P.~A.}\ \bibnamefont
  {McClarty}}\ and\ \bibinfo {author} {\bibfnamefont {J.~G.}\ \bibnamefont
  {Rau}},\ }\bibfield  {title} {\bibinfo {title} {{Landau Theory of
  Altermagnetism}},\ }\href {https://doi.org/10.1103/PhysRevLett.132.176702}
  {\bibfield  {journal} {\bibinfo  {journal} {Phys. Rev. Lett.}\ }\textbf
  {\bibinfo {volume} {132}},\ \bibinfo {pages} {176702} (\bibinfo {year}
  {2024})}\BibitemShut {NoStop}%
\bibitem [{\citenamefont {Bhowal}\ and\ \citenamefont
  {Spaldin}(2024)}]{Bhowal2024Feb}%
  \BibitemOpen
  \bibfield  {author} {\bibinfo {author} {\bibfnamefont {S.}~\bibnamefont
  {Bhowal}}\ and\ \bibinfo {author} {\bibfnamefont {N.~A.}\ \bibnamefont
  {Spaldin}},\ }\bibfield  {title} {\bibinfo {title} {{Ferroically Ordered
  Magnetic Octupoles in $d$-Wave Altermagnets}},\ }\href
  {https://doi.org/10.1103/PhysRevX.14.011019} {\bibfield  {journal} {\bibinfo
  {journal} {Phys. Rev. X}\ }\textbf {\bibinfo {volume} {14}},\ \bibinfo
  {pages} {011019} (\bibinfo {year} {2024})}\BibitemShut {NoStop}%
\bibitem [{\citenamefont {Roig}\ \emph {et~al.}(2024)\citenamefont {Roig},
  \citenamefont {Kreisel}, \citenamefont {Yu}, \citenamefont {Andersen},\ and\
  \citenamefont {Agterberg}}]{Roig2024Oct}%
  \BibitemOpen
  \bibfield  {author} {\bibinfo {author} {\bibfnamefont {M.}~\bibnamefont
  {Roig}}, \bibinfo {author} {\bibfnamefont {A.}~\bibnamefont {Kreisel}},
  \bibinfo {author} {\bibfnamefont {Y.}~\bibnamefont {Yu}}, \bibinfo {author}
  {\bibfnamefont {B.~M.}\ \bibnamefont {Andersen}},\ and\ \bibinfo {author}
  {\bibfnamefont {D.~F.}\ \bibnamefont {Agterberg}},\ }\bibfield  {title}
  {\bibinfo {title} {{Minimal models for altermagnetism}},\ }\href
  {https://doi.org/10.1103/PhysRevB.110.144412} {\bibfield  {journal} {\bibinfo
   {journal} {Phys. Rev. B}\ }\textbf {\bibinfo {volume} {110}},\ \bibinfo
  {pages} {144412} (\bibinfo {year} {2024})}\BibitemShut {NoStop}%
\bibitem [{\citenamefont {{\ifmmode\check{S}\else\v{S}\fi}mejkal}\ \emph
  {et~al.}(2020)\citenamefont {{\ifmmode\check{S}\else\v{S}\fi}mejkal},
  \citenamefont
  {Gonz{\ifmmode\acute{a}\else\'{a}\fi}lez-Hern{\ifmmode\acute{a}\else\'{a}\fi}ndez},
  \citenamefont {Jungwirth},\ and\ \citenamefont {Sinova}}]{Smejkal2020Jun}%
  \BibitemOpen
  \bibfield  {author} {\bibinfo {author} {\bibfnamefont {L.}~\bibnamefont
  {{\ifmmode\check{S}\else\v{S}\fi}mejkal}}, \bibinfo {author} {\bibfnamefont
  {R.}~\bibnamefont
  {Gonz{\ifmmode\acute{a}\else\'{a}\fi}lez-Hern{\ifmmode\acute{a}\else\'{a}\fi}ndez}},
  \bibinfo {author} {\bibfnamefont {T.}~\bibnamefont {Jungwirth}},\ and\
  \bibinfo {author} {\bibfnamefont {J.}~\bibnamefont {Sinova}},\ }\bibfield
  {title} {\bibinfo {title} {{Crystal time-reversal symmetry breaking and
  spontaneous Hall effect in collinear antiferromagnets}},\ }\href
  {https://doi.org/10.1126/sciadv.aaz8809} {\bibfield  {journal} {\bibinfo
  {journal} {Sci. Adv.}\ }\textbf {\bibinfo {volume} {6}},\ \bibinfo {pages}
  {eaaz8809} (\bibinfo {year} {2020})}\BibitemShut {NoStop}%
\bibitem [{\citenamefont {{\ifmmode\check{S}\else\v{S}\fi}mejkal}\ \emph
  {et~al.}(2022{\natexlab{c}})\citenamefont
  {{\ifmmode\check{S}\else\v{S}\fi}mejkal}, \citenamefont {MacDonald},
  \citenamefont {Sinova}, \citenamefont {Nakatsuji},\ and\ \citenamefont
  {Jungwirth}}]{Smejkal2022Jun}%
  \BibitemOpen
  \bibfield  {author} {\bibinfo {author} {\bibfnamefont {L.}~\bibnamefont
  {{\ifmmode\check{S}\else\v{S}\fi}mejkal}}, \bibinfo {author} {\bibfnamefont
  {A.~H.}\ \bibnamefont {MacDonald}}, \bibinfo {author} {\bibfnamefont
  {J.}~\bibnamefont {Sinova}}, \bibinfo {author} {\bibfnamefont
  {S.}~\bibnamefont {Nakatsuji}},\ and\ \bibinfo {author} {\bibfnamefont
  {T.}~\bibnamefont {Jungwirth}},\ }\bibfield  {title} {\bibinfo {title}
  {{Anomalous Hall antiferromagnets}},\ }\href
  {https://doi.org/10.1038/s41578-022-00430-3} {\bibfield  {journal} {\bibinfo
  {journal} {Nat. Rev. Mater.}\ }\textbf {\bibinfo {volume} {7}},\ \bibinfo
  {pages} {482} (\bibinfo {year} {2022}{\natexlab{c}})}\BibitemShut {NoStop}%
\bibitem [{\citenamefont {Gonzalez~Betancourt}\ \emph
  {et~al.}(2023)\citenamefont {Gonzalez~Betancourt}, \citenamefont
  {Zub{\ifmmode\acute{a}\else\'{a}\fi}{\ifmmode\check{c}\else\v{c}\fi}},
  \citenamefont {Gonzalez-Hernandez}, \citenamefont {Geishendorf},
  \citenamefont
  {{\ifmmode\check{S}\else\v{S}\fi}ob{\ifmmode\acute{a}\else\'{a}\fi}{\ifmmode\check{n}\else\v{n}\fi}},
  \citenamefont {Springholz}, \citenamefont
  {Olejn{\ifmmode\acute{\imath}\else\'{\i}\fi}k}, \citenamefont
  {{\ifmmode\check{S}\else\v{S}\fi}mejkal}, \citenamefont {Sinova},
  \citenamefont {Jungwirth}, \citenamefont {Goennenwein}, \citenamefont
  {Thomas}, \citenamefont {Reichlov{\ifmmode\acute{a}\else\'{a}\fi}},
  \citenamefont
  {{\ifmmode\check{Z}\else\v{Z}\fi}elezn{\ifmmode\acute{y}\else\'{y}\fi}},\
  and\ \citenamefont {Kriegner}}]{GonzalezBetancourt2023Jan}%
  \BibitemOpen
  \bibfield  {author} {\bibinfo {author} {\bibfnamefont {R.~D.}\ \bibnamefont
  {Gonzalez~Betancourt}}, \bibinfo {author} {\bibfnamefont {J.}~\bibnamefont
  {Zub{\ifmmode\acute{a}\else\'{a}\fi}{\ifmmode\check{c}\else\v{c}\fi}}},
  \bibinfo {author} {\bibfnamefont {R.}~\bibnamefont {Gonzalez-Hernandez}},
  \bibinfo {author} {\bibfnamefont {K.}~\bibnamefont {Geishendorf}}, \bibinfo
  {author} {\bibfnamefont {Z.}~\bibnamefont
  {{\ifmmode\check{S}\else\v{S}\fi}ob{\ifmmode\acute{a}\else\'{a}\fi}{\ifmmode\check{n}\else\v{n}\fi}}},
  \bibinfo {author} {\bibfnamefont {G.}~\bibnamefont {Springholz}}, \bibinfo
  {author} {\bibfnamefont {K.}~\bibnamefont
  {Olejn{\ifmmode\acute{\imath}\else\'{\i}\fi}k}}, \bibinfo {author}
  {\bibfnamefont {L.}~\bibnamefont {{\ifmmode\check{S}\else\v{S}\fi}mejkal}},
  \bibinfo {author} {\bibfnamefont {J.}~\bibnamefont {Sinova}}, \bibinfo
  {author} {\bibfnamefont {T.}~\bibnamefont {Jungwirth}}, \bibinfo {author}
  {\bibfnamefont {S.~T.~B.}\ \bibnamefont {Goennenwein}}, \bibinfo {author}
  {\bibfnamefont {A.}~\bibnamefont {Thomas}}, \bibinfo {author} {\bibfnamefont
  {H.}~\bibnamefont {Reichlov{\ifmmode\acute{a}\else\'{a}\fi}}}, \bibinfo
  {author} {\bibfnamefont {J.}~\bibnamefont
  {{\ifmmode\check{Z}\else\v{Z}\fi}elezn{\ifmmode\acute{y}\else\'{y}\fi}}},\
  and\ \bibinfo {author} {\bibfnamefont {D.}~\bibnamefont {Kriegner}},\
  }\bibfield  {title} {\bibinfo {title} {{Spontaneous Anomalous Hall Effect
  Arising from an Unconventional Compensated Magnetic Phase in a
  Semiconductor}},\ }\href {https://doi.org/10.1103/PhysRevLett.130.036702}
  {\bibfield  {journal} {\bibinfo  {journal} {Phys. Rev. Lett.}\ }\textbf
  {\bibinfo {volume} {130}},\ \bibinfo {pages} {036702} (\bibinfo {year}
  {2023})}\BibitemShut {NoStop}%
\bibitem [{\citenamefont {Osin}\ \emph {et~al.}(2026)\citenamefont {Osin},
  \citenamefont {Levchenko},\ and\ \citenamefont {Khodas}}]{Osin2025Nov}%
  \BibitemOpen
  \bibfield  {author} {\bibinfo {author} {\bibfnamefont {A.}~\bibnamefont
  {Osin}}, \bibinfo {author} {\bibfnamefont {A.}~\bibnamefont {Levchenko}},\
  and\ \bibinfo {author} {\bibfnamefont {M.}~\bibnamefont {Khodas}},\
  }\bibfield  {title} {\bibinfo {title} {{Extrinsic anomalous Hall effect in
  altermagnets}},\ }\href {https://doi.org/10.1038/s41535-026-00895-3}
  {\bibfield  {journal} {\bibinfo  {journal} {npj Quantum Mater.}\ }\textbf
  {\bibinfo {volume} {11}},\ \bibinfo {pages} {73} (\bibinfo {year}
  {2026})}\BibitemShut {NoStop}%
\bibitem [{\citenamefont {Attias}\ \emph {et~al.}(2024)\citenamefont {Attias},
  \citenamefont {Levchenko},\ and\ \citenamefont {Khodas}}]{Attias2024Sep}%
  \BibitemOpen
  \bibfield  {author} {\bibinfo {author} {\bibfnamefont {L.}~\bibnamefont
  {Attias}}, \bibinfo {author} {\bibfnamefont {A.}~\bibnamefont {Levchenko}},\
  and\ \bibinfo {author} {\bibfnamefont {M.}~\bibnamefont {Khodas}},\
  }\bibfield  {title} {\bibinfo {title} {{Intrinsic anomalous Hall effect in
  altermagnets}},\ }\href {https://doi.org/10.1103/PhysRevB.110.094425}
  {\bibfield  {journal} {\bibinfo  {journal} {Phys. Rev. B}\ }\textbf {\bibinfo
  {volume} {110}},\ \bibinfo {pages} {094425} (\bibinfo {year}
  {2024})}\BibitemShut {NoStop}%
\bibitem [{\citenamefont {Takahashi}\ \emph {et~al.}(2025)\citenamefont
  {Takahashi}, \citenamefont {Steward}, \citenamefont {Ogata}, \citenamefont
  {Fernandes},\ and\ \citenamefont {Schmalian}}]{Takahashi2025May}%
  \BibitemOpen
  \bibfield  {author} {\bibinfo {author} {\bibfnamefont {K.}~\bibnamefont
  {Takahashi}}, \bibinfo {author} {\bibfnamefont {C.~R.~W.}\ \bibnamefont
  {Steward}}, \bibinfo {author} {\bibfnamefont {M.}~\bibnamefont {Ogata}},
  \bibinfo {author} {\bibfnamefont {R.~M.}\ \bibnamefont {Fernandes}},\ and\
  \bibinfo {author} {\bibfnamefont {J.}~\bibnamefont {Schmalian}},\ }\bibfield
  {title} {\bibinfo {title} {{Elasto-Hall conductivity and the anomalous Hall
  effect in altermagnets}},\ }\href
  {https://doi.org/10.1103/PhysRevB.111.184408} {\bibfield  {journal} {\bibinfo
   {journal} {Phys. Rev. B}\ }\textbf {\bibinfo {volume} {111}},\ \bibinfo
  {pages} {184408} (\bibinfo {year} {2025})}\BibitemShut {NoStop}%
\bibitem [{\citenamefont {Benny}\ \emph {et~al.}(2026)\citenamefont {Benny},
  \citenamefont {Gong}, \citenamefont {Jamroszczyk}, \citenamefont
  {Fakhredine}, \citenamefont {Cuono}, \citenamefont {Islam}, \citenamefont
  {Skolimowski},\ and\ \citenamefont {Autieri}}]{Benny2026Feb}%
  \BibitemOpen
  \bibfield  {author} {\bibinfo {author} {\bibfnamefont {M.}~\bibnamefont
  {Benny}}, \bibinfo {author} {\bibfnamefont {X.}~\bibnamefont {Gong}},
  \bibinfo {author} {\bibfnamefont {K.}~\bibnamefont {Jamroszczyk}}, \bibinfo
  {author} {\bibfnamefont {A.}~\bibnamefont {Fakhredine}}, \bibinfo {author}
  {\bibfnamefont {G.}~\bibnamefont {Cuono}}, \bibinfo {author} {\bibfnamefont
  {R.}~\bibnamefont {Islam}}, \bibinfo {author} {\bibfnamefont
  {J.}~\bibnamefont {Skolimowski}},\ and\ \bibinfo {author} {\bibfnamefont
  {C.}~\bibnamefont {Autieri}},\ }\bibfield  {title} {\bibinfo {title}
  {{Staggered Dzyaloshinskii-Moriya and canting angle in centrosymmetric
  altermagnetic and ferromagnetic phases: influence on the anomalous Hall
  effect and Weyl points}},\ }\bibfield  {journal} {\bibinfo  {journal}
  {arXiv}\ }\href {https://doi.org/10.48550/arXiv.2602.10879}
  {10.48550/arXiv.2602.10879} (\bibinfo {year} {2026}),\ \Eprint
  {https://arxiv.org/abs/2602.10879} {2602.10879} \BibitemShut {NoStop}%
\bibitem [{\citenamefont {Fakhredine}\ \emph {et~al.}(2023)\citenamefont
  {Fakhredine}, \citenamefont {Sattigeri}, \citenamefont {Cuono},\ and\
  \citenamefont {Autieri}}]{Fakhredine2023Sep}%
  \BibitemOpen
  \bibfield  {author} {\bibinfo {author} {\bibfnamefont {A.}~\bibnamefont
  {Fakhredine}}, \bibinfo {author} {\bibfnamefont {R.~M.}\ \bibnamefont
  {Sattigeri}}, \bibinfo {author} {\bibfnamefont {G.}~\bibnamefont {Cuono}},\
  and\ \bibinfo {author} {\bibfnamefont {C.}~\bibnamefont {Autieri}},\
  }\bibfield  {title} {\bibinfo {title} {{Interplay between altermagnetism and
  nonsymmorphic symmetries generating large anomalous Hall conductivity by
  semi-Dirac points induced anticrossings}},\ }\href
  {https://doi.org/10.1103/PhysRevB.108.115138} {\bibfield  {journal} {\bibinfo
   {journal} {Phys. Rev. B}\ }\textbf {\bibinfo {volume} {108}},\ \bibinfo
  {pages} {115138} (\bibinfo {year} {2023})}\BibitemShut {NoStop}%
\bibitem [{\citenamefont {Shao}\ \emph {et~al.}(2021)\citenamefont {Shao},
  \citenamefont {Zhang}, \citenamefont {Li}, \citenamefont {Eom},\ and\
  \citenamefont {Tsymbal}}]{Shao2021Dec}%
  \BibitemOpen
  \bibfield  {author} {\bibinfo {author} {\bibfnamefont {D.-F.}\ \bibnamefont
  {Shao}}, \bibinfo {author} {\bibfnamefont {S.-H.}\ \bibnamefont {Zhang}},
  \bibinfo {author} {\bibfnamefont {M.}~\bibnamefont {Li}}, \bibinfo {author}
  {\bibfnamefont {C.-B.}\ \bibnamefont {Eom}},\ and\ \bibinfo {author}
  {\bibfnamefont {E.~Y.}\ \bibnamefont {Tsymbal}},\ }\bibfield  {title}
  {\bibinfo {title} {{Spin-neutral currents for spintronics}},\ }\href
  {https://doi.org/10.1038/s41467-021-26915-3} {\bibfield  {journal} {\bibinfo
  {journal} {Nat. Commun.}\ }\textbf {\bibinfo {volume} {12}},\ \bibinfo
  {pages} {7061} (\bibinfo {year} {2021})}\BibitemShut {NoStop}%
\bibitem [{\citenamefont {Ma}\ \emph {et~al.}(2021)\citenamefont {Ma},
  \citenamefont {Hu}, \citenamefont {Li}, \citenamefont {Liu}, \citenamefont
  {Yao}, \citenamefont {Jia},\ and\ \citenamefont {Liu}}]{Ma2021May}%
  \BibitemOpen
  \bibfield  {author} {\bibinfo {author} {\bibfnamefont {H.-Y.}\ \bibnamefont
  {Ma}}, \bibinfo {author} {\bibfnamefont {M.}~\bibnamefont {Hu}}, \bibinfo
  {author} {\bibfnamefont {N.}~\bibnamefont {Li}}, \bibinfo {author}
  {\bibfnamefont {J.}~\bibnamefont {Liu}}, \bibinfo {author} {\bibfnamefont
  {W.}~\bibnamefont {Yao}}, \bibinfo {author} {\bibfnamefont {J.-F.}\
  \bibnamefont {Jia}},\ and\ \bibinfo {author} {\bibfnamefont {J.}~\bibnamefont
  {Liu}},\ }\bibfield  {title} {\bibinfo {title} {{Multifunctional
  antiferromagnetic materials with giant piezomagnetism and noncollinear spin
  current}},\ }\href {https://doi.org/10.1038/s41467-021-23127-7} {\bibfield
  {journal} {\bibinfo  {journal} {Nat. Commun.}\ }\textbf {\bibinfo {volume}
  {12}},\ \bibinfo {pages} {2846} (\bibinfo {year} {2021})}\BibitemShut
  {NoStop}%
\bibitem [{\citenamefont {Radhakrishnan}\ \emph {et~al.}(2026)\citenamefont
  {Radhakrishnan}, \citenamefont {Bell}, \citenamefont {Ortix},\ and\
  \citenamefont {Venderbos}}]{Radhakrishnan2026Feb}%
  \BibitemOpen
  \bibfield  {author} {\bibinfo {author} {\bibfnamefont {H.}~\bibnamefont
  {Radhakrishnan}}, \bibinfo {author} {\bibfnamefont {B.}~\bibnamefont {Bell}},
  \bibinfo {author} {\bibfnamefont {C.}~\bibnamefont {Ortix}},\ and\ \bibinfo
  {author} {\bibfnamefont {J.~W.~F.}\ \bibnamefont {Venderbos}},\ }\bibfield
  {title} {\bibinfo {title} {{Topological piezomagnetic effect in
  two-dimensional Dirac quadrupole altermagnets}},\ }\bibfield  {journal}
  {\bibinfo  {journal} {arXiv}\ }\href
  {https://doi.org/10.48550/arXiv.2602.05894} {10.48550/arXiv.2602.05894}
  (\bibinfo {year} {2026}),\ \Eprint {https://arxiv.org/abs/2602.05894}
  {2602.05894} \BibitemShut {NoStop}%
\bibitem [{\citenamefont {Xu}\ and\ \citenamefont {Yang}(2025)}]{Xu2025Aug}%
  \BibitemOpen
  \bibfield  {author} {\bibinfo {author} {\bibfnamefont {X.}~\bibnamefont
  {Xu}}\ and\ \bibinfo {author} {\bibfnamefont {L.}~\bibnamefont {Yang}},\
  }\bibfield  {title} {\bibinfo {title} {{Alterpiezoresponse in Two-Dimensional
  Lieb-Lattice Altermagnets}},\ }\href
  {https://doi.org/10.1021/acs.nanolett.5c02295} {\bibfield  {journal}
  {\bibinfo  {journal} {Nano Lett.}\ }\textbf {\bibinfo {volume} {25}},\
  \bibinfo {pages} {11870} (\bibinfo {year} {2025})}\BibitemShut {NoStop}%
\bibitem [{\citenamefont {Bai}\ \emph {et~al.}(2024)\citenamefont {Bai},
  \citenamefont {Feng}, \citenamefont {Liu}, \citenamefont
  {{\ifmmode\check{S}\else\v{S}\fi}mejkal}, \citenamefont {Mokrousov},\ and\
  \citenamefont {Yao}}]{Bai2024Dec}%
  \BibitemOpen
  \bibfield  {author} {\bibinfo {author} {\bibfnamefont {L.}~\bibnamefont
  {Bai}}, \bibinfo {author} {\bibfnamefont {W.}~\bibnamefont {Feng}}, \bibinfo
  {author} {\bibfnamefont {S.}~\bibnamefont {Liu}}, \bibinfo {author}
  {\bibfnamefont {L.}~\bibnamefont {{\ifmmode\check{S}\else\v{S}\fi}mejkal}},
  \bibinfo {author} {\bibfnamefont {Y.}~\bibnamefont {Mokrousov}},\ and\
  \bibinfo {author} {\bibfnamefont {Y.}~\bibnamefont {Yao}},\ }\bibfield
  {title} {\bibinfo {title} {{Altermagnetism: Exploring New Frontiers in
  Magnetism and Spintronics}},\ }\href {https://doi.org/10.1002/adfm.202409327}
  {\bibfield  {journal} {\bibinfo  {journal} {Adv. Funct. Mater.}\ }\textbf
  {\bibinfo {volume} {34}},\ \bibinfo {pages} {2409327} (\bibinfo {year}
  {2024})}\BibitemShut {NoStop}%
\bibitem [{\citenamefont {Song}\ \emph {et~al.}(2025)\citenamefont {Song},
  \citenamefont {Bai}, \citenamefont {Zhou}, \citenamefont {Han}, \citenamefont
  {Reichlova}, \citenamefont {Dil}, \citenamefont {Liu}, \citenamefont {Chen},\
  and\ \citenamefont {Pan}}]{Song2025Jun}%
  \BibitemOpen
  \bibfield  {author} {\bibinfo {author} {\bibfnamefont {C.}~\bibnamefont
  {Song}}, \bibinfo {author} {\bibfnamefont {H.}~\bibnamefont {Bai}}, \bibinfo
  {author} {\bibfnamefont {Z.}~\bibnamefont {Zhou}}, \bibinfo {author}
  {\bibfnamefont {L.}~\bibnamefont {Han}}, \bibinfo {author} {\bibfnamefont
  {H.}~\bibnamefont {Reichlova}}, \bibinfo {author} {\bibfnamefont {J.~H.}\
  \bibnamefont {Dil}}, \bibinfo {author} {\bibfnamefont {J.}~\bibnamefont
  {Liu}}, \bibinfo {author} {\bibfnamefont {X.}~\bibnamefont {Chen}},\ and\
  \bibinfo {author} {\bibfnamefont {F.}~\bibnamefont {Pan}},\ }\bibfield
  {title} {\bibinfo {title} {{Altermagnets as a new class of functional
  materials}},\ }\href {https://doi.org/10.1038/s41578-025-00779-1} {\bibfield
  {journal} {\bibinfo  {journal} {Nat. Rev. Mater.}\ }\textbf {\bibinfo
  {volume} {10}},\ \bibinfo {pages} {473} (\bibinfo {year} {2025})}\BibitemShut
  {NoStop}%
\bibitem [{\citenamefont {Amin}\ \emph {et~al.}(2024)\citenamefont {Amin},
  \citenamefont {Dal~Din}, \citenamefont {Golias}, \citenamefont {Niu},
  \citenamefont {Zakharov}, \citenamefont {Fromage}, \citenamefont {Fields},
  \citenamefont {Heywood}, \citenamefont {Cousins}, \citenamefont
  {Maccherozzi}, \citenamefont {Krempask{\'y}}, \citenamefont {Dil},
  \citenamefont {Kriegner}, \citenamefont {Kiraly}, \citenamefont {Campion},
  \citenamefont {Rushforth}, \citenamefont {Edmonds}, \citenamefont {Dhesi},
  \citenamefont {{\v{S}}mejkal}, \citenamefont {Jungwirth},\ and\ \citenamefont
  {Wadley}}]{Amin2024}%
  \BibitemOpen
  \bibfield  {author} {\bibinfo {author} {\bibfnamefont {O.~J.}\ \bibnamefont
  {Amin}}, \bibinfo {author} {\bibfnamefont {A.}~\bibnamefont {Dal~Din}},
  \bibinfo {author} {\bibfnamefont {E.}~\bibnamefont {Golias}}, \bibinfo
  {author} {\bibfnamefont {Y.}~\bibnamefont {Niu}}, \bibinfo {author}
  {\bibfnamefont {A.}~\bibnamefont {Zakharov}}, \bibinfo {author}
  {\bibfnamefont {S.~C.}\ \bibnamefont {Fromage}}, \bibinfo {author}
  {\bibfnamefont {C.~J.~B.}\ \bibnamefont {Fields}}, \bibinfo {author}
  {\bibfnamefont {S.~L.}\ \bibnamefont {Heywood}}, \bibinfo {author}
  {\bibfnamefont {R.~B.}\ \bibnamefont {Cousins}}, \bibinfo {author}
  {\bibfnamefont {F.}~\bibnamefont {Maccherozzi}}, \bibinfo {author}
  {\bibfnamefont {J.}~\bibnamefont {Krempask{\'y}}}, \bibinfo {author}
  {\bibfnamefont {J.~H.}\ \bibnamefont {Dil}}, \bibinfo {author} {\bibfnamefont
  {D.}~\bibnamefont {Kriegner}}, \bibinfo {author} {\bibfnamefont
  {B.}~\bibnamefont {Kiraly}}, \bibinfo {author} {\bibfnamefont {R.~P.}\
  \bibnamefont {Campion}}, \bibinfo {author} {\bibfnamefont {A.~W.}\
  \bibnamefont {Rushforth}}, \bibinfo {author} {\bibfnamefont {K.~W.}\
  \bibnamefont {Edmonds}}, \bibinfo {author} {\bibfnamefont {S.~S.}\
  \bibnamefont {Dhesi}}, \bibinfo {author} {\bibfnamefont {L.}~\bibnamefont
  {{\v{S}}mejkal}}, \bibinfo {author} {\bibfnamefont {T.}~\bibnamefont
  {Jungwirth}},\ and\ \bibinfo {author} {\bibfnamefont {P.}~\bibnamefont
  {Wadley}},\ }\bibfield  {title} {\bibinfo {title} {{Nanoscale imaging and
  control of altermagnetism in MnTe}},\ }\href
  {https://doi.org/10.1038/s41586-024-08234-x} {\bibfield  {journal} {\bibinfo
  {journal} {Nature}\ }\textbf {\bibinfo {volume} {636}},\ \bibinfo {pages}
  {348} (\bibinfo {year} {2024})}\BibitemShut {NoStop}%
\bibitem [{\citenamefont {Gu}\ \emph {et~al.}(2026)\citenamefont {Gu},
  \citenamefont {Hu}, \citenamefont {Song}, \citenamefont {Wang}, \citenamefont
  {Wang}, \citenamefont {Zhang}, \citenamefont {Zhao}, \citenamefont {Li},
  \citenamefont {Jin}, \citenamefont {Zhang}, \citenamefont {Chen},
  \citenamefont {Weng}, \citenamefont {Wei},\ and\ \citenamefont
  {Qian}}]{Gu_Realspace_2026}%
  \BibitemOpen
  \bibfield  {author} {\bibinfo {author} {\bibfnamefont {J.-C.}\ \bibnamefont
  {Gu}}, \bibinfo {author} {\bibfnamefont {M.}~\bibnamefont {Hu}}, \bibinfo
  {author} {\bibfnamefont {Z.}~\bibnamefont {Song}}, \bibinfo {author}
  {\bibfnamefont {L.}~\bibnamefont {Wang}}, \bibinfo {author} {\bibfnamefont
  {L.}~\bibnamefont {Wang}}, \bibinfo {author} {\bibfnamefont {J.}~\bibnamefont
  {Zhang}}, \bibinfo {author} {\bibfnamefont {J.}~\bibnamefont {Zhao}},
  \bibinfo {author} {\bibfnamefont {H.}~\bibnamefont {Li}}, \bibinfo {author}
  {\bibfnamefont {S.}~\bibnamefont {Jin}}, \bibinfo {author} {\bibfnamefont
  {X.-D.}\ \bibnamefont {Zhang}}, \bibinfo {author} {\bibfnamefont
  {G.}~\bibnamefont {Chen}}, \bibinfo {author} {\bibfnamefont {H.}~\bibnamefont
  {Weng}}, \bibinfo {author} {\bibfnamefont {Z.}~\bibnamefont {Wei}},\ and\
  \bibinfo {author} {\bibfnamefont {T.}~\bibnamefont {Qian}},\ }\bibfield
  {title} {\bibinfo {title} {Real-space identification of distinct magnetic
  configurations in a candidate d-wave altermagnet},\ }\bibfield  {journal}
  {\bibinfo  {journal} {arXiv}\ }\href
  {https://doi.org/10.48550/arXiv.2606.29140} {10.48550/arXiv.2606.29140}
  (\bibinfo {year} {2026}),\ \Eprint {https://arxiv.org/abs/2606.29140}
  {2606.29140 [cond-mat.mtrl-sci]} \BibitemShut {NoStop}%
\bibitem [{\citenamefont {Mu}\ \emph {et~al.}(2026)\citenamefont {Mu},
  \citenamefont {Jiang}, \citenamefont {Duan}, \citenamefont {Xu},
  \citenamefont {Cheng}, \citenamefont {Xiao}, \citenamefont {Han},
  \citenamefont {Liang}, \citenamefont {Luo}, \citenamefont {Kong},
  \citenamefont {Wang}, \citenamefont {Liu}, \citenamefont {Zhong},
  \citenamefont {Zhong}, \citenamefont {Gu}, \citenamefont {Lv},\ and\
  \citenamefont {Ding}}]{Mu2026Apr}%
  \BibitemOpen
  \bibfield  {author} {\bibinfo {author} {\bibfnamefont {D.}~\bibnamefont
  {Mu}}, \bibinfo {author} {\bibfnamefont {B.}~\bibnamefont {Jiang}}, \bibinfo
  {author} {\bibfnamefont {Q.}~\bibnamefont {Duan}}, \bibinfo {author}
  {\bibfnamefont {Z.}~\bibnamefont {Xu}}, \bibinfo {author} {\bibfnamefont
  {X.}~\bibnamefont {Cheng}}, \bibinfo {author} {\bibfnamefont
  {Y.}~\bibnamefont {Xiao}}, \bibinfo {author} {\bibfnamefont {X.}~\bibnamefont
  {Han}}, \bibinfo {author} {\bibfnamefont {X.}~\bibnamefont {Liang}}, \bibinfo
  {author} {\bibfnamefont {Z.}~\bibnamefont {Luo}}, \bibinfo {author}
  {\bibfnamefont {R.~L.}\ \bibnamefont {Kong}}, \bibinfo {author}
  {\bibfnamefont {Q.}~\bibnamefont {Wang}}, \bibinfo {author} {\bibfnamefont
  {J.}~\bibnamefont {Liu}}, \bibinfo {author} {\bibfnamefont {J.}~\bibnamefont
  {Zhong}}, \bibinfo {author} {\bibfnamefont {R.}~\bibnamefont {Zhong}},
  \bibinfo {author} {\bibfnamefont {Q.}~\bibnamefont {Gu}}, \bibinfo {author}
  {\bibfnamefont {B.}~\bibnamefont {Lv}},\ and\ \bibinfo {author}
  {\bibfnamefont {H.}~\bibnamefont {Ding}},\ }\bibfield  {title} {\bibinfo
  {title} {{Direct observation of quadruple spin-texture locking in a 2D d-wave
  altermagnet}},\ }\bibfield  {journal} {\bibinfo  {journal} {arXiv}\ }\href
  {https://doi.org/10.48550/arXiv.2604.18337} {10.48550/arXiv.2604.18337}
  (\bibinfo {year} {2026}),\ \Eprint {https://arxiv.org/abs/2604.18337}
  {2604.18337} \BibitemShut {NoStop}%
\bibitem [{\citenamefont {Fu}\ \emph {et~al.}(2025)\citenamefont {Fu},
  \citenamefont {Yang}, \citenamefont {Xiao}, \citenamefont {Wang},
  \citenamefont {Wang}, \citenamefont {Yao}, \citenamefont {Xue},\ and\
  \citenamefont {Li}}]{Fu2025Dec}%
  \BibitemOpen
  \bibfield  {author} {\bibinfo {author} {\bibfnamefont {D.}~\bibnamefont
  {Fu}}, \bibinfo {author} {\bibfnamefont {L.}~\bibnamefont {Yang}}, \bibinfo
  {author} {\bibfnamefont {K.}~\bibnamefont {Xiao}}, \bibinfo {author}
  {\bibfnamefont {Y.}~\bibnamefont {Wang}}, \bibinfo {author} {\bibfnamefont
  {Z.}~\bibnamefont {Wang}}, \bibinfo {author} {\bibfnamefont {Y.}~\bibnamefont
  {Yao}}, \bibinfo {author} {\bibfnamefont {Q.-K.}\ \bibnamefont {Xue}},\ and\
  \bibinfo {author} {\bibfnamefont {W.}~\bibnamefont {Li}},\ }\bibfield
  {title} {\bibinfo {title} {{Atomic-scale visualization of d-wave
  altermagnetism}},\ }\bibfield  {journal} {\bibinfo  {journal} {arXiv}\ }\href
  {https://doi.org/10.48550/arXiv.2512.24114} {10.48550/arXiv.2512.24114}
  (\bibinfo {year} {2025}),\ \Eprint {https://arxiv.org/abs/2512.24114}
  {2512.24114} \BibitemShut {NoStop}%
\bibitem [{\citenamefont {Wang}\ \emph {et~al.}(2025)\citenamefont {Wang},
  \citenamefont {Yu}, \citenamefont {Cheng}, \citenamefont {Xiao},
  \citenamefont {Ma}, \citenamefont {Quan}, \citenamefont {Song}, \citenamefont
  {Zhang}, \citenamefont {Zhang}, \citenamefont {Ma}, \citenamefont {Liu},
  \citenamefont {Yadav}, \citenamefont {Shi}, \citenamefont {Wang},
  \citenamefont {Niu}, \citenamefont {Gao}, \citenamefont {Xiang},
  \citenamefont {Liu}, \citenamefont {Wang},\ and\ \citenamefont
  {Chen}}]{Wang2025Dec}%
  \BibitemOpen
  \bibfield  {author} {\bibinfo {author} {\bibfnamefont {Z.}~\bibnamefont
  {Wang}}, \bibinfo {author} {\bibfnamefont {S.}~\bibnamefont {Yu}}, \bibinfo
  {author} {\bibfnamefont {X.}~\bibnamefont {Cheng}}, \bibinfo {author}
  {\bibfnamefont {X.}~\bibnamefont {Xiao}}, \bibinfo {author} {\bibfnamefont
  {W.}~\bibnamefont {Ma}}, \bibinfo {author} {\bibfnamefont {F.}~\bibnamefont
  {Quan}}, \bibinfo {author} {\bibfnamefont {H.}~\bibnamefont {Song}}, \bibinfo
  {author} {\bibfnamefont {K.}~\bibnamefont {Zhang}}, \bibinfo {author}
  {\bibfnamefont {Y.}~\bibnamefont {Zhang}}, \bibinfo {author} {\bibfnamefont
  {Y.}~\bibnamefont {Ma}}, \bibinfo {author} {\bibfnamefont {W.}~\bibnamefont
  {Liu}}, \bibinfo {author} {\bibfnamefont {P.}~\bibnamefont {Yadav}}, \bibinfo
  {author} {\bibfnamefont {X.}~\bibnamefont {Shi}}, \bibinfo {author}
  {\bibfnamefont {Z.}~\bibnamefont {Wang}}, \bibinfo {author} {\bibfnamefont
  {Q.}~\bibnamefont {Niu}}, \bibinfo {author} {\bibfnamefont {Y.}~\bibnamefont
  {Gao}}, \bibinfo {author} {\bibfnamefont {B.}~\bibnamefont {Xiang}}, \bibinfo
  {author} {\bibfnamefont {J.}~\bibnamefont {Liu}}, \bibinfo {author}
  {\bibfnamefont {Z.}~\bibnamefont {Wang}},\ and\ \bibinfo {author}
  {\bibfnamefont {X.}~\bibnamefont {Chen}},\ }\bibfield  {title} {\bibinfo
  {title} {{Atomic-scale spin sensing of a 2D $d$-wave altermagnet via helical
  tunneling}},\ }\bibfield  {journal} {\bibinfo  {journal} {arXiv}\ }\href
  {https://doi.org/10.48550/arXiv.2512.23290} {10.48550/arXiv.2512.23290}
  (\bibinfo {year} {2025}),\ \Eprint {https://arxiv.org/abs/2512.23290}
  {2512.23290} \BibitemShut {NoStop}%
\bibitem [{\citenamefont {Yang}\ \emph {et~al.}(2026)\citenamefont {Yang},
  \citenamefont {Li}, \citenamefont {Wang}, \citenamefont {Zhao}, \citenamefont
  {Wan}, \citenamefont {Gui}, \citenamefont {Zeng}, \citenamefont {Cao},
  \citenamefont {Hu}, \citenamefont {Chen}, \citenamefont {Liu}, \citenamefont
  {Song}, \citenamefont {Liu}, \citenamefont {Hu}, \citenamefont {Jiao},\ and\
  \citenamefont {Yuan}}]{Yang2026Mar}%
  \BibitemOpen
  \bibfield  {author} {\bibinfo {author} {\bibfnamefont {G.}~\bibnamefont
  {Yang}}, \bibinfo {author} {\bibfnamefont {C.}~\bibnamefont {Li}}, \bibinfo
  {author} {\bibfnamefont {C.}~\bibnamefont {Wang}}, \bibinfo {author}
  {\bibfnamefont {X.}~\bibnamefont {Zhao}}, \bibinfo {author} {\bibfnamefont
  {Y.}~\bibnamefont {Wan}}, \bibinfo {author} {\bibfnamefont {H.}~\bibnamefont
  {Gui}}, \bibinfo {author} {\bibfnamefont {G.}~\bibnamefont {Zeng}}, \bibinfo
  {author} {\bibfnamefont {S.}~\bibnamefont {Cao}}, \bibinfo {author}
  {\bibfnamefont {C.}~\bibnamefont {Hu}}, \bibinfo {author} {\bibfnamefont
  {D.}~\bibnamefont {Chen}}, \bibinfo {author} {\bibfnamefont {Y.}~\bibnamefont
  {Liu}}, \bibinfo {author} {\bibfnamefont {Y.}~\bibnamefont {Song}}, \bibinfo
  {author} {\bibfnamefont {F.}~\bibnamefont {Liu}}, \bibinfo {author}
  {\bibfnamefont {L.-H.}\ \bibnamefont {Hu}}, \bibinfo {author} {\bibfnamefont
  {L.}~\bibnamefont {Jiao}},\ and\ \bibinfo {author} {\bibfnamefont
  {H.}~\bibnamefont {Yuan}},\ }\bibfield  {title} {\bibinfo {title}
  {{Visualizing spin-polarization of an altermagnet KV$_2$Se$_2$O via
  spin-selective tunneling}},\ }\bibfield  {journal} {\bibinfo  {journal}
  {arXiv}\ }\href {https://doi.org/10.48550/arXiv.2603.21969}
  {10.48550/arXiv.2603.21969} (\bibinfo {year} {2026}),\ \Eprint
  {https://arxiv.org/abs/2603.21969} {2603.21969} \BibitemShut {NoStop}%
\bibitem [{\citenamefont {Schrade}\ and\ \citenamefont
  {Scheurer}(2026)}]{Schrade2026Feb}%
  \BibitemOpen
  \bibfield  {author} {\bibinfo {author} {\bibfnamefont {C.}~\bibnamefont
  {Schrade}}\ and\ \bibinfo {author} {\bibfnamefont {M.~S.}\ \bibnamefont
  {Scheurer}},\ }\bibfield  {title} {\bibinfo {title} {Altermagnetic spin
  textures: {{Emergent}} electrodynamics, quantum geometry, and probes},\
  }\href {https://doi.org/10.1126/sciadv.aeh1411} {\bibfield  {journal}
  {\bibinfo  {journal} {Sci. Adv.}\ }\textbf {\bibinfo {volume} {12}},\
  \bibinfo {pages} {eaeh1411} (\bibinfo {year} {2026})}\BibitemShut {NoStop}%
\bibitem [{\citenamefont {Maiani}(2026)}]{Maiani_emergent2026}%
  \BibitemOpen
  \bibfield  {author} {\bibinfo {author} {\bibfnamefont {A.}~\bibnamefont
  {Maiani}},\ }\bibfield  {title} {\bibinfo {title} {Emergent gauge fields and
  linear dichroism in spin-textured altermagnets},\ }\href
  {https://doi.org/10.1103/phr7-1zy5} {\bibfield  {journal} {\bibinfo
  {journal} {Phys. Rev. Lett.}\ }\textbf {\bibinfo {volume} {137}},\ \bibinfo
  {pages} {136703} (\bibinfo {year} {2026})}\BibitemShut {NoStop}%
\bibitem [{\citenamefont {Dar}\ \emph {et~al.}(2026)\citenamefont {Dar},
  \citenamefont {Scheurer},\ and\ \citenamefont {Schrade}}]{Dar2026Jul}%
  \BibitemOpen
  \bibfield  {author} {\bibinfo {author} {\bibfnamefont {Y.}~\bibnamefont
  {Dar}}, \bibinfo {author} {\bibfnamefont {M.~S.}\ \bibnamefont {Scheurer}},\
  and\ \bibinfo {author} {\bibfnamefont {C.}~\bibnamefont {Schrade}},\
  }\bibfield  {title} {\bibinfo {title} {{Altermagnetic spin textures coupled
  to superconductors: Domain wall spin-triplet superconductivity and
  supercurrent-induced torques}},\ }\bibfield  {journal} {\bibinfo  {journal}
  {arXiv}\ }\href {https://doi.org/10.48550/arXiv.2607.15249}
  {10.48550/arXiv.2607.15249} (\bibinfo {year} {2026}),\ \Eprint
  {https://arxiv.org/abs/2607.15249} {2607.15249} \BibitemShut {NoStop}%
\bibitem [{\citenamefont {Peschanska}\ \emph {et~al.}(2026)\citenamefont
  {Peschanska}, \citenamefont {van~den Brink},\ and\ \citenamefont
  {Kravchuk}}]{Peschanska2026Jun}%
  \BibitemOpen
  \bibfield  {author} {\bibinfo {author} {\bibfnamefont {O.}~\bibnamefont
  {Peschanska}}, \bibinfo {author} {\bibfnamefont {J.}~\bibnamefont {van~den
  Brink}},\ and\ \bibinfo {author} {\bibfnamefont {V.~P.}\ \bibnamefont
  {Kravchuk}},\ }\bibfield  {title} {\bibinfo {title} {{Propagation and
  localization of spin excitations at altermagnetic domain walls}},\ }\bibfield
   {journal} {\bibinfo  {journal} {arXiv}\ }\href
  {https://doi.org/10.48550/arXiv.2606.10604} {10.48550/arXiv.2606.10604}
  (\bibinfo {year} {2026}),\ \Eprint {https://arxiv.org/abs/2606.10604}
  {2606.10604} \BibitemShut {NoStop}%
\bibitem [{\citenamefont {Kravchuk}\ \emph {et~al.}(2025)\citenamefont
  {Kravchuk}, \citenamefont {Yershov}, \citenamefont {Facio}, \citenamefont
  {Guo}, \citenamefont {Janson}, \citenamefont {Gomonay}, \citenamefont
  {Sinova},\ and\ \citenamefont {van~den Brink}}]{Kravchuk2025Apr}%
  \BibitemOpen
  \bibfield  {author} {\bibinfo {author} {\bibfnamefont {V.~P.}\ \bibnamefont
  {Kravchuk}}, \bibinfo {author} {\bibfnamefont {K.~V.}\ \bibnamefont
  {Yershov}}, \bibinfo {author} {\bibfnamefont {J.~I.}\ \bibnamefont {Facio}},
  \bibinfo {author} {\bibfnamefont {Y.}~\bibnamefont {Guo}}, \bibinfo {author}
  {\bibfnamefont {O.}~\bibnamefont {Janson}}, \bibinfo {author} {\bibfnamefont
  {O.}~\bibnamefont {Gomonay}}, \bibinfo {author} {\bibfnamefont
  {J.}~\bibnamefont {Sinova}},\ and\ \bibinfo {author} {\bibfnamefont
  {J.}~\bibnamefont {van~den Brink}},\ }\bibfield  {title} {\bibinfo {title}
  {Chiral magnetic excitations and domain textures of $g$-wave altermagnets},\
  }\href {https://doi.org/10.1103/zn8d-ft9b} {\bibfield  {journal} {\bibinfo
  {journal} {Phys. Rev. B}\ }\textbf {\bibinfo {volume} {112}},\ \bibinfo
  {pages} {144421} (\bibinfo {year} {2025})}\BibitemShut {NoStop}%
\bibitem [{\citenamefont {Zeng}\ \emph {et~al.}(2026)\citenamefont {Zeng},
  \citenamefont {Jin},\ and\ \citenamefont {Yan}}]{Zeng2026}%
  \BibitemOpen
  \bibfield  {author} {\bibinfo {author} {\bibfnamefont {Z.}~\bibnamefont
  {Zeng}}, \bibinfo {author} {\bibfnamefont {Z.}~\bibnamefont {Jin}},\ and\
  \bibinfo {author} {\bibfnamefont {P.}~\bibnamefont {Yan}},\ }\bibfield
  {title} {\bibinfo {title} {{Alignment-dependent gapless chiral split magnons
  in altermagnetic domain walls}},\ }\href {https://doi.org/10.1103/t6g4-gk34}
  {\bibfield  {journal} {\bibinfo  {journal} {Phys. Rev. B}\ }\textbf {\bibinfo
  {volume} {113}},\ \bibinfo {pages} {054401} (\bibinfo {year}
  {2026})}\BibitemShut {NoStop}%
\bibitem [{\citenamefont {Sorn}\ and\ \citenamefont
  {Mokrousov}(2025)}]{Sorn2025Dec}%
  \BibitemOpen
  \bibfield  {author} {\bibinfo {author} {\bibfnamefont {S.}~\bibnamefont
  {Sorn}}\ and\ \bibinfo {author} {\bibfnamefont {Y.}~\bibnamefont
  {Mokrousov}},\ }\bibfield  {title} {\bibinfo {title} {Activation of anomalous
  {H}all effect and orbital magnetization by domain walls in altermagnets},\
  }\href {https://doi.org/10.1103/vzmh-mxlz} {\bibfield  {journal} {\bibinfo
  {journal} {Phys. Rev. B}\ }\textbf {\bibinfo {volume} {112}},\ \bibinfo
  {pages} {245115} (\bibinfo {year} {2025})}\BibitemShut {NoStop}%
\bibitem [{\citenamefont {Gomonay}\ \emph {et~al.}(2024)\citenamefont
  {Gomonay}, \citenamefont {Kravchuk}, \citenamefont {Jaeschke-Ubiergo},
  \citenamefont {Yershov}, \citenamefont {Jungwirth}, \citenamefont
  {{\v{S}}mejkal}, \citenamefont {van~den Brink},\ and\ \citenamefont
  {Sinova}}]{Gomonay2024}%
  \BibitemOpen
  \bibfield  {author} {\bibinfo {author} {\bibfnamefont {O.}~\bibnamefont
  {Gomonay}}, \bibinfo {author} {\bibfnamefont {V.~P.}\ \bibnamefont
  {Kravchuk}}, \bibinfo {author} {\bibfnamefont {R.}~\bibnamefont
  {Jaeschke-Ubiergo}}, \bibinfo {author} {\bibfnamefont {K.~V.}\ \bibnamefont
  {Yershov}}, \bibinfo {author} {\bibfnamefont {T.}~\bibnamefont {Jungwirth}},
  \bibinfo {author} {\bibfnamefont {L.}~\bibnamefont {{\v{S}}mejkal}}, \bibinfo
  {author} {\bibfnamefont {J.}~\bibnamefont {van~den Brink}},\ and\ \bibinfo
  {author} {\bibfnamefont {J.}~\bibnamefont {Sinova}},\ }\bibfield  {title}
  {\bibinfo {title} {Structure, control, and dynamics of altermagnetic
  textures},\ }\href {https://doi.org/10.1038/s44306-024-00042-3} {\bibfield
  {journal} {\bibinfo  {journal} {npj Spintron.}\ }\textbf {\bibinfo {volume}
  {2}},\ \bibinfo {pages} {35} (\bibinfo {year} {2024})}\BibitemShut {NoStop}%
\bibitem [{\citenamefont {Roig}\ \emph {et~al.}(2025)\citenamefont {Roig},
  \citenamefont {Yu}, \citenamefont {Ekman}, \citenamefont {Kreisel},
  \citenamefont {Andersen},\ and\ \citenamefont {Agterberg}}]{Roig2025Jul}%
  \BibitemOpen
  \bibfield  {author} {\bibinfo {author} {\bibfnamefont {M.}~\bibnamefont
  {Roig}}, \bibinfo {author} {\bibfnamefont {Y.}~\bibnamefont {Yu}}, \bibinfo
  {author} {\bibfnamefont {R.~C.}\ \bibnamefont {Ekman}}, \bibinfo {author}
  {\bibfnamefont {A.}~\bibnamefont {Kreisel}}, \bibinfo {author} {\bibfnamefont
  {B.~M.}\ \bibnamefont {Andersen}},\ and\ \bibinfo {author} {\bibfnamefont
  {D.~F.}\ \bibnamefont {Agterberg}},\ }\bibfield  {title} {\bibinfo {title}
  {{Quasisymmetry-Constrained Spin Ferromagnetism in Altermagnets}},\ }\href
  {https://doi.org/10.1103/839n-rckn} {\bibfield  {journal} {\bibinfo
  {journal} {Phys. Rev. Lett.}\ }\textbf {\bibinfo {volume} {135}},\ \bibinfo
  {pages} {016703} (\bibinfo {year} {2025})}\BibitemShut {NoStop}%
\bibitem [{\citenamefont {Brekke}\ \emph {et~al.}(2023)\citenamefont {Brekke},
  \citenamefont {Brataas},\ and\ \citenamefont {Sudb{\o}}}]{Brekke2023Dec}%
  \BibitemOpen
  \bibfield  {author} {\bibinfo {author} {\bibfnamefont {B.}~\bibnamefont
  {Brekke}}, \bibinfo {author} {\bibfnamefont {A.}~\bibnamefont {Brataas}},\
  and\ \bibinfo {author} {\bibfnamefont {A.}~\bibnamefont {Sudb{\o}}},\
  }\bibfield  {title} {\bibinfo {title} {{Two-dimensional altermagnets:
  Superconductivity in a minimal microscopic model}},\ }\href
  {https://doi.org/10.1103/PhysRevB.108.224421} {\bibfield  {journal} {\bibinfo
   {journal} {Phys. Rev. B}\ }\textbf {\bibinfo {volume} {108}},\ \bibinfo
  {pages} {224421} (\bibinfo {year} {2023})}\BibitemShut {NoStop}%
\bibitem [{\citenamefont {Antonenko}\ \emph {et~al.}(2025)\citenamefont
  {Antonenko}, \citenamefont {Fernandes},\ and\ \citenamefont
  {Venderbos}}]{Antonenko2025Mar}%
  \BibitemOpen
  \bibfield  {author} {\bibinfo {author} {\bibfnamefont {D.~S.}\ \bibnamefont
  {Antonenko}}, \bibinfo {author} {\bibfnamefont {R.~M.}\ \bibnamefont
  {Fernandes}},\ and\ \bibinfo {author} {\bibfnamefont {J.~W.~F.}\ \bibnamefont
  {Venderbos}},\ }\bibfield  {title} {\bibinfo {title} {{Mirror Chern Bands and
  Weyl Nodal Loops in Altermagnets}},\ }\href
  {https://doi.org/10.1103/PhysRevLett.134.096703} {\bibfield  {journal}
  {\bibinfo  {journal} {Phys. Rev. Lett.}\ }\textbf {\bibinfo {volume} {134}},\
  \bibinfo {pages} {096703} (\bibinfo {year} {2025})}\BibitemShut {NoStop}%
\bibitem [{\citenamefont {Gondolf}\ \emph {et~al.}(2025)\citenamefont
  {Gondolf}, \citenamefont {Kreisel}, \citenamefont {Roig}, \citenamefont {Yu},
  \citenamefont {Agterberg},\ and\ \citenamefont {Andersen}}]{Gondolf2025May}%
  \BibitemOpen
  \bibfield  {author} {\bibinfo {author} {\bibfnamefont {J.}~\bibnamefont
  {Gondolf}}, \bibinfo {author} {\bibfnamefont {A.}~\bibnamefont {Kreisel}},
  \bibinfo {author} {\bibfnamefont {M.}~\bibnamefont {Roig}}, \bibinfo {author}
  {\bibfnamefont {Y.}~\bibnamefont {Yu}}, \bibinfo {author} {\bibfnamefont
  {D.~F.}\ \bibnamefont {Agterberg}},\ and\ \bibinfo {author} {\bibfnamefont
  {B.~M.}\ \bibnamefont {Andersen}},\ }\bibfield  {title} {\bibinfo {title}
  {{Local signatures of altermagnetism}},\ }\href
  {https://doi.org/10.1103/PhysRevB.111.174436} {\bibfield  {journal} {\bibinfo
   {journal} {Phys. Rev. B}\ }\textbf {\bibinfo {volume} {111}},\ \bibinfo
  {pages} {174436} (\bibinfo {year} {2025})}\BibitemShut {NoStop}%
\bibitem [{\citenamefont {Kaushal}\ and\ \citenamefont
  {Franz}(2025)}]{Kaushal2025Oct}%
  \BibitemOpen
  \bibfield  {author} {\bibinfo {author} {\bibfnamefont {N.}~\bibnamefont
  {Kaushal}}\ and\ \bibinfo {author} {\bibfnamefont {M.}~\bibnamefont
  {Franz}},\ }\bibfield  {title} {\bibinfo {title} {{Altermagnetism in Modified
  Lieb Lattice Hubbard Model}},\ }\href {https://doi.org/10.1103/s31h-hk2v}
  {\bibfield  {journal} {\bibinfo  {journal} {Phys. Rev. Lett.}\ }\textbf
  {\bibinfo {volume} {135}},\ \bibinfo {pages} {156502} (\bibinfo {year}
  {2025})}\BibitemShut {NoStop}%
\bibitem [{\citenamefont {D{\ifmmode\ddot{u}\else\"{u}\fi}rrnagel}\ \emph
  {et~al.}(2025)\citenamefont {D{\ifmmode\ddot{u}\else\"{u}\fi}rrnagel},
  \citenamefont {Hohmann}, \citenamefont {Maity}, \citenamefont {Seufert},
  \citenamefont {Klett}, \citenamefont {Klebl},\ and\ \citenamefont
  {Thomale}}]{Durrnagel2025Jul}%
  \BibitemOpen
  \bibfield  {author} {\bibinfo {author} {\bibfnamefont {M.}~\bibnamefont
  {D{\ifmmode\ddot{u}\else\"{u}\fi}rrnagel}}, \bibinfo {author} {\bibfnamefont
  {H.}~\bibnamefont {Hohmann}}, \bibinfo {author} {\bibfnamefont
  {A.}~\bibnamefont {Maity}}, \bibinfo {author} {\bibfnamefont
  {J.}~\bibnamefont {Seufert}}, \bibinfo {author} {\bibfnamefont
  {M.}~\bibnamefont {Klett}}, \bibinfo {author} {\bibfnamefont
  {L.}~\bibnamefont {Klebl}},\ and\ \bibinfo {author} {\bibfnamefont
  {R.}~\bibnamefont {Thomale}},\ }\bibfield  {title} {\bibinfo {title}
  {{Altermagnetic Phase Transition in a Lieb Metal}},\ }\href
  {https://doi.org/10.1103/2g3v-z76q} {\bibfield  {journal} {\bibinfo
  {journal} {Phys. Rev. Lett.}\ }\textbf {\bibinfo {volume} {135}},\ \bibinfo
  {pages} {036502} (\bibinfo {year} {2025})}\BibitemShut {NoStop}%
\bibitem [{\citenamefont {Huo}\ \emph {et~al.}(2026)\citenamefont {Huo},
  \citenamefont {Zhu}, \citenamefont {Li}, \citenamefont {Feng}, \citenamefont
  {Zhang}, \citenamefont {Yang},\ and\ \citenamefont {Guo}}]{Huo2026Jan}%
  \BibitemOpen
  \bibfield  {author} {\bibinfo {author} {\bibfnamefont {X.}~\bibnamefont
  {Huo}}, \bibinfo {author} {\bibfnamefont {X.}~\bibnamefont {Zhu}}, \bibinfo
  {author} {\bibfnamefont {C.-A.}\ \bibnamefont {Li}}, \bibinfo {author}
  {\bibfnamefont {S.}~\bibnamefont {Feng}}, \bibinfo {author} {\bibfnamefont
  {S.-B.}\ \bibnamefont {Zhang}}, \bibinfo {author} {\bibfnamefont {S.~A.}\
  \bibnamefont {Yang}},\ and\ \bibinfo {author} {\bibfnamefont
  {H.}~\bibnamefont {Guo}},\ }\bibfield  {title} {\bibinfo {title}
  {{Altermagnetism and its induced higher-order topology on the Lieb
  lattice}},\ }\href {https://doi.org/10.1103/9wcm-pmr2} {\bibfield  {journal}
  {\bibinfo  {journal} {Phys. Rev. B}\ }\textbf {\bibinfo {volume} {113}},\
  \bibinfo {pages} {024420} (\bibinfo {year} {2026})}\BibitemShut {NoStop}%
\bibitem [{\citenamefont {Wang}\ \emph {et~al.}(2026)\citenamefont {Wang},
  \citenamefont {Wu},\ and\ \citenamefont {Hu}}]{Wang2026Apr}%
  \BibitemOpen
  \bibfield  {author} {\bibinfo {author} {\bibfnamefont {Q.}~\bibnamefont
  {Wang}}, \bibinfo {author} {\bibfnamefont {R.}~\bibnamefont {Wu}},\ and\
  \bibinfo {author} {\bibfnamefont {J.}~\bibnamefont {Hu}},\ }\bibfield
  {title} {\bibinfo {title} {{Spin-biased quantum spin Hall effect in
  altermagnetic Lieb lattice}},\ }\href {https://doi.org/10.1103/kqwx-v6jv}
  {\bibfield  {journal} {\bibinfo  {journal} {Phys. Rev. B}\ }\textbf {\bibinfo
  {volume} {113}},\ \bibinfo {pages} {L161101} (\bibinfo {year}
  {2026})}\BibitemShut {NoStop}%
\bibitem [{\citenamefont {Wu}\ \emph {et~al.}(2025)\citenamefont {Wu},
  \citenamefont {Wang},\ and\ \citenamefont {Fernandes}}]{Wu2025Oct}%
  \BibitemOpen
  \bibfield  {author} {\bibinfo {author} {\bibfnamefont {Y.-M.}\ \bibnamefont
  {Wu}}, \bibinfo {author} {\bibfnamefont {Y.}~\bibnamefont {Wang}},\ and\
  \bibinfo {author} {\bibfnamefont {R.~M.}\ \bibnamefont {Fernandes}},\
  }\bibfield  {title} {\bibinfo {title} {{Intra-Unit-Cell Singlet Pairing
  Mediated by Altermagnetic Fluctuations}},\ }\href
  {https://doi.org/10.1103/dlpb-gfct} {\bibfield  {journal} {\bibinfo
  {journal} {Phys. Rev. Lett.}\ }\textbf {\bibinfo {volume} {135}},\ \bibinfo
  {pages} {156001} (\bibinfo {year} {2025})}\BibitemShut {NoStop}%
\bibitem [{Note1()}]{Note1}%
  \BibitemOpen
  \bibinfo {note} {Whether these layers order ferro- or antiferromagnetically
  along $c$, and hence whether the bulk crystal is AM, is under debate~\cite
  {Zhang2025Mar,Sun2025Nov,Yang2025Nov}. Our results concern a single
  layer.}\BibitemShut {Stop}%
\bibitem [{\citenamefont {Jiang}\ \emph {et~al.}(2025)\citenamefont {Jiang},
  \citenamefont {Hu}, \citenamefont {Bai}, \citenamefont {Song}, \citenamefont
  {Mu}, \citenamefont {Qu}, \citenamefont {Li}, \citenamefont {Zhu},
  \citenamefont {Pi}, \citenamefont {Wei}, \citenamefont {Sun}, \citenamefont
  {Huang}, \citenamefont {Zheng}, \citenamefont {Peng}, \citenamefont {He},
  \citenamefont {Li}, \citenamefont {Luo}, \citenamefont {Li}, \citenamefont
  {Chen}, \citenamefont {Li}, \citenamefont {Weng},\ and\ \citenamefont
  {Qian}}]{Jiang2025Mar}%
  \BibitemOpen
  \bibfield  {author} {\bibinfo {author} {\bibfnamefont {B.}~\bibnamefont
  {Jiang}}, \bibinfo {author} {\bibfnamefont {M.}~\bibnamefont {Hu}}, \bibinfo
  {author} {\bibfnamefont {J.}~\bibnamefont {Bai}}, \bibinfo {author}
  {\bibfnamefont {Z.}~\bibnamefont {Song}}, \bibinfo {author} {\bibfnamefont
  {C.}~\bibnamefont {Mu}}, \bibinfo {author} {\bibfnamefont {G.}~\bibnamefont
  {Qu}}, \bibinfo {author} {\bibfnamefont {W.}~\bibnamefont {Li}}, \bibinfo
  {author} {\bibfnamefont {W.}~\bibnamefont {Zhu}}, \bibinfo {author}
  {\bibfnamefont {H.}~\bibnamefont {Pi}}, \bibinfo {author} {\bibfnamefont
  {Z.}~\bibnamefont {Wei}}, \bibinfo {author} {\bibfnamefont {Y.-J.}\
  \bibnamefont {Sun}}, \bibinfo {author} {\bibfnamefont {Y.}~\bibnamefont
  {Huang}}, \bibinfo {author} {\bibfnamefont {X.}~\bibnamefont {Zheng}},
  \bibinfo {author} {\bibfnamefont {Y.}~\bibnamefont {Peng}}, \bibinfo {author}
  {\bibfnamefont {L.}~\bibnamefont {He}}, \bibinfo {author} {\bibfnamefont
  {S.}~\bibnamefont {Li}}, \bibinfo {author} {\bibfnamefont {J.}~\bibnamefont
  {Luo}}, \bibinfo {author} {\bibfnamefont {Z.}~\bibnamefont {Li}}, \bibinfo
  {author} {\bibfnamefont {G.}~\bibnamefont {Chen}}, \bibinfo {author}
  {\bibfnamefont {H.}~\bibnamefont {Li}}, \bibinfo {author} {\bibfnamefont
  {H.}~\bibnamefont {Weng}},\ and\ \bibinfo {author} {\bibfnamefont
  {T.}~\bibnamefont {Qian}},\ }\bibfield  {title} {\bibinfo {title} {{A
  metallic room-temperature d-wave altermagnet}},\ }\href
  {https://doi.org/10.1038/s41567-025-02822-y} {\bibfield  {journal} {\bibinfo
  {journal} {Nat. Phys.}\ }\textbf {\bibinfo {volume} {21}},\ \bibinfo {pages}
  {754} (\bibinfo {year} {2025})}\BibitemShut {NoStop}%
\bibitem [{\citenamefont {Zhang}\ \emph {et~al.}(2025)\citenamefont {Zhang},
  \citenamefont {Cheng}, \citenamefont {Yin}, \citenamefont {Liu},
  \citenamefont {Deng}, \citenamefont {Qiao}, \citenamefont {Shi},
  \citenamefont {Zhang}, \citenamefont {Lin}, \citenamefont {Liu},
  \citenamefont {Ye}, \citenamefont {Huang}, \citenamefont {Meng},
  \citenamefont {Zhang}, \citenamefont {Okuda}, \citenamefont {Shimada},
  \citenamefont {Cui}, \citenamefont {Zhao}, \citenamefont {Cao}, \citenamefont
  {Qiao}, \citenamefont {Liu},\ and\ \citenamefont {Chen}}]{Zhang2025Mar}%
  \BibitemOpen
  \bibfield  {author} {\bibinfo {author} {\bibfnamefont {F.}~\bibnamefont
  {Zhang}}, \bibinfo {author} {\bibfnamefont {X.}~\bibnamefont {Cheng}},
  \bibinfo {author} {\bibfnamefont {Z.}~\bibnamefont {Yin}}, \bibinfo {author}
  {\bibfnamefont {C.}~\bibnamefont {Liu}}, \bibinfo {author} {\bibfnamefont
  {L.}~\bibnamefont {Deng}}, \bibinfo {author} {\bibfnamefont {Y.}~\bibnamefont
  {Qiao}}, \bibinfo {author} {\bibfnamefont {Z.}~\bibnamefont {Shi}}, \bibinfo
  {author} {\bibfnamefont {S.}~\bibnamefont {Zhang}}, \bibinfo {author}
  {\bibfnamefont {J.}~\bibnamefont {Lin}}, \bibinfo {author} {\bibfnamefont
  {Z.}~\bibnamefont {Liu}}, \bibinfo {author} {\bibfnamefont {M.}~\bibnamefont
  {Ye}}, \bibinfo {author} {\bibfnamefont {Y.}~\bibnamefont {Huang}}, \bibinfo
  {author} {\bibfnamefont {X.}~\bibnamefont {Meng}}, \bibinfo {author}
  {\bibfnamefont {C.}~\bibnamefont {Zhang}}, \bibinfo {author} {\bibfnamefont
  {T.}~\bibnamefont {Okuda}}, \bibinfo {author} {\bibfnamefont
  {K.}~\bibnamefont {Shimada}}, \bibinfo {author} {\bibfnamefont
  {S.}~\bibnamefont {Cui}}, \bibinfo {author} {\bibfnamefont {Y.}~\bibnamefont
  {Zhao}}, \bibinfo {author} {\bibfnamefont {G.-H.}\ \bibnamefont {Cao}},
  \bibinfo {author} {\bibfnamefont {S.}~\bibnamefont {Qiao}}, \bibinfo {author}
  {\bibfnamefont {J.}~\bibnamefont {Liu}},\ and\ \bibinfo {author}
  {\bibfnamefont {C.}~\bibnamefont {Chen}},\ }\bibfield  {title} {\bibinfo
  {title} {{Crystal-symmetry-paired spin--valley locking in a layered
  room-temperature metallic altermagnet candidate}},\ }\href
  {https://doi.org/10.1038/s41567-025-02864-2} {\bibfield  {journal} {\bibinfo
  {journal} {Nat. Phys.}\ }\textbf {\bibinfo {volume} {21}},\ \bibinfo {pages}
  {760} (\bibinfo {year} {2025})}\BibitemShut {NoStop}%
\bibitem [{\citenamefont {Sun}\ \emph {et~al.}(2025)\citenamefont {Sun},
  \citenamefont {Huang}, \citenamefont {Cheng}, \citenamefont {Zhang},
  \citenamefont {Li}, \citenamefont {Luo}, \citenamefont {Ma}, \citenamefont
  {Yang}, \citenamefont {Yang}, \citenamefont {Chen}, \citenamefont {Sun},
  \citenamefont {Gutmann}, \citenamefont {Capelli}, \citenamefont {Shen},
  \citenamefont {Hao}, \citenamefont {He}, \citenamefont {Chen},\ and\
  \citenamefont {Li}}]{Sun2025Nov}%
  \BibitemOpen
  \bibfield  {author} {\bibinfo {author} {\bibfnamefont {Y.}~\bibnamefont
  {Sun}}, \bibinfo {author} {\bibfnamefont {Y.}~\bibnamefont {Huang}}, \bibinfo
  {author} {\bibfnamefont {J.}~\bibnamefont {Cheng}}, \bibinfo {author}
  {\bibfnamefont {S.}~\bibnamefont {Zhang}}, \bibinfo {author} {\bibfnamefont
  {Z.}~\bibnamefont {Li}}, \bibinfo {author} {\bibfnamefont {H.}~\bibnamefont
  {Luo}}, \bibinfo {author} {\bibfnamefont {X.}~\bibnamefont {Ma}}, \bibinfo
  {author} {\bibfnamefont {W.}~\bibnamefont {Yang}}, \bibinfo {author}
  {\bibfnamefont {J.}~\bibnamefont {Yang}}, \bibinfo {author} {\bibfnamefont
  {D.}~\bibnamefont {Chen}}, \bibinfo {author} {\bibfnamefont {K.}~\bibnamefont
  {Sun}}, \bibinfo {author} {\bibfnamefont {M.}~\bibnamefont {Gutmann}},
  \bibinfo {author} {\bibfnamefont {S.~C.}\ \bibnamefont {Capelli}}, \bibinfo
  {author} {\bibfnamefont {F.}~\bibnamefont {Shen}}, \bibinfo {author}
  {\bibfnamefont {J.}~\bibnamefont {Hao}}, \bibinfo {author} {\bibfnamefont
  {L.}~\bibnamefont {He}}, \bibinfo {author} {\bibfnamefont {G.}~\bibnamefont
  {Chen}},\ and\ \bibinfo {author} {\bibfnamefont {S.}~\bibnamefont {Li}},\
  }\bibfield  {title} {\bibinfo {title} {{Antiferromagnetic structure of
  ${\mathrm{KV}}_{2}{\mathrm{Se}}_{2}\mathrm{O}$: A neutron diffraction
  study}},\ }\href {https://doi.org/10.1103/27n8-5q4l} {\bibfield  {journal}
  {\bibinfo  {journal} {Phys. Rev. B}\ }\textbf {\bibinfo {volume} {112}},\
  \bibinfo {pages} {184416} (\bibinfo {year} {2025})}\BibitemShut {NoStop}%
\bibitem [{\citenamefont {Roig}\ \emph {et~al.}(2026)\citenamefont {Roig},
  \citenamefont {Gondolf}, \citenamefont {Kreisel}, \citenamefont {Andersen},\
  and\ \citenamefont {Agterberg}}]{Roig_Multiorbital_2026}%
  \BibitemOpen
  \bibfield  {author} {\bibinfo {author} {\bibfnamefont {M.}~\bibnamefont
  {Roig}}, \bibinfo {author} {\bibfnamefont {J.}~\bibnamefont {Gondolf}},
  \bibinfo {author} {\bibfnamefont {A.}~\bibnamefont {Kreisel}}, \bibinfo
  {author} {\bibfnamefont {B.~M.}\ \bibnamefont {Andersen}},\ and\ \bibinfo
  {author} {\bibfnamefont {D.~F.}\ \bibnamefont {Agterberg}},\ }\bibfield
  {title} {\bibinfo {title} {Multi-orbital physics in inverse {{Lieb}} lattice
  altermagnets},\ }\bibfield  {journal} {\bibinfo  {journal} {arXiv}\ }\href
  {https://doi.org/10.48550/arXiv.2608.27200} {10.48550/arXiv.2608.27200}
  (\bibinfo {year} {2026}),\ \Eprint {https://arxiv.org/abs/2608.27200}
  {2608.27200 [cond-mat.str-el]} \BibitemShut {NoStop}%
\bibitem [{\citenamefont {Gondolf}\ \emph {et~al.}()\citenamefont {Gondolf},
  \citenamefont {Roig}, \citenamefont {Kreisel}, \citenamefont {Agterberg},\
  and\ \citenamefont {Andersen}}]{Supplementary}%
  \BibitemOpen
  \bibfield  {author} {\bibinfo {author} {\bibfnamefont {J.}~\bibnamefont
  {Gondolf}}, \bibinfo {author} {\bibfnamefont {M.}~\bibnamefont {Roig}},
  \bibinfo {author} {\bibfnamefont {A.}~\bibnamefont {Kreisel}}, \bibinfo
  {author} {\bibfnamefont {D.~F.}\ \bibnamefont {Agterberg}},\ and\ \bibinfo
  {author} {\bibfnamefont {B.~M.}\ \bibnamefont {Andersen}},\ }\href@noop {}
  {\bibinfo {title} {{Supplementary Material for: Ubiquitous domain-wall
  magnetization in altermagnets}}}\BibitemShut {NoStop}%
\bibitem [{\citenamefont {Bar'yakhtar}\ \emph {et~al.}(1984)\citenamefont
  {Bar'yakhtar}, \citenamefont {L'vov},\ and\ \citenamefont
  {Yablonskii}}]{Baryakhtar_Magnetic_1984}%
  \BibitemOpen
  \bibfield  {author} {\bibinfo {author} {\bibfnamefont {V.~G.}\ \bibnamefont
  {Bar'yakhtar}}, \bibinfo {author} {\bibfnamefont {V.~A.}\ \bibnamefont
  {L'vov}},\ and\ \bibinfo {author} {\bibfnamefont {D.~A.}\ \bibnamefont
  {Yablonskii}},\ }\bibfield  {title} {\bibinfo {title} {Magnetic symmetry of
  the domain walls in magnetically ordered crystals},\ }\href@noop {}
  {\bibfield  {journal} {\bibinfo  {journal} {Sov. Phys. JETP}\ }\textbf
  {\bibinfo {volume} {60}},\ \bibinfo {pages} {1072} (\bibinfo {year}
  {1984})},\ \bibinfo {note} {[Zh. Eksp. Teor. Fiz. \textbf{87}, 1863
  (1984)]}\BibitemShut {NoStop}%
\bibitem [{\citenamefont {Andreev}\ and\ \citenamefont
  {Marchenko}(1980)}]{Andreev_Symmetry_1980}%
  \BibitemOpen
  \bibfield  {author} {\bibinfo {author} {\bibfnamefont {A.~F.}\ \bibnamefont
  {Andreev}}\ and\ \bibinfo {author} {\bibfnamefont {V.~I.}\ \bibnamefont
  {Marchenko}},\ }\bibfield  {title} {\bibinfo {title} {{Symmetry and the
  macroscopic dynamics of magnetic materials}},\ }\href
  {https://doi.org/10.1070/PU1980v023n01ABEH004859} {\bibfield  {journal}
  {\bibinfo  {journal} {Sov. Phys. Usp.}\ }\textbf {\bibinfo {volume} {23}},\
  \bibinfo {pages} {21} (\bibinfo {year} {1980})}\BibitemShut {NoStop}%
\bibitem [{\citenamefont {Tveten}\ \emph {et~al.}(2016)\citenamefont {Tveten},
  \citenamefont {M{\"u}ller}, \citenamefont {Linder},\ and\ \citenamefont
  {Brataas}}]{Tveten_Intrinsic_2016}%
  \BibitemOpen
  \bibfield  {author} {\bibinfo {author} {\bibfnamefont {E.~G.}\ \bibnamefont
  {Tveten}}, \bibinfo {author} {\bibfnamefont {T.}~\bibnamefont {M{\"u}ller}},
  \bibinfo {author} {\bibfnamefont {J.}~\bibnamefont {Linder}},\ and\ \bibinfo
  {author} {\bibfnamefont {A.}~\bibnamefont {Brataas}},\ }\bibfield  {title}
  {\bibinfo {title} {{Intrinsic magnetization of antiferromagnetic textures}},\
  }\href {https://doi.org/10.1103/PhysRevB.93.104408} {\bibfield  {journal}
  {\bibinfo  {journal} {Phys. Rev. B}\ }\textbf {\bibinfo {volume} {93}},\
  \bibinfo {pages} {104408} (\bibinfo {year} {2016})}\BibitemShut {NoStop}%
\bibitem [{\citenamefont {Hellenes}\ \emph {et~al.}(2024)\citenamefont
  {Hellenes}, \citenamefont {Jungwirth}, \citenamefont {Jaeschke-Ubiergo},
  \citenamefont {Chakraborty}, \citenamefont {Sinova},\ and\ \citenamefont
  {Šmejkal}}]{hellenes2024pwavemagnets}%
  \BibitemOpen
  \bibfield  {author} {\bibinfo {author} {\bibfnamefont {A.~B.}\ \bibnamefont
  {Hellenes}}, \bibinfo {author} {\bibfnamefont {T.}~\bibnamefont {Jungwirth}},
  \bibinfo {author} {\bibfnamefont {R.}~\bibnamefont {Jaeschke-Ubiergo}},
  \bibinfo {author} {\bibfnamefont {A.}~\bibnamefont {Chakraborty}}, \bibinfo
  {author} {\bibfnamefont {J.}~\bibnamefont {Sinova}},\ and\ \bibinfo {author}
  {\bibfnamefont {L.}~\bibnamefont {Šmejkal}},\ }\href
  {https://arxiv.org/abs/2309.01607} {\bibinfo {title} {P-wave magnets}}
  (\bibinfo {year} {2024}),\ \Eprint {https://arxiv.org/abs/2309.01607}
  {arXiv:2309.01607 [cond-mat.mes-hall]} \BibitemShut {NoStop}%
\bibitem [{\citenamefont {Yu}\ \emph {et~al.}(2025)\citenamefont {Yu},
  \citenamefont {Lyngby}, \citenamefont {Shishidou}, \citenamefont {Roig},
  \citenamefont {Kreisel}, \citenamefont {Weinert}, \citenamefont {Andersen},\
  and\ \citenamefont {Agterberg}}]{Yue2025}%
  \BibitemOpen
  \bibfield  {author} {\bibinfo {author} {\bibfnamefont {Y.}~\bibnamefont
  {Yu}}, \bibinfo {author} {\bibfnamefont {M.~B.}\ \bibnamefont {Lyngby}},
  \bibinfo {author} {\bibfnamefont {T.}~\bibnamefont {Shishidou}}, \bibinfo
  {author} {\bibfnamefont {M.}~\bibnamefont {Roig}}, \bibinfo {author}
  {\bibfnamefont {A.}~\bibnamefont {Kreisel}}, \bibinfo {author} {\bibfnamefont
  {M.}~\bibnamefont {Weinert}}, \bibinfo {author} {\bibfnamefont {B.~M.}\
  \bibnamefont {Andersen}},\ and\ \bibinfo {author} {\bibfnamefont {D.~F.}\
  \bibnamefont {Agterberg}},\ }\bibfield  {title} {\bibinfo {title} {Odd-parity
  magnetism driven by antiferromagnetic exchange},\ }\href
  {https://doi.org/10.1103/zk69-k6b2} {\bibfield  {journal} {\bibinfo
  {journal} {Phys. Rev. Lett.}\ }\textbf {\bibinfo {volume} {135}},\ \bibinfo
  {pages} {046701} (\bibinfo {year} {2025})}\BibitemShut {NoStop}%
\bibitem [{\citenamefont {Yang}\ \emph {et~al.}(2025)\citenamefont {Yang},
  \citenamefont {Chen}, \citenamefont {Liu}, \citenamefont {Li}, \citenamefont
  {Pan}, \citenamefont {Deng}, \citenamefont {Zheng}, \citenamefont {Tang},
  \citenamefont {Zheng}, \citenamefont {Zhu}, \citenamefont {Xu}, \citenamefont
  {Ma}, \citenamefont {Wang}, \citenamefont {Cui}, \citenamefont {Sun},
  \citenamefont {Liu}, \citenamefont {Ye}, \citenamefont {Cao}, \citenamefont
  {Shi}, \citenamefont {Hu}, \citenamefont {Liu}, \citenamefont {Qiao},
  \citenamefont {Cao}, \citenamefont {Song},\ and\ \citenamefont
  {Liu}}]{Yang2025Nov}%
  \BibitemOpen
  \bibfield  {author} {\bibinfo {author} {\bibfnamefont {G.}~\bibnamefont
  {Yang}}, \bibinfo {author} {\bibfnamefont {R.}~\bibnamefont {Chen}}, \bibinfo
  {author} {\bibfnamefont {C.}~\bibnamefont {Liu}}, \bibinfo {author}
  {\bibfnamefont {J.}~\bibnamefont {Li}}, \bibinfo {author} {\bibfnamefont
  {Z.}~\bibnamefont {Pan}}, \bibinfo {author} {\bibfnamefont {L.}~\bibnamefont
  {Deng}}, \bibinfo {author} {\bibfnamefont {N.}~\bibnamefont {Zheng}},
  \bibinfo {author} {\bibfnamefont {Y.}~\bibnamefont {Tang}}, \bibinfo {author}
  {\bibfnamefont {H.}~\bibnamefont {Zheng}}, \bibinfo {author} {\bibfnamefont
  {W.}~\bibnamefont {Zhu}}, \bibinfo {author} {\bibfnamefont {Y.}~\bibnamefont
  {Xu}}, \bibinfo {author} {\bibfnamefont {X.}~\bibnamefont {Ma}}, \bibinfo
  {author} {\bibfnamefont {X.}~\bibnamefont {Wang}}, \bibinfo {author}
  {\bibfnamefont {S.}~\bibnamefont {Cui}}, \bibinfo {author} {\bibfnamefont
  {Z.}~\bibnamefont {Sun}}, \bibinfo {author} {\bibfnamefont {Z.}~\bibnamefont
  {Liu}}, \bibinfo {author} {\bibfnamefont {M.}~\bibnamefont {Ye}}, \bibinfo
  {author} {\bibfnamefont {C.}~\bibnamefont {Cao}}, \bibinfo {author}
  {\bibfnamefont {M.}~\bibnamefont {Shi}}, \bibinfo {author} {\bibfnamefont
  {L.}~\bibnamefont {Hu}}, \bibinfo {author} {\bibfnamefont {Q.}~\bibnamefont
  {Liu}}, \bibinfo {author} {\bibfnamefont {S.}~\bibnamefont {Qiao}}, \bibinfo
  {author} {\bibfnamefont {G.}~\bibnamefont {Cao}}, \bibinfo {author}
  {\bibfnamefont {Y.}~\bibnamefont {Song}},\ and\ \bibinfo {author}
  {\bibfnamefont {Y.}~\bibnamefont {Liu}},\ }\bibfield  {title} {\bibinfo
  {title} {{Observation of hidden altermagnetism in
  Cs$_{1-\delta}$V$_2$Te$_2$O}},\ }\bibfield  {journal} {\bibinfo  {journal}
  {arXiv}\ }\href {https://doi.org/10.48550/arXiv.2512.00972}
  {10.48550/arXiv.2512.00972} (\bibinfo {year} {2025}),\ \Eprint
  {https://arxiv.org/abs/2512.00972} {2512.00972} \BibitemShut {NoStop}%
\end{thebibliography}%


\begin{thebibliography}{6}%
\makeatletter
\providecommand \@ifxundefined [1]{%
 \@ifx{#1\undefined}
}%
\providecommand \@ifnum [1]{%
 \ifnum #1\expandafter \@firstoftwo
 \else \expandafter \@secondoftwo
 \fi
}%
\providecommand \@ifx [1]{%
 \ifx #1\expandafter \@firstoftwo
 \else \expandafter \@secondoftwo
 \fi
}%
\providecommand \natexlab [1]{#1}%
\providecommand \enquote  [1]{``#1''}%
\providecommand \bibnamefont  [1]{#1}%
\providecommand \bibfnamefont [1]{#1}%
\providecommand \citenamefont [1]{#1}%
\providecommand \href@noop [0]{\@secondoftwo}%
\providecommand \href [0]{\begingroup \@sanitize@url \@href}%
\providecommand \@href[1]{\@@startlink{#1}\@@href}%
\providecommand \@@href[1]{\endgroup#1\@@endlink}%
\providecommand \@sanitize@url [0]{\catcode `\\12\catcode `\$12\catcode
  `\&12\catcode `\#12\catcode `\^12\catcode `\_12\catcode `\%12\relax}%
\providecommand \@@startlink[1]{}%
\providecommand \@@endlink[0]{}%
\providecommand \url  [0]{\begingroup\@sanitize@url \@url }%
\providecommand \@url [1]{\endgroup\@href {#1}{\urlprefix }}%
\providecommand \urlprefix  [0]{URL }%
\providecommand \Eprint [0]{\href }%
\providecommand \doibase [0]{https://doi.org/}%
\providecommand \selectlanguage [0]{\@gobble}%
\providecommand \bibinfo  [0]{\@secondoftwo}%
\providecommand \bibfield  [0]{\@secondoftwo}%
\providecommand \translation [1]{[#1]}%
\providecommand \BibitemOpen [0]{}%
\providecommand \bibitemStop [0]{}%
\providecommand \bibitemNoStop [0]{.\EOS\space}%
\providecommand \EOS [0]{\spacefactor3000\relax}%
\providecommand \BibitemShut  [1]{\csname bibitem#1\endcsname}%
\let\auto@bib@innerbib\@empty
\bibitem [{\citenamefont {Roig}\ \emph {et~al.}(2024)\citenamefont {Roig},
  \citenamefont {Kreisel}, \citenamefont {Yu}, \citenamefont {Andersen},\ and\
  \citenamefont {Agterberg}}]{Roig2024Oct}%
  \BibitemOpen
  \bibfield  {author} {\bibinfo {author} {\bibfnamefont {M.}~\bibnamefont
  {Roig}}, \bibinfo {author} {\bibfnamefont {A.}~\bibnamefont {Kreisel}},
  \bibinfo {author} {\bibfnamefont {Y.}~\bibnamefont {Yu}}, \bibinfo {author}
  {\bibfnamefont {B.~M.}\ \bibnamefont {Andersen}},\ and\ \bibinfo {author}
  {\bibfnamefont {D.~F.}\ \bibnamefont {Agterberg}},\ }\bibfield  {title}
  {\bibinfo {title} {{Minimal models for altermagnetism}},\ }\href
  {https://doi.org/10.1103/PhysRevB.110.144412} {\bibfield  {journal} {\bibinfo
   {journal} {Phys. Rev. B}\ }\textbf {\bibinfo {volume} {110}},\ \bibinfo
  {pages} {144412} (\bibinfo {year} {2024})}\BibitemShut {NoStop}%
\bibitem [{\citenamefont {Roig}\ \emph {et~al.}(2026)\citenamefont {Roig},
  \citenamefont {Gondolf}, \citenamefont {Kreisel}, \citenamefont {Andersen},\
  and\ \citenamefont {Agterberg}}]{Roig_Multiorbital_2026}%
  \BibitemOpen
  \bibfield  {author} {\bibinfo {author} {\bibfnamefont {M.}~\bibnamefont
  {Roig}}, \bibinfo {author} {\bibfnamefont {J.}~\bibnamefont {Gondolf}},
  \bibinfo {author} {\bibfnamefont {A.}~\bibnamefont {Kreisel}}, \bibinfo
  {author} {\bibfnamefont {B.~M.}\ \bibnamefont {Andersen}},\ and\ \bibinfo
  {author} {\bibfnamefont {D.~F.}\ \bibnamefont {Agterberg}},\ }\bibfield
  {title} {\bibinfo {title} {Multi-orbital physics in inverse {{Lieb}} lattice
  altermagnets},\ }\bibfield  {journal} {\bibinfo  {journal} {arXiv}\ }\href
  {https://doi.org/10.48550/arXiv.2608.27200} {10.48550/arXiv.2608.27200}
  (\bibinfo {year} {2026}),\ \Eprint {https://arxiv.org/abs/2608.27200}
  {2608.27200 [cond-mat.str-el]} \BibitemShut {NoStop}%
\bibitem [{\citenamefont {Roig}\ \emph {et~al.}(2025)\citenamefont {Roig},
  \citenamefont {Yu}, \citenamefont {Ekman}, \citenamefont {Kreisel},
  \citenamefont {Andersen},\ and\ \citenamefont {Agterberg}}]{Roig2025Jul}%
  \BibitemOpen
  \bibfield  {author} {\bibinfo {author} {\bibfnamefont {M.}~\bibnamefont
  {Roig}}, \bibinfo {author} {\bibfnamefont {Y.}~\bibnamefont {Yu}}, \bibinfo
  {author} {\bibfnamefont {R.~C.}\ \bibnamefont {Ekman}}, \bibinfo {author}
  {\bibfnamefont {A.}~\bibnamefont {Kreisel}}, \bibinfo {author} {\bibfnamefont
  {B.~M.}\ \bibnamefont {Andersen}},\ and\ \bibinfo {author} {\bibfnamefont
  {D.~F.}\ \bibnamefont {Agterberg}},\ }\bibfield  {title} {\bibinfo {title}
  {{Quasisymmetry-Constrained Spin Ferromagnetism in Altermagnets}},\ }\href
  {https://doi.org/10.1103/839n-rckn} {\bibfield  {journal} {\bibinfo
  {journal} {Phys. Rev. Lett.}\ }\textbf {\bibinfo {volume} {135}},\ \bibinfo
  {pages} {016703} (\bibinfo {year} {2025})}\BibitemShut {NoStop}%
\bibitem [{\citenamefont {Schrade}\ and\ \citenamefont
  {Scheurer}(2026)}]{Schrade2026Feb}%
  \BibitemOpen
  \bibfield  {author} {\bibinfo {author} {\bibfnamefont {C.}~\bibnamefont
  {Schrade}}\ and\ \bibinfo {author} {\bibfnamefont {M.~S.}\ \bibnamefont
  {Scheurer}},\ }\bibfield  {title} {\bibinfo {title} {Altermagnetic spin
  textures: {{Emergent}} electrodynamics, quantum geometry, and probes},\
  }\href {https://doi.org/10.1126/sciadv.aeh1411} {\bibfield  {journal}
  {\bibinfo  {journal} {Sci. Adv.}\ }\textbf {\bibinfo {volume} {12}},\
  \bibinfo {pages} {eaeh1411} (\bibinfo {year} {2026})}\BibitemShut {NoStop}%
\bibitem [{\citenamefont {Bulaevskii}\ and\ \citenamefont
  {Ginzburg}(1964)}]{Bulaevskii_Temperature_1964}%
  \BibitemOpen
  \bibfield  {author} {\bibinfo {author} {\bibfnamefont {L.~N.}\ \bibnamefont
  {Bulaevskii}}\ and\ \bibinfo {author} {\bibfnamefont {V.~L.}\ \bibnamefont
  {Ginzburg}},\ }\bibfield  {title} {\bibinfo {title} {Temperature dependence
  of the shape of the domain wall in ferromagnetics and ferroelectrics},\
  }\href@noop {} {\bibfield  {journal} {\bibinfo  {journal} {Sov. Phys. JETP}\
  }\textbf {\bibinfo {volume} {18}},\ \bibinfo {pages} {530} (\bibinfo {year}
  {1964})},\ \bibinfo {note} {[Zh. Eksp. Teor. Fiz. \textbf{45}, 772
  (1963)]}\BibitemShut {NoStop}%
\bibitem [{\citenamefont {Bar'yakhtar}\ \emph {et~al.}(1984)\citenamefont
  {Bar'yakhtar}, \citenamefont {L'vov},\ and\ \citenamefont
  {Yablonskii}}]{Baryakhtar_Magnetic_1984}%
  \BibitemOpen
  \bibfield  {author} {\bibinfo {author} {\bibfnamefont {V.~G.}\ \bibnamefont
  {Bar'yakhtar}}, \bibinfo {author} {\bibfnamefont {V.~A.}\ \bibnamefont
  {L'vov}},\ and\ \bibinfo {author} {\bibfnamefont {D.~A.}\ \bibnamefont
  {Yablonskii}},\ }\bibfield  {title} {\bibinfo {title} {Magnetic symmetry of
  the domain walls in magnetically ordered crystals},\ }\href@noop {}
  {\bibfield  {journal} {\bibinfo  {journal} {Sov. Phys. JETP}\ }\textbf
  {\bibinfo {volume} {60}},\ \bibinfo {pages} {1072} (\bibinfo {year}
  {1984})},\ \bibinfo {note} {[Zh. Eksp. Teor. Fiz. \textbf{87}, 1863
  (1984)]}\BibitemShut {NoStop}%
\end{thebibliography}%

\appendix
\begin{widetext}
\section{End Matter}
\end{widetext}
\textit{Free energy derivation---}
This section derives Eq.~\eqref{eq:F}.
Deep in the ordered state $|\N|=N_0$ is not small, and we expand in gradients of $\N$ and in $\M$.
The free energy has three parts, $\mathcal{F}=\mathcal{F}_N+\mathcal{F}_M+\mathcal{F}_{MN}$.
The part $\mathcal{F}_N$ contains $\N$ alone.
To relate it to the common Landau form, we start from the expansion of Ref.~\cite{Roig2025Jul} with a gradient term added,
\begin{equation}
  \mathcal{F}_N=\frac{\kappa}{2}\sum_{i=x,y}(\partial_i\N)^2+\frac{\alpha_N}{2}\N^2+\frac{\beta_N}{4}\N^4-\frac{\alpha}{2}N_z^2 .
  \label{eq:FN}
\end{equation}
The terms with $\alpha_N<0$ and $\beta_N>0$ give a nonzero amplitude $N_0$ in the domains, and $\alpha>0$ makes $\zhat$ the easy axis.
At constant amplitude, $|\N|=N_0$, every term that contains $\N$ only through $\N^2$ is a constant.
What remains is the stiffness $\kappa$ and the easy-axis anisotropy $\alpha$.
In the SM we discuss the case where $|\N|$ can vary~\cite{Supplementary}.
For the part $\mathcal{F}_M$, the energy cost of a magnetization, we again start from the Landau form,
\begin{equation}
  \mathcal{F}_M=\frac{\alpha_M}{2}\M^2+\frac{\beta_{MN}}{2}(\M\cdot\N)^2 .
  \label{eq:FMlandau}
\end{equation}
The second term makes $\M$ respond differently along $\N$ and perpendicular to it.
We split $\M$ into its part $\M_\parallel=(\M\cdot\Nhat)\Nhat$ along $\N$ and its part $\M_\perp$ perpendicular to $\N$, for which $\M^2=\M_\perp^2+\M_\parallel^2$ and with $|\N|=N_0$ also $(\M\cdot\N)^2=N_0^2\M_\parallel^2$.
With the susceptibilities $\chi_\perp=1/\alpha_M$ and $\chi_\parallel=1/(\alpha_M+\beta_{MN}N_0^2)$ we write
$\mathcal{F}_M=\M_\perp^2/(2\chi_\perp)+\M_\parallel^2/(2\chi_\parallel)$.
The third part, $\mathcal{F}_{MN}$, couples $\M$ to $\N$, and we show in the rest of this section that four couplings, $\gamma_1$, $\gamma_p$, $c_1$ and $c_p$, suffice for the domain walls.

\textit{Symmetries.}
We construct the free-energy density from all terms that are linear in $\M$, contain up to two gradients, and are invariant under the symmetries of the model.
These act on $\M$, $\N$ and the gradients as follows.

\begin{enumerate}[label=(\roman*), nosep, leftmargin=*, widest=iii]
  \item Time reversal reverses $\M$ and $\N$.
  \item Inversion about a V site leaves $\M$ and $\N$ unchanged and reverses every gradient.
  \item A rotation $\mathcal{R}_z(\vartheta)$ of all spins about $\zhat$ by any angle $\vartheta$, with the lattice left in place, rotates $\M$ and $\N$ together. For $\vartheta=\pi/2$ it is the spin-only operation $[C_{4z}\|E]$. It is a symmetry whenever the SOC contains only $\sigma_z$ and the interaction is invariant under spin rotations, since the Hamiltonian then commutes with $S_z$ at every $\lambda$. The free energy keeps this symmetry also for a wall with in-plane moments, although the wall itself breaks $\mathcal{R}_z(\vartheta)$ spontaneously.
  \item The fourfold rotation $C_{4z}$ about an O site exchanges the sublattices and turns the spins by $\pi/2$ about $\zhat$. For a term that is invariant under (iii) it reduces to $\N\to-\N$ and $\M\to\M$. It reverses $D_1=\partial_x^2-\partial_y^2$ and $D_2=2\partial_x\partial_y$ and leaves $\nabla^2$ unchanged.
  \item The mirror $\mathcal{M}_x$, $x\to-x$, through a V site maps each sublattice onto itself and acts on the spins as a rotation by $\pi$ about $\hat{\mathbf{x}}$. It leaves $D_1$ unchanged and reverses $D_2$. The same holds for the mirror $\mathcal{M}_y$.
\end{enumerate}

\textit{Absence of the homogeneous coupling.}
The crystal symmetry of a tetragonal $B_{1g}$ AM allows the uniform relativistic coupling $g(M_xN_x-M_yN_y)$~\cite{Roig2025Jul}.
The quasi-symmetry (iii) forbids it.
The rotation $[C_{4z}\|E]$ maps $(M_x,M_y)\to(-M_y,M_x)$ and $\N$ likewise.
It reverses $M_xN_x-M_yN_y$, and $g=0$ at every order in $\lambda$.
The bilinears that are invariant under (iii), $M_xN_x+M_yN_y$, $M_zN_z$ and $\zhat\cdot(\M\times\N)$, are forbidden by the fourfold rotation (iv).
A coupling linear in $\M$ thus requires gradients.
The homogeneous coupling $g(M_xN_x-M_yN_y)$ is generally allowed when the SOC of a three-dimensional crystal contains in-plane spin components, which break the rotation symmetry.
Then $g\propto \lambda_\perp^2$, with $\lambda_\perp$ the strength of the in-plane SOC, and the coupling adds a moment $\propto\lambda_\perp^2/\lambda$ at walls of every orientation.

\begin{table}[t]
  \caption{Candidate couplings linear in $\M$ and in $\N$ with up to two gradients.
  Terms with gradients are listed up to first order in $\lambda$.
  Columns two to four: whether the term is invariant under the spin rotation $\mathcal{R}_z(\vartheta)$, the fourfold rotation $C_{4z}$ and the mirror $\mathcal{M}_x$.
  A term is allowed only if it is invariant under all three.
  For an allowed term the last column also gives the name of its coupling and, in parentheses, the leading power of $\lambda$ of the coupling.
  }
  \label{tab:symmetry}
  \centering
  \begin{ruledtabular}
  \begin{tabular}{lcccl}
  term & $\mathcal{R}_z(\vartheta)$ & $C_{4z}$ & $\mathcal{M}_x$ & allowed \\
  \hline
  $M_xN_x+M_yN_y$, \ $M_zN_z$      & yes & no  & yes & no \\
  $\zhat\cdot(\M\times\N)$         & yes & no  & no  & no \\
  $M_xN_x-M_yN_y$                  & no  & yes & yes & no \\
  $\M\cdot\nabla^2\N$              & yes & no  & yes & no \\
  $\zhat\cdot(\M\times\nabla^2\N)$ & yes & no  & no  & no \\
  $\M\cdot D_1\N$                  & yes & yes & yes & yes, $\gamma_1$ ($\lambda^0$) \\
  $\M\cdot D_2\N$                  & yes & yes & no  & no \\
  $\zhat\cdot(\M\times D_1\N)$     & yes & yes & no  & no \\
  $\zhat\cdot(\M\times D_2\N)$     & yes & yes & yes & yes, $c_1$ ($\lambda^1$) \\
  \end{tabular}
  \end{ruledtabular}
\end{table}

\begin{table}[t]
  \caption{Allowed terms linear in $\M$ with three factors $\N$ and two gradients at $|\N|=N_0$.
  The second column gives the name of each coupling and, in parentheses, its leading power of $\lambda$.
  The last column refers to a domain wall with fixed in-plane direction $\rhohat$.}
  \label{tab:cubic}
  \centering
  \begin{ruledtabular}
  \begin{tabular}{lll}
  term & coupling & at fixed $\rhohat$ \\
  \hline
  $(\M\cdot\N)(|\partial_x\N|^2-|\partial_y\N|^2)$                              & $\gamma_p$ ($\lambda^0$) & contributes \\
  $\zhat\cdot(\M\times\N)(2\partial_x\N\cdot\partial_y\N)$                      & $c_p$ ($\lambda^1$) & contributes \\
  $\zhat\cdot(\N\times D_2\N)\,(\M\cdot\N)$                                     & $c_z$ ($\lambda^1$) & vanishes \\
  $\zhat\cdot(\N\times\partial_x\N)\,(\M\cdot\partial_y\N)+(x\leftrightarrow y)$ & $c_z'$ ($\lambda^1$) & vanishes \\
  \end{tabular}
  \end{ruledtabular}
\end{table}

\textit{General form.}
By time reversal (i) a coupling term linear in $\M$ contains an odd number of factors $\N$, and by the inversion property (ii) an even number of gradients.
For a term invariant under the spin rotation (iii), the fourfold rotation (iv) reverses $\N$ and leaves $\M$ unchanged.
With an odd number of factors $\N$ a term changes sign under $C_{4z}$ unless its gradients change sign as well, and the gradients that restore the symmetry enter as in $D_1=\partial_x^2-\partial_y^2$ or as in $D_2=2\partial_x\partial_y$.

Without SOC a term is invariant under all spin rotations and is a product of scalar products of $\M$, $\N$ and the derivatives of $\N$.
With SOC containing only $\sigma_z$, a term of first order in $\lambda$ is the $z$ component of a vector formed from $\M$, $\N$ and the derivatives of $\N$.
The mirror $\mathcal{M}_x$ of (v) acts on the spins as a rotation by $\pi$ about $\hat{\mathbf{x}}$, which leaves a scalar product unchanged and reverses the $z$ component of a vector.
It also leaves $D_1$ unchanged and reverses $D_2$.
A term without SOC has its gradients as in $D_1$, and a term of first order in $\lambda$ as in $D_2$.

Table~\ref{tab:symmetry} lists the terms that are linear in $\N$, with their behavior under $\mathcal{R}_z(\vartheta)$, $C_{4z}$ and $\mathcal{M}_x$.
The only two allowed terms are $\M\cdot D_1\N$~\cite{Gomonay2024} and $\zhat\cdot(\M\times D_2\N)$.

Since $\N$ is not small, we also include the terms with three factors $\N$.
In a domain wall the amplitude is nearly constant, as the self-consistent calculations show~\cite{Supplementary}, and we set $|\N|=N_0$.
Then $\N\cdot\partial_i\N=0$ and $\N\cdot\partial_i\partial_j\N=-\partial_i\N\cdot\partial_j\N$, and the products with three factors $\N$ add four terms listed in Table~\ref{tab:cubic}, one without SOC and three with it.
All other products vanish or reduce to terms of the two tables by these two relations, $\N\cdot\N=N_0^2$, and the linear dependence of four vectors in three dimensions.
A term with five or more factors $\N$ contains $\N\cdot\N=N_0^2$ and is $N_0^2$ times one of the terms above.

The $c_z$ and $c_z'$ terms contain $\zhat\cdot(\N\times D_2\N)$ and $\zhat\cdot(\N\times\partial_i\N)$ and contribute only in a texture in which $\N$ turns about $\zhat$, as in a skyrmion, where the topology enforces such a turn.
In a domain wall $\N$ turns from $-N_0\zhat$ to $+N_0\zhat$ through an in-plane direction $\rhohat$, and by the spin-rotation symmetry (iii) the energy of the wall is the same for every $\rhohat$.
A variation of $\rhohat$ across the wall costs stiffness energy, and the wall of lowest energy has one fixed $\rhohat$, so that the terms with $c_z$ and $c_z'$ vanish here.
The two allowed terms of Table~\ref{tab:symmetry} and the $\gamma_p$ and $c_p$ terms of Table~\ref{tab:cubic} form $\mathcal{F}_{MN}$, which together with $\mathcal{F}_N$ and $\mathcal{F}_M$ gives the free-energy density of Eq.~\eqref{eq:F}.

\textit{$B_{2g}$ $d$-wave altermagnets.}
Within GL theory, a $B_{2g}$ AM follows from the $B_{1g}$ case by a rotation of the axes by $45^\circ$, which keeps the form of the couplings but exchanges $D_1$ and $D_2$, and with them the nodal directions and the roles of the (100) and (110) walls.
However, the rotation does not map the two lattices onto each other, so the microscopic couplings of the two cases are not related by this rotation.
The homogeneous coupling $M_x N_x - M_y N_y$ becomes $M_x N_y + M_y N_x$.

\textit{Dependence on the spin-orbit coupling.}
To find how the coefficients of Eq.~\eqref{eq:F} depend on $\lambda$, we use the rotation $\mathcal{R}_x$ of all spins by $\pi$ about $\hat{\mathbf{x}}$, which reverses $\sigma_z$ and leaves the hopping and the interaction unchanged.
It maps the model at $\lambda$ onto the model at $-\lambda$, and a texture at $\lambda$ has the same free energy as the rotated texture at $-\lambda$, $\mathcal{F}_\lambda[\M,\N]=\mathcal{F}_{-\lambda}[\mathcal{R}_x\M,\mathcal{R}_x\N]$.
$\mathcal{R}_x$ leaves a scalar product unchanged and reverses the $z$ component of a vector, and in Eq.~\eqref{eq:F} only the terms with $c_1$ and $c_p$ change sign.
These two couplings are therefore odd in $\lambda$, and $\kappa$, $\alpha$, $\chi_\perp$, $\chi_\parallel$, $\gamma_1$ and $\gamma_p$ are even.
The anisotropy $\alpha$ is even in $\lambda$ and vanishes at $\lambda=0$, where spin space is isotropic, so that $\alpha\propto\lambda^2$ and $\xi=\sqrt{\kappa/\alpha}\propto1/\lambda$.
Equation~\eqref{eq:F} keeps the leading order in $\lambda$.
Corrections to its terms are of relative order $\lambda^2$, and so are terms with two more gradients, since on a wall each gradient contributes a factor $1/\xi$.

\end{document}


\title{Supplemental Material for: Ubiquitous domain-wall magnetization in altermagnets}

\author{Jannik Gondolf}
\affiliation{Niels Bohr Institute, University of Copenhagen, DK-2100 Copenhagen, Denmark}

\author{Mercè Roig}
\affiliation{Department of Physics, University of Wisconsin–Milwaukee, Milwaukee, Wisconsin 53201, USA}

\author{Andreas Kreisel}
\affiliation{Niels Bohr Institute, University of Copenhagen, DK-2100 Copenhagen, Denmark}
\affiliation{Department of Physics and Astronomy, Uppsala University, Box 524, 751 20 Uppsala, Sweden}

\author{Daniel F. Agterberg}
\affiliation{Department of Physics, University of Wisconsin–Milwaukee, Milwaukee, Wisconsin 53201, USA}

\author{Brian M. Andersen}
\affiliation{Niels Bohr Institute, University of Copenhagen, DK-2100 Copenhagen, Denmark}

\maketitle

This Supplemental Material has six sections.
Section~\ref{sec:model} specifies the model and the mean-field calculation.
Section~\ref{sec:walls} solves the free energy of the main text for the walls.
Section~\ref{sec:couplings} calculates the coefficients of the free energy from the microscopic model.
Section~\ref{sec:checks} compares the results with the mean-field walls.
Section~\ref{sec:amplitude} treats the wall with a free amplitude.
Section~\ref{sec:parameters} shows how the couplings depend on the interaction, the filling and the hopping anisotropy.
Energies are given in eV and lengths in units of the lattice constant.

\section{Model and mean-field method}
\label{sec:model}

This section gives what is needed to reproduce the microscopic calculations of the main text, from the Hamiltonian of \maineq{1} to the profiles $\N(u)$ and $\M(u)$.

\subsection{Lattice and Hamiltonian}
The model describes one V$_2$O layer with a single $d_{xy}$ orbital on each V site~\cite{Roig2024Oct,Roig_Multiorbital_2026}.
The square unit cell has two V sites, A at $(0,0)$ and B at $(\tfrac12,\tfrac12)$, and one O site at $(0,\tfrac12)$ [Fig.~\ref{fig:lattice}(a)].
A fourfold rotation about an O site exchanges the two sublattices.
In real space the Hamiltonian is
\begin{align}
  H_0 ={}& -t\sum_{\langle i,j\rangle,\sigma}c^\dagger_{i\sigma}c_{j\sigma}
   -\sum_{i,\sigma}\sum_{\bm\delta=\hat{\mathbf{x}},\hat{\mathbf{y}}}t^{s_i}_{\bm\delta}
   \left(c^\dagger_{i+\bm\delta,\sigma}c_{i\sigma}+\mathrm{h.c.}\right) \notag\\
  &-t_3\sum_{i,\sigma}\sum_{\bm\delta=\hat{\mathbf{x}}\pm\hat{\mathbf{y}}}
   \left(c^\dagger_{i+\bm\delta,\sigma}c_{i\sigma}+\mathrm{h.c.}\right)-\mu\sum_{i,\sigma}c^\dagger_{i\sigma}c_{i\sigma} \notag\\
  &-i\lambda\sum_{i\in\mathrm{A}}\sum_{s_x,s_y=\pm1}\sum_{\sigma=\pm1}s_xs_y\sigma
   \left(c^\dagger_{i+\bm\delta_s,\sigma}c_{i\sigma}-\mathrm{h.c.}\right) ,
  \label{eq:Hreal}
\end{align}
where $\langle i,j\rangle$ runs over both directions of the nearest-neighbor bonds between A and B, $s_i\in\{\mathrm{A},\mathrm{B}\}$ is the sublattice of site $i$, $\bm\delta_s=(s_x,s_y)/2$, and $\sigma=\pm1$ labels the spin along $z$.
The hopping within a sublattice depends on the direction,
\begin{equation}
  t^{\mathrm{A}}_{\hat{\mathbf{x}}}=t^{\mathrm{B}}_{\hat{\mathbf{y}}}=t_2+t_4 ,\qquad
  t^{\mathrm{A}}_{\hat{\mathbf{y}}}=t^{\mathrm{B}}_{\hat{\mathbf{x}}}=t_2-t_4 .
  \label{eq:t4}
\end{equation}
The amplitude $t_4$ makes the two sublattices inequivalent and produces the $d$-wave spin splitting $\propto\cos k_x-\cos k_y$ of the ordered state.
For $t=0.525$, $t_2=-0.05$, $t_3=0.05$ and $t_4=0.15$ the amplitudes of Eq.~\eqref{eq:t4} are $0.10$ and $-0.20$, so that an electron on sublattice A hops more easily along $y$ and an electron on sublattice B more easily along $x$.

The last line of Eq.~\eqref{eq:Hreal} is the spin-orbit coupling (SOC).
The mirror $z\to-z$ of the layer leaves the spin component along $z$ unchanged and reverses the two in-plane components, and the $d_{xy}$ orbital is even under it.
The SOC within this orbital therefore contains only the spin component along $z$~\cite{Roig2025Jul}, and $H_0$ commutes with the total $S_z$.

\subsection{Mean-field treatment}
The interaction is an on-site Hubbard repulsion, $H_U=U\sum_in_{i\uparrow}n_{i\downarrow}$.
It is decoupled on every site in the charge and in all three spin components,
\begin{equation}
  H_{\mathrm{MF}}=H_0+\frac{U}{2}\sum_i\left(n_i\hat{n}_i-\mathbf{m}_i\cdot\hat{\mathbf{m}}_i\right) ,
  \label{eq:HMF}
\end{equation}
with the operators $\hat{n}_i=\sum_\sigma c^\dagger_{i\sigma}c_{i\sigma}$ and $\hat{\mathbf{m}}_i=\sum_{\alpha\beta}c^\dagger_{i\alpha}\bm{\sigma}_{\alpha\beta}c_{i\beta}$ and their expectation values $n_i=\langle\hat{n}_i\rangle$ and $\mathbf{m}_i=\langle\hat{\mathbf{m}}_i\rangle$.
The moment $\mathbf{m}_i$ is given in units of $\mu_B$.
The expectation values are thermal averages at $T=0.05$, and $\mu$ is treated as a Lagrange multiplier such that the mean filling is $n=0.96$ electrons per site.
For $U=2$ the uniform state has $\mathbf{m}_{\mathrm{A}}=-\mathbf{m}_{\mathrm{B}}=N_0\zhat$ with $N_0=0.528$ for $\lambda\leq0.01$, which decreases to $N_0=0.501$ at $\lambda=0.05$.

\subsection{Slab with two walls}
\begin{figure}[htb]
  \centering
  \includegraphics[width=\linewidth]{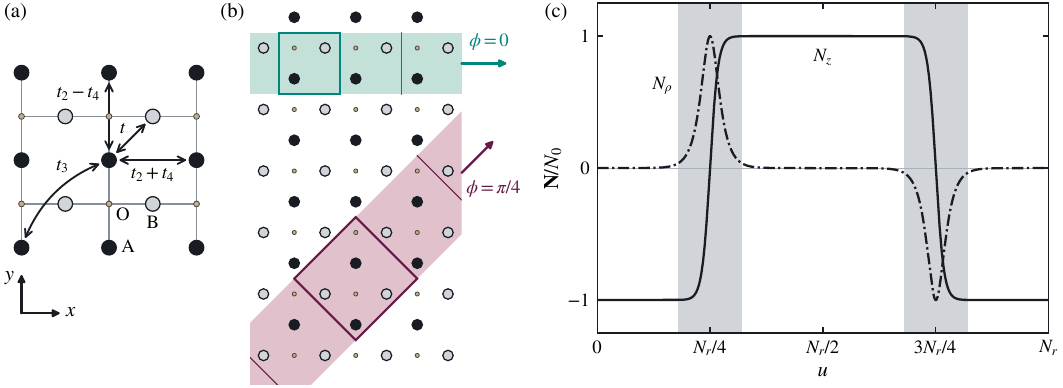}
  \caption{(a) The V$_2$O layer with the V sites of sublattice A (dark) and B (light) and the O sites (small). Lines join each O site to its V neighbors. Arrows show the hoppings of Eq.~\eqref{eq:Hreal} for a site of sublattice A. (b) Slab geometries for the numerical calculations. The outlined squares are the two-site cell used for the vertical wall, $\phi=0$, and the four-site cell used for the diagonal wall, $\phi=\pi/4$. Each shaded strip is the row of cells that forms the slab, and the arrow at its end is the wall normal $\hat{\mathbf{n}}$, along which $u$ runs. (c) Sketch of the slab with periodic boundary conditions. It holds two walls, at $N_r/4$ and $3N_r/4$, in which $\N$ rotates through opposite in-plane directions. The shaded region represents $|u|<4\xi$, the part shown in Fig.~2 of the main text.}
  \label{fig:lattice}
\end{figure}

A planar wall is uniform along itself.
We keep real space across the wall, with $N_r$ unit cells, and Fourier transform with $N_k=64$ momenta $k_\parallel$ along it.
$H_{\mathrm{MF}}$ is then block diagonal in $k_\parallel$, and the fields $\mathbf{m}_i$ and $n_i$ depend only on the position across the wall.
We compute the vertical wall, $\phi=0$, and the diagonal wall, $\phi=\pi/4$, which differ only in the unit cell [Fig.~\ref{fig:lattice}(b)].
For the vertical wall we use the two-site cell with $\mathbf{a}_1=(1,0)$ across and $\mathbf{a}_2=(0,1)$ along the wall. The rows of sites parallel to the wall are $\tfrac12$ apart and alternate between A and B.
For the diagonal wall we use a four-site cell with $\mathbf{a}_1'=(1,1)$ across and $\mathbf{a}_2'=(-1,1)$ along the wall. The rows are $1/\sqrt2$ apart, and each row holds one A and one B site.
With $N_r=512$ for the vertical and $N_r=256$ for the diagonal wall, the slab is $512$ and $362$ lattice constants long.

The boundary conditions are periodic in both directions, so that the slab must hold two walls [Fig.~\ref{fig:lattice}(c)].
The self-consistency calculation starts from an initial profile $N_z\propto\pm\tanh$ at $N_r/4$ and $3N_r/4$, with an in-plane component $N_\rho$ proportional to the derivative of $N_z$.
Since $S_z$ is conserved, the in-plane direction of this seed is kept, but we note that spin rotations around the $z$-axis yield degenerate solutions.
In every iteration $H_{\mathrm{MF}}$ is diagonalized for all $k_\parallel$, the fields $\mathbf{m}_i$ and $n_i$ are recomputed, and $\mu$ is adjusted.
This is repeated until convergence.

We computed thirteen values of $\lambda$ between $0.002$ and $0.05$, equally spaced on a logarithmic scale.
Quantitative statements use only walls that are contained in the slab, which we define by $|\M|$ midway between the two walls being smaller than $1\,\%$ of its maximum.
Ten values satisfy this, from $\lambda=0.0045$ upwards.
The width $\xi$ is obtained from a fit of $N_0\tanh[(u-u_0)/\xi]$ to $N_z$.

\subsection{N\'eel vector and magnetization}
The site moments of the two sublattices define the N\'eel vector $\N=(\mathbf{m}_{\mathrm{A}}-\mathbf{m}_{\mathrm{B}})/2$ and the magnetization $\M=(\mathbf{m}_{\mathrm{A}}+\mathbf{m}_{\mathrm{B}})/2$, with both moments taken at the same position $u$ across the wall.
At the diagonal wall every row of sites parallel to the wall holds one A and one B site, and we form $\N$ and $\M$ from the two moments of a row.
At the vertical wall the rows alternate between A and B.
The moment of row $j$, at $u_j=j/2$, is then $\mathbf{m}_j=\M(u_j)+(-1)^j\N(u_j)$, where $\M$ is the smooth part of the row moments and $\N$ is the smooth envelope of their alternating part.
One may therefore consider $\M$ as the long-wavelength part of the row moments and $(-1)^j\N$ as the short-wavelength part.
In a Fourier transform along $u$ the two are well separated and we assign the components with wavelengths longer than two lattice constants to $\M$ and the remaining ones to $(-1)^j\N$.
This separation method is necessary, since the size of $\M$ is two to four orders of magnitude smaller than that of $\N$, such that a linear interpolation introduces errors of the same order as $\M$.

Of the two walls in a slab we analyze the one across which $N_z$ rises with $u$.
We set $u=0$ at its center and let $\rhohat$ point along the in-plane part of $\N$ there, so that the wall has the form of \maineq{4}.
The second wall is the same wall with $\N$ and $\M$ reversed.

\section{Domain wall solutions}
\label{sec:walls}

This section derives Eqs.~(4) to (11) of the main text from the Ginzburg--Landau (GL) free energy, \maineq{3},
\begin{align}
  \mathcal{F} ={}& \frac{\kappa}{2}\sum_{i=x,y}(\partial_i\N)^2-\frac{\alpha}{2}N_z^2
   +\frac{\M_\perp^2}{2\chi_\perp}+\frac{\M_\parallel^2}{2\chi_\parallel} \notag\\
  &+\gamma_1\M\cdot D_1\N
   +\gamma_p(\M\cdot\N)\left(|\partial_x\N|^2-|\partial_y\N|^2\right) \notag\\
  &-c_1\zhat\cdot\left(\M\times D_2\N\right)
   -c_p\zhat\cdot(\M\times\N)(2\partial_x\N\cdot\partial_y\N) ,
  \label{eq:Fwall}
\end{align}
where $\kappa$ is the stiffness, $\alpha>0$ the easy-axis anisotropy, $D_1=\partial_x^2-\partial_y^2$ and $D_2=2\partial_x\partial_y$.
Here $\M_\parallel=(\M\cdot\Nhat)\Nhat$ and $\M_\perp=\M-\M_\parallel$ are the parts of $\M$ along and across $\Nhat=\N/|\N|$, with the susceptibilities $\chi_\parallel$ and $\chi_\perp$.
The End Matter of the main text derives Eq.~\eqref{eq:Fwall} from the symmetries.
At constant amplitude $|\N|=N_0$ we have $\N\cdot D_1\N=-(|\partial_x\N|^2-|\partial_y\N|^2)$, and the two terms in the second line combine to
\begin{equation}
  \gamma_1\M\cdot D_1\N+\gamma_p(\M\cdot\N)\left(|\partial_x\N|^2-|\partial_y\N|^2\right)
  =\gamma_1\M_\perp\cdot D_1\N+\gamma_\parallel\M_\parallel\cdot D_1\N ,
  \label{eq:gammapar}
\end{equation}
with $\gamma_\parallel=\gamma_1-\gamma_pN_0^2$.

We first find the profile of $\N$ across the wall, and then the magnetization that this profile induces, for the vertical wall, for the diagonal wall and for a general orientation.
At both walls the component of $\M$ even in $u$ has the form $aN_\rho+bN_\rho''$, and the coefficient $a$ alone gives the net moment.

\subsection{Profile and width}
Across a wall whose normal makes the angle $\phi$ with $\hat{\mathbf{x}}$, $\N$ depends only on $u=x\cos\phi+y\sin\phi$.
Since $\M$ is of first order in the gradient couplings, its effect back on $\N$ is of second order, and the profile follows from the first two terms of Eq.~\eqref{eq:Fwall} alone, which we denote by $\mathcal{F}_N$.
At constant amplitude and fixed $\rhohat$ (End Matter) we write $\N=N_0(\sin\theta\,\rhohat+\cos\theta\,\zhat)$ with $\theta=\theta(u)$. Up to a constant,
$\mathcal{F}_N=\tfrac{\kappa}{2}N_0^2\theta'^2+\tfrac{\alpha}{2}N_0^2\sin^2\theta$, where a prime denotes a derivative with respect to $u$.
It does not depend on the orientation $\phi$ of the wall.
The Euler--Lagrange equation $\kappa\theta''=\alpha\sin\theta\cos\theta$ has the first integral $\theta'=-\sin\theta/\xi$ with $\xi=\sqrt{\kappa/\alpha}$, where we use the boundary conditions $\theta\to0$ for $u\to+\infty$ and $\theta\to\pi$ for $u\to-\infty$, and that the derivative $\theta'$ vanishes in the bulk.
Defining $u=0$ as the center of the wall, the solution is $\sin\theta=\sech(u/\xi)$, $\cos\theta=\tanh(u/\xi)$, which is \maineq{4}.
Since $\alpha\propto\lambda^2$ (End Matter), the width scales as $\xi\propto\lambda^{-1}$.
With this solution the two terms of $\mathcal{F}_N$ are equal at every $u$, and the energy of the wall per unit length is
\begin{equation}
  E_\mathrm{w}=\int\mathcal{F}_N\,du=\kappa N_0^2\int\theta'^2\,du=\frac{\kappa N_0^2}{\xi^2}\int\sech^2(u/\xi)\,du=\frac{2\kappa N_0^2}{\xi}
  \label{eq:Ewall}
\end{equation}
for every orientation $\phi$. Corrections, e.g.\ from the couplings to $\M$, are of relative order $\xi^{-2}\propto\lambda^2$, since $\M$ is itself of second order in the gradients.

With $s=\sech(u/\xi)$ and $\tau=\tanh(u/\xi)$ the profile is $N_\rho=N_0s$ and $N_z=N_0\tau$, and its derivatives are
\begin{align}
  |\N'|^2 &= \frac{N_0^2}{\xi^2}s^2 , &
  \N\cdot\N'' &= -|\N'|^2 , \notag\\
  N_\rho'' &= \frac{N_0}{\xi^2}\left(s-2s^3\right) , &
  N_z'' &= -\frac{2N_0}{\xi^2}s^2\tau .
  \label{eq:derivs}
\end{align}
The following identities reduce the products $|\N'|^2\N$ appearing below to $\N$ and $\N''$,
\begin{equation}
  |\N'|^2N_\rho=\frac{N_0^2}{2}\left(\frac{N_\rho}{\xi^2}-N_\rho''\right) ,\qquad
  |\N'|^2N_z=-\frac{N_0^2}{2}N_z'' .
  \label{eq:cubic}
\end{equation}
The two functions that make up the profiles of $\M$ below integrate to $\int N_\rho\,du=\pi N_0\xi$ and $\int N_\rho''\,du=0$, i.e. terms that are a total derivative of the order parameter do not contribute a net moment.

\subsection{Response of \texorpdfstring{$\M$}{M}}
Since $\N$ depends on $u$ only, the gradients in Eq.~\eqref{eq:Fwall} become
$D_1\N=\cos2\phi\,\N''$, $D_2\N=\sin2\phi\,\N''$,
$|\partial_x\N|^2-|\partial_y\N|^2=\cos2\phi\,|\N'|^2$ and $2\partial_x\N\cdot\partial_y\N=\sin2\phi\,|\N'|^2$.
With $\zhat\cdot(\M\times\mathbf{A})=\M\cdot(\mathbf{A}\times\zhat)$ the four couplings of Eq.~\eqref{eq:Fwall} take the form $\M\cdot\mathbf{S}$ with the source
\begin{equation}
  \mathbf{S}=\cos2\phi\left(\gamma_1\N''+\gamma_p|\N'|^2\N\right)-\sin2\phi\left(c_1\N''+c_p|\N'|^2\N\right)\times\zhat ,
  \label{eq:source}
\end{equation}
which is \maineq{6}.
The part of the free energy that contains $\M$ is then $\mathcal{F}_M+\M\cdot\mathbf{S}$, with $\mathcal{F}_M=\M_\perp^2/(2\chi_\perp)+\M_\parallel^2/(2\chi_\parallel)$.
Minimizing it with respect to $\M_\perp$ and $\M_\parallel$ gives \maineq{5},
\begin{equation}
  \M=-\chi_\perp\mathbf{S}_\perp-\chi_\parallel\mathbf{S}_\parallel ,
  \label{eq:response}
\end{equation}
where $\mathbf{S}_\perp$ and $\mathbf{S}_\parallel$ are the parts of $\mathbf{S}$ across and along $\N$.

\subsection{Vertical wall}
For $\phi=0$ the source is $\mathbf{S}=\gamma_1\N''+\gamma_p|\N'|^2\N$.
By Eq.~\eqref{eq:gammapar} the same coupling reads $\gamma_1\M_\perp\cdot\N''+\gamma_\parallel\M_\parallel\cdot\N''$.
Thus $\M_\perp$ couples to the part of $\N''$ across $\N$ with $\gamma_1$, and $\M_\parallel$ to the part along $\N$ with $\gamma_\parallel$.
With $\N\cdot\N''=-|\N'|^2$ the part along $\N$ is $-|\N'|^2\N/N_0^2$, and the two parts of the source are
\begin{equation}
  \mathbf{S}_\perp=\gamma_1\left(\N''+\frac{|\N'|^2}{N_0^2}\N\right) ,\qquad
  \mathbf{S}_\parallel=-\gamma_\parallel\frac{|\N'|^2}{N_0^2}\N .
\end{equation}
Equation~\eqref{eq:response} then gives
\begin{equation}
  \M=-\gamma_1\chi_\perp\N''-\left(\gamma_1\chi_\perp-\gamma_\parallel\chi_\parallel\right)\frac{|\N'|^2}{N_0^2}\N .
  \label{eq:Mvert}
\end{equation}
All terms lie in the plane spanned by $\rhohat$ and $\zhat$, and the component $M_\psi$ along $\psihat=\zhat\times\rhohat$ vanishes identically.
Inserting Eq.~\eqref{eq:cubic} gives $M_\rho=aN_\rho+bN_\rho''$ and $M_z=bN_z''$, which is \maineq{7}, with the coefficients
\begin{equation}
  b=-\tfrac12\left(\gamma_1\chi_\perp+\gamma_\parallel\chi_\parallel\right) ,\qquad
  a=-\frac{\gamma_1\chi_\perp-\gamma_\parallel\chi_\parallel}{2\xi^2} .
\end{equation}
The same $b$ multiplies $N_\rho''$ in $M_\rho$ and $N_z''$ in $M_z$.
Both coefficients depend only on the two products $\gamma_1\chi_\perp$ and $\gamma_\parallel\chi_\parallel$, which we calculate from the uniform state in Sec.~\ref{sec:couplings}.
The net moment is
\begin{equation}
  Q_\rho=\int M_\rho\,du=\pi aN_0\xi=-\frac{\pi}{2}\left(\gamma_1\chi_\perp-\gamma_\parallel\chi_\parallel\right)\frac{N_0}{\xi} ,
\end{equation}
which is \maineq{8}.
The products $\gamma_1\chi_\perp$ and $\gamma_\parallel\chi_\parallel$ stay finite at $\lambda=0$, and with $\xi\propto\lambda^{-1}$ we get $Q_\rho\propto\lambda$ [Fig.~3(b) of the main text].
With $\gamma_1\chi_\perp-\gamma_\parallel\chi_\parallel=\gamma_1(\chi_\perp-\chi_\parallel)+\gamma_pN_0^2\chi_\parallel$, $Q_\rho$ has a part from $\chi_\perp-\chi_\parallel$ and a part from $\gamma_p$.
The main text quotes two further properties of this profile.
At the center $N_\rho''(0)=-N_0/\xi^2$, and therefore $M_\rho(0)=N_0(a-b/\xi^2)=\gamma_\parallel\chi_\parallel N_0/\xi^2$.
The component $M_z$ is odd in $u$ and has the first moment
\begin{equation}
  D_z=b\int uN_z''\,du=b\left[uN_z'-N_z\right]_{-\infty}^{\infty}=-2bN_0 .
\end{equation}
\subsection{Diagonal wall}
For $\phi=\pi/4$ the source is $\mathbf{S}=-\left(c_1\N''+c_p|\N'|^2\N\right)\times\zhat$.
With $\rhohat\times\zhat=-\psihat$ this is
\begin{equation}
  \mathbf{S}=\left(c_1N_\rho''+c_p|\N'|^2N_\rho\right)\psihat .
\end{equation}
It is normal to the plane in which $\N$ rotates, so that $\mathbf{S}_\parallel=0$, $M_\rho=M_z=0$ and $M_\psi=-\chi_\perp\left(c_1N_\rho''+c_p|\N'|^2N_\rho\right)$.
With Eq.~\eqref{eq:cubic} this is $M_\psi=aN_\rho+bN_\rho''$, \maineq{9}, with the coefficients
\begin{equation}
  b=-\chi_\perp\left(c_1-\tfrac12c_pN_0^2\right) ,\qquad
  a=-\frac{\chi_\perp c_pN_0^2}{2\xi^2} .
\end{equation}
Here they depend only on the products $\chi_\perp c_1$ and $\chi_\perp c_pN_0^2$, which Sec.~\ref{sec:couplings} gives as well.
The coupling $c_1$ alone gives $M_\psi=-\chi_\perp c_1N_\rho''$, a total derivative of a function that vanishes far from the wall. Its integral is zero.
The $c_p$ term has one sign across the whole wall, $-\chi_\perp c_pN_0^3s^3/\xi^2$, and carries the net moment
\begin{equation}
  Q_\psi=-\chi_\perp c_p\int N_\rho|\N'|^2\,du=\pi aN_0\xi=-\frac{\pi}{2}\chi_\perp c_p\frac{N_0^3}{\xi} ,
\end{equation}
which is \maineq{10}.
With $c_p\propto\lambda$ and $\xi\propto\lambda^{-1}$ the net moment scales as $Q_\psi\propto\lambda^2$ [Fig.~3(b) of the main text].
At constant amplitude $|\N'|^2=|\mathbf{p}^{(u)}|^2$, with $\mathbf{p}^{(u)}=\Nhat\times\N'$.

\subsection{General orientation}
For a general $\phi$ the source of Eq.~\eqref{eq:source} is $\cos2\phi$ times the source of the vertical wall plus $\sin2\phi$ times that of the diagonal wall.
The response of Eq.~\eqref{eq:response} is linear in $\mathbf{S}$, and the profile of $\N$ does not depend on $\phi$.
Hence
\begin{align}
  \M ={}& \cos2\phi\left[\left(a_{\mathrm{v}}N_\rho+b_{\mathrm{v}}N_\rho''\right)\rhohat+b_{\mathrm{v}}N_z''\,\zhat\right] \notag\\
  &+\sin2\phi\left(a_{\mathrm{d}}N_\rho+b_{\mathrm{d}}N_\rho''\right)\psihat ,
\end{align}
where the subscripts v and d denote the coefficients of the vertical and of the diagonal wall.
Integration over $u$ gives \maineq{11}.
The mean-field calculations test this result at $\phi=0$ and $\phi=\pi/4$.

\section{Coefficients from the uniform state}
\label{sec:couplings}
In Sec.~\ref{sec:walls} we inserted the N\'eel order $\N(\rv)$ of a domain wall into Eq.~\eqref{eq:Fwall} and obtained the ferromagnetic response $\M(\rv)$ that it induces.
The result contains the coefficients of Eq.~\eqref{eq:Fwall}, whose values are still unknown.
They enter through the width $\xi=\sqrt{\kappa/\alpha}$ of the wall, and in $\M$ through the products $\gamma_1\chi_\perp$, $\gamma_\parallel\chi_\parallel$, $\chi_\perp c_1$ and $\chi_\perp c_pN_0^2$.
In this section we compute them from the microscopic model of Sec.~\ref{sec:model}, starting from the uniform state, using probe states that extract the individual coefficients.
For each probe state, Eq.~\eqref{eq:Fwall} gives $\M$ as a formula that contains the unknown coefficients. We then put the $\N$ of the probe state into the microscopic model and calculate the $\M$ of the electrons in perturbation theory. Comparing the two results gives the GL coefficients.

For example, for a spiral along $x$, where $\N$ turns at a constant rate and $\partial_x^2\N=-q^2\N$ with the wave number $q$, Eq.~\eqref{eq:response} gives $\M=\gamma_\parallel\chi_\parallel q^2\N$, with $\gamma_\parallel$ of Eq.~\eqref{eq:gammapar}.
In the microscopic model we set this $\N$ through its exchange field $\mp\frac U2\N\cdot\bm\sigma$ on the sublattices A and B in Eq.~\eqref{eq:HMF}, and calculate the magnetization for small $q$. It is also proportional to $q^2\N$, and the comparison gives $\gamma_\parallel\chi_\parallel$.

The other coefficients follow in the same way. Only for the stiffness $\kappa$ and the anisotropy $\alpha$, which belong to terms without $\M$, we compare the free energy.
In total we use five probe states, or probes for short, where $\rhohat$ is a fixed direction in the plane,
\begin{itemize}[noitemsep, leftmargin=*]
  \item the uniform state $\N=N_0\zhat$ in a small magnetic field $h$, across $\N$ for $\chi_\perp$ and along $\N$ for $\chi_\parallel$,
  \item a modulation, where $\N=N_0\zhat+\delta\N$ oscillates around $\zhat$ with a small $\delta\N\propto\cos(\qv\cdot\rv)$, $\delta\N\perp\zhat$, for $\gamma_1$ and $c_1$,
  \item the uniform state with SOC, once with $\N=N_0\zhat$ and once with $\N=N_0\rhohat$, for $\alpha$,
  \item the spiral along $x$, $\N=N_0\left[\sin(qx)\rhohat+\cos(qx)\zhat\right]$, for $\kappa$ and $\gamma_\parallel$,
  \item a spiral along the diagonal, with $q(x+y)/\sqrt2$ in place of $qx$, for $c_p$ once $c_1$ is known.
\end{itemize}

The field, the modulation and the SOC are small, and the spirals turn so slowly that $\N$ is nearly uniform around every site.
We can therefore start from the self-consistent uniform state and calculate $\M$ and the free energy in perturbation theory, which gives closed-form sums over the Brillouin zone.

We first write down the formulas we need and calculate the susceptibilities. We then work through the modulation step by step. The spirals come after it, since they give $\gamma_p$ and $c_p$ only once $\gamma_1$ and $c_1$ are known.
Table~\ref{tab:couplings} lists all values. We use them for the lines in Figs.~2 and 3 of the main text and for the comparison with the mean-field walls in Sec.~\ref{sec:checks}.

\subsection{Uniform state and perturbation theory}
For $\N=N_0\zhat$ the mean-field Hamiltonian of Eq.~\eqref{eq:HMF} at momentum $\kv$ splits into one block for each spin $\sigma=\pm1$ along $\zhat$,
\begin{equation}
  \mathcal{H}_\sigma(\kv)=\varepsilon_\kv\tau_0+t_{x,\kv}\tau_x+\sigma\lambda_{z,\kv}\tau_y+\left(t_{z,\kv}-\sigma\tfrac U2N_0\right)\tau_z ,
  \label{eq:Hsigma}
\end{equation}
with the functions of \maineq{1}, in which $\varepsilon_\kv$ contains the chemical potential and the uniform Hartree shift $Un/2$.
The last term is the exchange field of the staggered moments, and the self-consistency at $n=0.96$ gives $N_0=0.5284$.
The unitary $U_\sigma(\kv)$ diagonalizes $\mathcal{H}_\sigma(\kv)$, with the eigenvalues $E_{\sigma\nu}(\kv)$ for the upper and the lower band, $\nu=\pm1$.
Its columns are the sublattice vectors $u_{\sigma\nu\kv}$ of the eigenstates $|\sigma\nu\kv\rangle$.
We label the eigenstates by $\ell=(\sigma,\nu,\kv)$, and for an operator $A$ we write $A_{\ell\ell'}$ for its matrix elements in that basis, the entries of $U_\sigma^\dagger(\kv)\,A\,U_{\sigma'}(\kv')$.

Every probe needs the change of an expectation value or of the free energy under a small static perturbation $V$.
Both follow from the Green's function. For the uniform state it is $G_0(i\omega_n)=(i\omega_n-\mathcal{H})^{-1}$ with $\mathcal{H}$ of Eq.~\eqref{eq:Hsigma}, which has the entries $1/(i\omega_n-E_\ell)$ in the band basis.
With the perturbation we expand it as a Dyson series $G=(i\omega_n-\mathcal{H}-V)^{-1}=G_0+G_0VG_0+G_0VG_0VG_0+\dots$, and the expectation value $\langle O\rangle=\frac1\beta\sum_{i \omega_n}\operatorname{Tr}[O\,G(i\omega_n)]e^{i\omega_n0^+}$ of an operator $O$ changes by
\begin{equation}
  \delta\langle O\rangle=\frac1\beta\sum_{i\omega_n}\operatorname{Tr}[O\,G_0VG_0+O\,G_0VG_0VG_0]+\mathcal{O}(V^3)
  =\sum_{\ell\ell'}f_{\ell\ell'}\,O_{\ell\ell'}V_{\ell'\ell}
  +\sum_{\ell\ell'\ell''}f_{\ell\ell'\ell''}\,O_{\ell\ell'}V_{\ell'\ell''}V_{\ell''\ell} +\mathcal{O}(V^3) .
  \label{eq:dO}
\end{equation}
The Matsubara sums over the products of two and of three entries of $G_0$ give
\begin{equation}
  f_{\ell\ell'}=\frac1\beta\sum_{i\omega_n}\frac{1}{(i\omega_n-E_\ell)(i\omega_n-E_{\ell'})}=\frac{f(E_\ell)-f(E_{\ell'})}{E_\ell-E_{\ell'}} ,\qquad
  f_{\ell\ell'\ell''}=\frac{f_{\ell\ell''}-f_{\ell'\ell''}}{E_\ell-E_{\ell'}} ,
  \label{eq:lindhard}
\end{equation}
with the Fermi function $f$. For $E_{\ell'}=E_\ell$ the limits are meant, $f_{\ell\ell'}=f'(E_\ell)$ and $f_{\ell\ell'\ell''}=\partial f_{\ell\ell''}/\partial E_\ell$.
The first is the Lindhard factor of linear response. The second is needed only for the spiral along $x$.
The free energy $-\frac1\beta\sum_{i\omega_n}\operatorname{Tr}\ln\left[-G^{-1}(i\omega_n)\right]$, with $G^{-1}=G_0^{-1}-V=G_0^{-1}(1-G_0V)$, gives
\begin{equation}
  \delta F=-\frac1\beta\sum_{i\omega_n}\operatorname{Tr}\ln(1-G_0V)=\sum_\ell f(E_\ell)\,V_{\ell\ell}+\frac12\sum_{\ell\ell'}f_{\ell\ell'}\left|V_{\ell\ell'}\right|^2 +\mathcal{O}(V^3) ,
  \label{eq:dF}
\end{equation}
where the two terms come from $\operatorname{Tr}[G_0V]$ and $\frac12\operatorname{Tr}[G_0VG_0V]$.
The sums give quantities per unit cell, and we divide by its two sites and average over the Brillouin zone, written $\langle\dots\rangle_\kv$.

\subsection{Susceptibilities and the feedback of the mean field}
As the first probe we apply a small magnetic field $h$ along $\hat{\mathbf{x}}$, perpendicular to $\N$, which acts on the electrons as $V=-h\sigma_x$.
In Eq.~\eqref{eq:Fwall} it adds $-hM_\perp$, and minimizing $\mathcal{F}_M-hM_\perp$ gives $M_\perp=\chi_\perp h$.
We first keep the mean field of the uniform state fixed. The first term of Eq.~\eqref{eq:dO} with $O=\sigma_x$ and $V=-h\sigma_x$, divided by the two sites, then gives the magnetization
\begin{equation*}
  M_\perp^{(0)}=-\frac h2\Big\langle\sum_{\ell\ell'}f_{\ell\ell'}\,(\sigma_x)_{\ell\ell'}(\sigma_x)_{\ell'\ell}\Big\rangle_\kv\equiv\chi^0_{MM}h .
\end{equation*}
For later use we define this bare response, at fixed mean field, for any operator $A$ and a perturbation $-hB$,
\begin{equation}
  \chi^0_{AB}=-\frac12\Big\langle\sum_{\ell\ell'}f_{\ell\ell'}\,A_{\ell\ell'}B_{\ell'\ell}\Big\rangle_\kv ,
  \label{eq:chi0}
\end{equation}
so that $\chi^0_{MM}$ is the case $A=B=\sigma_x$.
The induced moment, however, changes the mean field. By Eq.~\eqref{eq:HMF} it adds the exchange field $-\frac U2M_\perp\sigma_x$, so the electrons feel $h+\frac U2M_\perp$ and
\begin{equation}
  M_\perp=\chi^0_{MM}\left(h+\tfrac U2M_\perp\right) ,\qquad
  \chi_\perp=\frac{\chi^0_{MM}}{1-\tfrac U2\chi^0_{MM}} .
  \label{eq:fbperp}
\end{equation}
This is the random-phase approximation, the linear response of the mean-field equations.
By symmetry, $M_\perp$ mixes with no other mean field in the uniform state. A fourfold rotation of the lattice combined with time reversal reverses $\M$ but not $\N$, and a rotation of the spins by $\pi$ about $\zhat$ reverses $M_\perp$ but not $M_z$ and the densities.
At the parameters of the main text $\chi^0_{MM}=0.557$, the interaction enhances the response by the factor $1/(1-\frac U2\chi^0_{MM})=2.26$, and $\chi_\perp=1.257$.

A field along $\N$ acts as $-h\sigma_z$ and spin-polarizes the electrons at the Fermi level. Due to the N\'eel order, the opposite spin states have different weights on sublattices A and B, so the moment $M_z$ comes with a staggered density $n_s=(n_\mathrm{A}-n_\mathrm{B})/2$.
As for $M_\perp$, we use the fourfold rotation of the lattice combined with time reversal, which here reverses $M_z$ and $n_s$ and leaves $N_z$ and the filling unchanged. $M_z$ and $n_s$ therefore mix with neither of them.
By the Hartree term of Eq.~\eqref{eq:HMF}, $n_s$ adds the potential $\pm\frac U2n_s$ on A and B.
The electrons therefore feel two fields, and the same reasoning gives two equations,
\begin{align}
  M_z&=\chi^0_{zz}\left(h+\tfrac U2M_z\right)-\tfrac U2\chi^0_{zs}n_s ,\notag\\
  n_s&=\chi^0_{zs}\left(h+\tfrac U2M_z\right)-\tfrac U2\chi^0_{ss}n_s ,
  \label{eq:fbpar}
\end{align}
with the bare responses $\chi^0_{zz}$, $\chi^0_{zs}$ and $\chi^0_{ss}$ of Eq.~\eqref{eq:chi0} for the operator pairs $(A,B)=(\sigma_z,\sigma_z)$, $(\sigma_z,\tau_z)$ and $(\tau_z,\tau_z)$, respectively.
The minus signs arise because densities and moments enter Eq.~\eqref{eq:HMF} with opposite signs.
Solving the second equation for $n_s$ and inserting it in the first gives
\begin{equation}
  M_z=\tilde\chi\left(h+\tfrac U2M_z\right) ,\qquad
  \tilde\chi=\chi^0_{zz}-\frac{\tfrac U2\left(\chi^0_{zs}\right)^2}{1+\tfrac U2\chi^0_{ss}} .
  \label{eq:chitilde}
\end{equation}
This has the form of Eq.~\eqref{eq:fbperp} with $\tilde\chi$ in place of $\chi^0_{MM}$. With $M_z=\chi_\parallel h$ from Eq.~\eqref{eq:Fwall} we find
\begin{equation}
  \chi_\parallel=\frac{\tilde\chi}{1-\tfrac U2\tilde\chi} .
  \label{eq:chipar}
\end{equation}
With $\chi^0_{zz}=0.162$, $\chi^0_{zs}=0.038$ and $\chi^0_{ss}=0.603$ we find $\tilde\chi=0.161$ and $\chi_\parallel=0.192$.

\subsection{A worked example: \texorpdfstring{$\gamma_1$}{gamma1} and \texorpdfstring{$c_1$}{c1} from a small modulation}
We work through the derivation of $\gamma_1$ and $c_1$ as an example. The other coefficients follow from similar steps with different probe states.

\textit{Step 1: The response in GL theory.}
We take $\N=N_0\zhat+\delta\N$ with a small $\delta\N\propto\cos(\qv\cdot\rv)$ perpendicular to $\zhat$.
To first order in $\delta\N$ only the terms with $\gamma_1$ and $c_1$ contribute, both with responses perpendicular to $\N$. The terms with $\gamma_p$ and $c_p$ contain a product of two first derivatives of $\N$ [see Eq.~\eqref{eq:Fwall}], and since $N_0\zhat$ is constant, they are of second order in $\delta\N$.
The source of the $\gamma_1$ and $c_1$ terms is
\begin{equation*}
  \mathbf{S}=\gamma_1D_1\delta\N-c_1D_2\delta\N\times\zhat ,
\end{equation*}
and Eq.~\eqref{eq:response} gives $\M=-\chi_\perp\mathbf{S}$.
For the modulation we replace $D_1\to-(q_x^2-q_y^2)$ and $D_2\to-2q_xq_y$, and we get
\begin{equation}
  \M=\chi_\perp\left[\gamma_1\left(q_x^2-q_y^2\right)\delta\N-2c_1q_xq_y\,\delta\N\times\zhat\right] .
  \label{eq:Mmod}
\end{equation}
The nonrelativistic coupling $\gamma_1$ gives an $\M$ along $\delta\N$, with the $d$-wave form $q_x^2-q_y^2$. The relativistic coupling $c_1$ gives an $\M$ perpendicular to both $\delta\N$ and $\zhat$, with the form $q_xq_y$.

\textit{Step 2: The bare response of the electrons.}
In the microscopic model, we use the notation of circular components $M^\pm=M_x\pm iM_y$ and $N^\pm=N_x\pm iN_y$. They do not mix, since $\mathcal{H}$ conserves $S_z$. We calculate only $M^+$ here, since $M^-$ gives the same couplings.
For the component $e^{i\qv\cdot\rv}$ of the modulation $\delta\N\propto\cos(\qv\cdot\rv)$, we write $\delta N^+=\delta N^+_\qv e^{i\qv\cdot\rv}$ and $M^+=M^+_\qv e^{i\qv\cdot\rv}$.

The perturbation is the exchange field of $\delta\N$, which is $\mp\frac U2\delta\N\cdot\bm\sigma$ on A and B, with $\delta\N\cdot\bm\sigma=\delta N^+|{\downarrow}\rangle\langle{\uparrow}|+\delta N^-|{\uparrow}\rangle\langle{\downarrow}|$.
$M^+$ couples to the term that flips a spin from up to down, i.e. the one with $\delta N^+$, and its factor $e^{i\qv\cdot\rv}$ takes an electron from $\kv$ to $\kv+\qv$.
The amplitude $M^+_\qv$ per site is the expectation value of an operator $O$ that does the reverse. In momentum space the two operators are
\begin{equation*}
  O=\sum_\kv|{\uparrow},\kv\rangle\langle{\downarrow},\kv+\qv| ,\qquad
  V=-\tfrac U2\,\delta N^+_\qv\,\tau_z\sum_\kv|{\downarrow},\kv+\qv\rangle\langle{\uparrow},\kv| ,
\end{equation*}
where $\tau_z$ carries the opposite signs on the two sublattices.
We insert $O$ and $V$ into the first term of Eq.~\eqref{eq:dO}. With the sublattice vectors $u_{\sigma\nu\kv}$ the matrix elements are
\begin{equation*}
  \langle{\uparrow}\nu\kv|O|{\downarrow}\nu',\kv+\qv\rangle=u^\dagger_{\uparrow\nu\kv}\,u_{\downarrow\nu'\kv+\qv} ,\qquad
  \langle{\downarrow}\nu',\kv+\qv|V|{\uparrow}\nu\kv\rangle=-\tfrac U2\,\delta N^+_\qv\,u^\dagger_{\downarrow\nu'\kv+\qv}\,\tau_z\,u_{\uparrow\nu\kv} .
\end{equation*}
This gives the bare response $M^{+(0)}_\qv=\frac U2\chi^0_{MN}(\qv)\,\delta N^+_\qv$, with
\begin{equation}
  \chi^0_{MN}(\qv)=-\Big\langle\sum_{\nu\nu'}f_{\uparrow\nu\kv,\downarrow\nu'\kv+\qv}\,
  \big(u^\dagger_{\uparrow\nu\kv}\,u_{\downarrow\nu'\kv+\qv}\big)
  \big(u^\dagger_{\downarrow\nu'\kv+\qv}\,\tau_z\,u_{\uparrow\nu\kv}\big)\Big\rangle_\kv .
  \label{eq:chiMN}
\end{equation}

\textit{Step 3: The feedback.}
The induced $M^+$ adds its own exchange field, and the electrons respond to it with $\chi^0_{MM}$, as in Eq.~\eqref{eq:fbperp}. This gives
\begin{equation}
  M^+_\qv=\tfrac U2\chi^0_{MN}(\qv)\,\delta N^+_\qv+\tfrac U2\chi^0_{MM}\,M^+_\qv ,\qquad
  M^+_\qv=\frac{\tfrac U2\chi^0_{MN}(\qv)}{1-\tfrac U2\chi^0_{MM}}\,\delta N^+_\qv=\chi_\perp\,\frac{U\chi^0_{MN}(\qv)}{2\chi^0_{MM}}\,\delta N^+_\qv ,
  \label{eq:Mmicro}
\end{equation}
where we take $\chi^0_{MM}$ at $\qv=0$, as justified below.

\textit{Step 4: The comparison.}
To compare the GL expression with the microscopic result of Eq.~\eqref{eq:Mmicro}, we write Eq.~\eqref{eq:Mmod} in terms of $M^+_\qv$ and $\delta N^+_\qv$. With $(\delta\N\times\zhat)^+=-i\,\delta N^+$ it becomes
\begin{equation}
  M^+_\qv=\chi_\perp\left[\gamma_1\left(q_x^2-q_y^2\right)+2ic_1q_xq_y\right]\delta N^+_\qv .
  \label{eq:Mplus}
\end{equation}
Both expressions describe the same $M^+_\qv$, and we identify the term in the brackets as the small-$\qv$ expansion of $U\chi^0_{MN}(\qv)/(2\chi^0_{MM})$.
Here $\chi^0_{MN}$ vanishes at $\qv=0$, since a uniform $\N$ induces no $\M$, and its terms linear in $\qv$ vanish by inversion. At order $q^2$ the symmetries leave the same two terms as in the free energy,
\begin{equation}
  \chi^0_{MN}(\qv)=\chi^0_\gamma\left(q_x^2-q_y^2\right)+2i\chi^0_c\,q_xq_y+\mathcal{O}(q^4) ,
  \label{eq:chiMNq2}
\end{equation}
with $\chi^0_\gamma=\frac12\partial_{q_x}^2\chi^0_{MN}$ and $\chi^0_c=-\frac i2\partial_{q_x}\partial_{q_y}\chi^0_{MN}$ at $\qv=0$.
In Eq.~\eqref{eq:Mmicro}, both the staggered moment $\delta\N$ and $\chi^0_{MM}$ have corrections $\propto q^2$ to lowest order. Since $\chi^0_{MN}$ itself starts at order $q^2$, they change $M^+_\qv$ only at order $q^4$, so we take both at $\qv=0$. There, $\delta\N$ is a uniform tilt of the self-consistent $\N$, and $\chi^0_{MM}$ is that of Eq.~\eqref{eq:fbperp}.
Inserting Eq.~\eqref{eq:chiMNq2} into Eq.~\eqref{eq:Mmicro} and comparing with Eq.~\eqref{eq:Mplus} term by term gives
\begin{equation}
  \gamma_1=\frac{U\chi^0_\gamma}{2\chi^0_{MM}} ,\qquad
  c_1=\frac{U\chi^0_c}{2\chi^0_{MM}} .
  \label{eq:g1c1}
\end{equation}
For the derivatives we write Eq.~\eqref{eq:chiMN} as a trace of $\tau_z$ and the Green's functions of the two spin species. With $\kv'=\kv+\qv$ it becomes
\begin{equation}
  \chi^0_{MN}(\qv)=-\frac2\beta\sum_{i\omega_n}\Big\langle\frac{(i\omega_n-\varepsilon_\kv)\left(t_{z,\kv'}+\tfrac U2N_0\right)+(i\omega_n-\varepsilon_{\kv'})\left(t_{z,\kv}-\tfrac U2N_0\right)-i\left(t_{x,\kv}\lambda_{z,\kv'}+\lambda_{z,\kv}t_{x,\kv'}\right)}{\mathcal{D}_\uparrow(\kv)\,\mathcal{D}_\downarrow(\kv')}\Big\rangle_\kv ,
  \label{eq:chiMNexplicit}
\end{equation}
with $\mathcal{D}_\sigma(\kv)=(i\omega_n-\varepsilon_\kv)^2-t_{x,\kv}^2-\lambda_{z,\kv}^2-\left(t_{z,\kv}-\sigma\tfrac U2N_0\right)^2$ the determinants of $i\omega_n-\mathcal{H}_\sigma(\kv)$.
The real part gives $\gamma_1$ and vanishes without hopping anisotropy, $t_{z,\kv}\equiv0$, since its summand is then odd under the exchange of $\kv$ and $\kv'$. The imaginary part gives $c_1$, which is linear in the SOC to leading order and needs the hopping $t_x$ between the sublattices.
Note that $c_1$ is finite even for $t_{z,\kv}\equiv0$. In antiferromagnets, however, time reversal combined with a half translation or with inversion forbids the term $\lambda_{z,\kv}$, and hence $c_1$, which only the lattice of the altermagnet allows.

The second derivatives at $\qv=0$ give $\gamma_1=0.0325$ and $c_1=-0.604\lambda$ at leading order in $\lambda$. The same can be obtained by evaluating Eq.~\eqref{eq:chiMN} at small $q$.
With $\chi_\perp$ we find the products $\gamma_1\chi_\perp=0.0408$ and $\chi_\perp c_1=-0.760\lambda$.

\subsection{The other probes}
For the anisotropy $\alpha$ and the stiffness $\kappa$ we compare the free energies of GL theory and of the electrons, Eq.~\eqref{eq:dF}, since their terms in Eq.~\eqref{eq:Fwall} contain only $\N$.
At fixed filling, the free energy is stationary with respect to the self-consistent mean fields and the chemical potential.
The SOC and the spiral change these at order $\lambda^2$ and $q^2$, respectively, and this changes the free energy only at order $\lambda^4$ and $q^4$, beyond the orders that give $\alpha$ and $\kappa$.
We can thus keep the mean fields of the uniform state.

\textit{Anisotropy $\alpha$.}
The term $-\frac\alpha2N_z^2$ of Eq.~\eqref{eq:Fwall} makes $\N$ in the plane cost $\frac\alpha2N_0^2$ per site more than $\N$ along $\zhat$.
At $\lambda=0$ the energy does not depend on the direction of $\N$, and both orientations have the same eigenenergies $E_{\sigma\nu}$, with $\sigma=\pm1$ the spin along $\N$.
The perturbation is the SOC $\lambda_{z,\kv}\tau_y\sigma_z$. For $\N$ along $\zhat$ it preserves the spin, while for $\N$ in the plane it flips the spin along $\N$, with $|\langle\bar\sigma|\sigma_z|\sigma\rangle|=1$ and $\bar\sigma=-\sigma$.
The first term of Eq.~\eqref{eq:dF} vanishes, since $\lambda_{z,\kv}$ is odd in $k_x$. The second term, divided by the two sites, gives
\begin{align}
  \delta F_z&=\frac14\Big\langle\sum_{\sigma\nu\nu'}f_{\sigma\nu,\sigma\nu'}\,\big|\langle\sigma\nu\kv|\lambda_{z,\kv}\tau_y\sigma_z|\sigma\nu'\kv\rangle\big|^2\Big\rangle_\kv ,\qquad
  \delta F_\perp=\frac14\Big\langle\sum_{\sigma\nu\nu'}f_{\sigma\nu,\bar\sigma\nu'}\,\big|\langle\sigma\nu\kv|\lambda_{z,\kv}\tau_y\sigma_z|\bar\sigma\nu'\kv\rangle\big|^2\Big\rangle_\kv ,\notag\\
  \frac\alpha2N_0^2&=\delta F_\perp-\delta F_z .
  \label{eq:alpha}
\end{align}
Both changes are negative, $\delta F_z=-3.18\lambda^2$ and $\delta F_\perp=-0.84\lambda^2$.
The SOC lowers the energy more for $\N$ along $\zhat$, which is therefore the easy axis, and $\alpha=16.8\lambda^2$.

\textit{Stiffness $\kappa$.}
A spiral $\N=N_0\left[\sin(qx)\rhohat+\cos(qx)\zhat\right]$ at $\lambda=0$, where $\N$ has no preferred orientation, costs the free energy $\frac12\kappa N_0^2q^2$ per site, according to the first term of Eq.~\eqref{eq:Fwall}.
In a frame that rotates with $\N$ the spiral is uniform, with the exchange field $\mp\frac U2N_0\sigma_z$ on A and B (see, e.g., Ref.~\cite{Schrade2026Feb}).
Going back to the original frame turns the spin at a site at $x$ by the angle $qx$ about $\psihat$, from $\zhat$ towards $\rhohat$. An eigenstate of $\sigma_\psi=\psihat\cdot\bm\sigma$ with the eigenvalue $\pm1$ gets the phase $e^{\mp iqx/2}$.
A plane wave $e^{ik_xx}$ in the rotating frame therefore has the momentum $k_x-\frac q2\sigma_\psi$ in the original frame.
We evaluate the hopping Hamiltonian $\mathcal{H}_0(\kv)=\varepsilon_\kv\tau_0+t_{x,\kv}\tau_x+t_{z,\kv}\tau_z$, that is \maineq{1} at $\lambda=0$, at this momentum.
Expanding in $q$, the spiral becomes the uniform state with a small perturbation $V$,
\begin{equation}
  \mathcal{H}_0\big(\kv-\tfrac q2\sigma_\psi\hat{\mathbf{x}}\big)-\tfrac U2N_0\tau_z\sigma_z
  =\mathcal{H}+V ,\qquad V=-\frac q2\,\partial_{k_x}\mathcal{H}_0\,\sigma_\psi+\frac{q^2}{8}\,\partial_{k_x}^2\mathcal{H}_0+\mathcal{O}(q^3) ,
  \label{eq:gauge}
\end{equation}
where $\mathcal{H}=\mathcal{H}_0-\frac U2N_0\tau_z\sigma_z$ is the Hamiltonian of the uniform state, Eq.~\eqref{eq:Hsigma} at $\lambda=0$.
In Eq.~\eqref{eq:dF} the term of order $q^2$ enters at first order and the term linear in $q$ at second order.
The linear term contains $\sigma_\psi$, which flips the spin along $\zhat$, with $|\langle\bar\sigma|\sigma_\psi|\sigma\rangle|=1$. Dividing by the two sites and by $\frac12q^2$ gives
\begin{equation}
  \kappa N_0^2=\frac18\Big\langle\sum_{\sigma\nu}f(E_{\sigma\nu})\,\big\langle\sigma\nu\kv\big|\partial_{k_x}^2\mathcal{H}_0\big|\sigma\nu\kv\big\rangle
  +\sum_{\sigma\nu\nu'}f_{\sigma\nu,\bar\sigma\nu'}\,\big|\langle\sigma\nu\kv|\partial_{k_x}\mathcal{H}_0\,\sigma_\psi|\bar\sigma\nu'\kv\rangle\big|^2\Big\rangle_\kv .
  \label{eq:kappa}
\end{equation}
The two terms are $0.0560$ and $-0.0337$. Together they give $\kappa N_0^2=0.0223$ and $\kappa=0.0798$.
With $\alpha$ this gives $\xi\lambda=0.0690$.

\textit{The product $\gamma_\parallel\chi_\parallel$.}
The spiral along $x$ of the last paragraphs gives $\gamma_\parallel\chi_\parallel$ as well.
The term with $\gamma_p$ in Eq.~\eqref{eq:Fwall} contains a product of two first derivatives of $\N$.
In the worked example, $\N$ had only a small modulation $\delta\N$ perpendicular to $N_0\zhat$, so these derivatives are proportional to $\delta\N$, and $\gamma_p$ drops out at first order.
In the spiral, however, the whole vector $\N$ turns. The derivatives are then proportional to $N_0$, and $\gamma_p$ contributes together with $\gamma_1$.
With the source $\mathbf{S}=-\gamma_\parallel q^2\N$, Eq.~\eqref{eq:response} predicts a moment along $\N$,
\begin{equation}
  \M=\gamma_\parallel\chi_\parallel q^2\N ,\qquad \gamma_\parallel=\gamma_1-\gamma_pN_0^2 .
  \label{eq:spiral}
\end{equation}
In the rotating frame $\N$ points along $\zhat$ everywhere, and the spiral enters only through the perturbation $V$ of Eq.~\eqref{eq:gauge}.
The moment along $\N$ is then a uniform $M_z=\gamma_\parallel\chi_\parallel q^2N_0$.

For $\alpha$ and $\kappa$ we could keep the mean field fixed, since the free energy is stationary. The moment $M_z$ changes with the mean field already at order $q^2$, so here we need the feedback.
As for the field along $\N$, it couples $M_z$ to the staggered density $n_s$ [Eq.~\eqref{eq:fbpar}], and to no other mean field. We therefore first need the bare response of both to the spiral, $M_z^{(0)}$ and $n_s^{(0)}$.
We write them as $\delta O^{(0)}$, with $O=\sigma_z$ for $M_z^{(0)}$ and $O=\tau_z$ for $n_s^{(0)}$. Inserting $V$ into Eq.~\eqref{eq:dO} and dividing by the two sites gives
\begin{equation}
  \begin{aligned}
  \delta O^{(0)}=q^2\Big\langle&\frac1{16}\sum_{\sigma\nu\nu'}f_{\sigma\nu,\sigma\nu'}\,\langle\sigma\nu\kv|O|\sigma\nu'\kv\rangle\langle\sigma\nu'\kv|\partial_{k_x}^2\mathcal{H}_0|\sigma\nu\kv\rangle\\
  &+\frac18\sum_{\sigma\nu\nu'\nu''}f_{\sigma\nu,\sigma\nu',\bar\sigma\nu''}\,\langle\sigma\nu\kv|O|\sigma\nu'\kv\rangle\langle\sigma\nu'\kv|\partial_{k_x}\mathcal{H}_0\,\sigma_\psi|\bar\sigma\nu''\kv\rangle\langle\bar\sigma\nu''\kv|\partial_{k_x}\mathcal{H}_0\,\sigma_\psi|\sigma\nu\kv\rangle\Big\rangle_\kv .
  \end{aligned}
  \label{eq:sO}
\end{equation}
The term of order $q^2$ enters at first order and the linear term at second order. The linear term flips the spin, hence $\bar\sigma=-\sigma$ in the second sum.
For the feedback we replace $\chi^0_{zz}h$ and $\chi^0_{zs}h$ in Eq.~\eqref{eq:fbpar} by $M_z^{(0)}$ and $n_s^{(0)}$. Solving the two equations as before and comparing with $M_z=\gamma_\parallel\chi_\parallel q^2N_0$ gives
\begin{equation}
  \gamma_\parallel\chi_\parallel=\frac{M_z}{q^2N_0}=\frac{1}{q^2N_0}\,\frac{1}{1-\tfrac U2\tilde\chi}\left[M_z^{(0)}-\frac{\tfrac U2\chi^0_{zs}}{1+\tfrac U2\chi^0_{ss}}\,n_s^{(0)}\right] ,
  \label{eq:gpar}
\end{equation}
with $\tilde\chi$ of Eq.~\eqref{eq:chitilde}.
Evaluating Eq.~\eqref{eq:sO} gives $M_z^{(0)}=0.00217\,q^2$ and $n_s^{(0)}=-0.0248\,q^2$, and with these we find $\gamma_\parallel\chi_\parallel=0.00622$. Dividing by $\chi_\parallel=0.1923$ gives $\gamma_\parallel=0.0324$.
It lies within $0.3\,\%$ of $\gamma_1$, so $\gamma_p=4\times10^{-4}$ is close to zero at these parameters (Sec.~\ref{sec:parameters}).

\textit{The coupling $c_p$.}
Like $\gamma_p$, the coupling $c_p$ appears in Eq.~\eqref{eq:Fwall} with a product of two first derivatives of $\N$, so we again use a spiral as probe state.
We take the spiral along the diagonal, $\N=N_0\left[\sin(\qv\cdot\rv)\rhohat+\cos(\qv\cdot\rv)\zhat\right]$ with $\qv=q(1,1)/\sqrt2$.
There $D_1\N=0$, $D_2\N=-q^2\N$ and $2\partial_x\N\cdot\partial_y\N=q^2N_0^2$, so only $c_1$ and $c_p$ contribute. Their source is $\mathbf{S}=q^2(c_1-c_pN_0^2)\N\times\zhat$. With $\N\times\zhat=-N_0\sin(\qv\cdot\rv)\psihat$, Eq.~\eqref{eq:response} predicts a moment along $\psihat$,
\begin{equation}
  M_\psi=\chi_\perp\left(c_1-c_pN_0^2\right)q^2N_0\sin(\qv\cdot\rv) .
  \label{eq:Mpsi}
\end{equation}
With $c_1$ known from the modulation, this moment gives $c_p$.

This moment is of first order in the SOC and of second order in $q$. Starting from the uniform state, both the spiral and the SOC are perturbations, and this requires perturbation theory of third order.
We therefore start from the exact states of the spiral at $\lambda=0$. Only the SOC is then a perturbation, and first order is sufficient.
With SOC, spin and real space are no longer decoupled, and the rotating frame has no advantage, so we stay in the original frame. We quantize the spin along $\psihat$, about which $\N$ turns, with the states $|{\pm}\rangle$ of $\sigma_\psi=\pm1$.
In this basis the exchange field of the spiral contains $\cos(\qv\cdot\rv)\,\zhat\cdot\bm\sigma+\sin(\qv\cdot\rv)\,\rhohat\cdot\bm\sigma=e^{i\qv\cdot\rv}|{-}\rangle\langle{+}|+\mathrm{h.c.}$, with the phases of $|{\pm}\rangle$ chosen such that $\langle{-}|\sigma_z|{+}\rangle=1$.
The spiral thus mixes $(\kv,+)$ only with $(\kv+\qv,-)$, and for each such pair the Hamiltonian at $\lambda=0$ is the $4\times4$ block
\begin{equation}
  \mathcal{H}_\qv(\kv)=\begin{pmatrix} \mathcal{H}_0(\kv) & -\frac U2N_0\tau_z\\ -\frac U2N_0\tau_z & \mathcal{H}_0(\kv+\qv)\end{pmatrix} .
  \label{eq:spiralblock}
\end{equation}

The moment of Eq.~\eqref{eq:Mpsi} is a wave with wave vector $\qv$. We write it as $M_\psi=2\operatorname{Re}[M_\qv e^{i\qv\cdot\rv}]$ and calculate its amplitude $M_\qv$.
As in the worked example, $M_\qv$ is the expectation value of an operator $O$ that takes an electron from $\kv+\qv$ to $\kv$. The perturbation $V$ is now the SOC,
\begin{equation*}
  O=\sum_\kv|\kv\rangle\langle\kv+\qv|\,\sigma_\psi ,\qquad V=\sum_\kv|\kv\rangle\langle\kv|\,\lambda_{z,\kv}\tau_y\sigma_z .
\end{equation*}
$O$ connects states of the same spin in the basis of $\sigma_\psi$. The spiral provides the momentum $\qv$ for $O$, but it also flips the spin, so that $\langle O\rangle$ vanishes at $\lambda=0$. The SOC flips the spin back and thereby allows $M_\psi$ to couple to the spiral.

We insert $O$ and $V$ into the first term of Eq.~\eqref{eq:dO} and divide by the two sites, which gives the bare amplitude $M_\qv^{(0)}$. The induced moment adds its own exchange field. Since $M_\psi$ is perpendicular to $\N$ everywhere, the electrons respond to it as in Eq.~\eqref{eq:fbperp}. By symmetry, $M_\psi$ mixes with no other mean field, so this is the only feedback. Together,
\begin{equation}
  M_\qv=\frac{M_\qv^{(0)}}{1-\tfrac U2\chi^0_{MM}} ,\qquad
  M_\qv^{(0)}=\frac12\Big\langle\sum_{\ell\ell'}f_{\ell\ell'}\,\langle\ell|\sigma_\psi|\ell'\rangle\langle\ell'|\lambda_{z,\kv+\qv}\tau_y\sigma_z|\ell\rangle\Big\rangle_\kv ,
  \label{eq:Mq}
\end{equation}
where $|\ell\rangle$ are the four eigenstates of $\mathcal{H}_\qv(\kv)$ and $|\ell'\rangle$ those of $\mathcal{H}_\qv(\kv+\qv)$. The SOC acts only at $\kv+\qv$, the momentum that both blocks contain.
We take $\chi^0_{MM}$ of the uniform state, since its change in the spiral affects $M_\qv$ only at order $q^4$.

Written out, the moment is $M_\psi=2\operatorname{Re}(M_\qv)\cos(\qv\cdot\rv)-2\operatorname{Im}(M_\qv)\sin(\qv\cdot\rv)$.
Inversion combined with a rotation of the spins by $\pi$ about $\zhat$ leaves the spiral unchanged and takes $M_\psi(\rv)$ to $-M_\psi(-\rv)$. $M_\psi$ is therefore odd in $\rv$, and the cosine vanishes.
Comparing the sine with the prediction of GL theory, Eq.~\eqref{eq:Mpsi}, gives $\chi_\perp(c_1-c_pN_0^2)q^2N_0=-2\operatorname{Im}M_\qv$.
We write Eq.~\eqref{eq:Mq} with Green's functions, expand it to order $q^2$ and subtract the resulting $\chi_\perp(c_1-c_pN_0^2)$ from $\chi_\perp c_1$, with $c_1$ of Eq.~\eqref{eq:g1c1}. This gives
\begin{equation}
  \chi_\perp c_pN_0^2=\frac{U}{1-\tfrac U2\chi^0_{MM}}\,\frac1\beta\sum_{i\omega_n}\Big\langle\lambda_{z,\kv}t_{x,\kv}\Big[\frac{6\left(\tfrac U2N_0\right)^2\det(\partial\mathcal{H}_0)}{(\mathcal{D}_\uparrow\mathcal{D}_\downarrow)^2}
  +\frac{\left(\mathcal{D}_\uparrow\,\partial\mathcal{D}_\downarrow-\mathcal{D}_\downarrow\,\partial\mathcal{D}_\uparrow\right)^2}{2\left(\mathcal{D}_\uparrow\mathcal{D}_\downarrow\right)^3}\Big]\Big\rangle_\kv .
  \label{eq:cp}
\end{equation}
Here $\mathcal{D}_\sigma$ are the determinants of Eq.~\eqref{eq:chiMNexplicit} at $\lambda=0$, $\partial=(\partial_{k_x}+\partial_{k_y})/\sqrt2$ is the derivative along the diagonal, and $\det(\partial\mathcal{H}_0)=(\partial\varepsilon_\kv)^2-(\partial t_{x,\kv})^2-(\partial t_{z,\kv})^2$.
At our parameters $\chi_\perp c_pN_0^2=0.626\lambda$ and $c_p=1.78\lambda$.

\textit{Checks.}
Exact diagonalization of the probe states at small $q$ and $\lambda$ gives the same $\kappa$, $\alpha$, $\gamma_\parallel\chi_\parallel$ and $c_p$.
A self-consistent calculation of the uniform state at $\lambda=0.0045$ reproduces $\chi_\perp$, $\chi_\parallel$ and $\alpha$ within $0.1\,\%$.
The mean-field walls of Sec.~\ref{sec:checks} test the products of Table~\ref{tab:couplings} independently.

\begin{table}[htb]
  \caption{Coefficients of Eq.~\eqref{eq:Fwall}, their products with the susceptibilities, and the width $\xi$ of the wall, from the uniform state at $U=2$, $n=0.96$ and $T=0.05$ with $N_0=0.5284$, at leading order in $\lambda$ on a grid of $240\times240$ momenta.
  Second line: the probe that gives each value. Third line: the equation used to compute the value given.
  Units: $\kappa$ in eV times lattice constants squared, $\alpha/\lambda^2$, $\chi_\perp$ and $\chi_\parallel$ in eV$^{-1}$, $\xi\lambda$ in eV times lattice constants, $\gamma_1\chi_\perp$ and $\gamma_\parallel\chi_\parallel$ in lattice constants squared, $\chi_\perp c_1/\lambda$ and $\chi_\perp c_pN_0^2/\lambda$ in lattice constants squared per eV.}
  \label{tab:couplings}
  \begin{ruledtabular}
  \begin{tabular}{ccccccccc}
  $\kappa$ & $\alpha/\lambda^2$ & $\xi\lambda$ & $\chi_\perp$ & $\chi_\parallel$ & $\gamma_1\chi_\perp$ & $\gamma_\parallel\chi_\parallel$ & $\chi_\perp c_1/\lambda$ & $\chi_\perp c_pN_0^2/\lambda$ \\
  \hline
  0.0798 & 16.77 & 0.0690 & 1.257 & 0.1923 & 0.0408 & 0.00622 & $-0.760$ & 0.626 \\
  spiral & SOC & & field & field & modulation & spiral & modulation & diagonal spiral \\
  Eq.~\eqref{eq:kappa} & Eq.~\eqref{eq:alpha} & $\sqrt{\kappa/\alpha}$ & Eq.~\eqref{eq:fbperp} & Eq.~\eqref{eq:chipar} & Eq.~\eqref{eq:g1c1} & Eq.~\eqref{eq:gpar} & Eq.~\eqref{eq:g1c1} & Eq.~\eqref{eq:cp} \\
  \end{tabular}
  \end{ruledtabular}
\end{table}

\section{Comparison with the mean-field walls}
\label{sec:checks}

In Sec.~\ref{sec:couplings} we computed the coefficients of Eq.~\eqref{eq:Fwall} from the uniform state and slowly varying probe states.
With them, Eqs.~(4) and (7) to (10) of the main text predict the width, the magnetization and the net moment of a wall for every $\lambda$.
In this section we compare these predictions with the self-consistent walls of Sec.~\ref{sec:model} at all thirteen values of $\lambda$.
For walls with $\xi\geq4$ that are contained in the slab, the widths agree within $0.5\,\%$ and the net moments within $6\,\%$. Towards strong SOC, the walls become narrower, and lattice effects become more pronounced. GL theory assumes a continuous medium and does not capture these.

\subsection{Profiles, width and net moments}
\begin{figure}[htb]
  \centering
  \includegraphics[width=\linewidth]{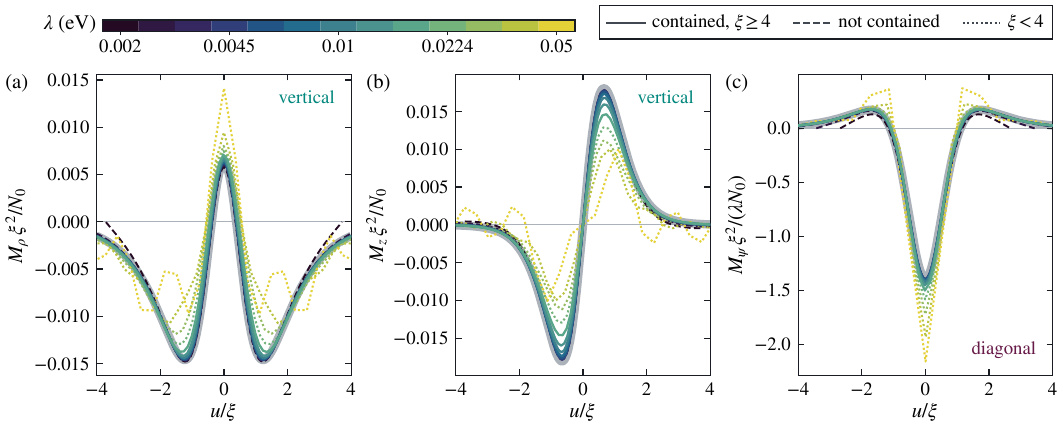}
  \caption{Magnetization of the mean-field walls for all thirteen values of $\lambda$ (colors), rescaled with the fitted $\xi$ and the $N_0$ of each wall, (a) $M_\rho$ and (b) $M_z$ at the vertical wall and (c) $M_\psi$ at the diagonal wall. Broad gray lines: Eqs.~(7) and (9) of the main text with the coefficients of Table~\ref{tab:couplings}, which give one curve per panel. Solid lines: walls contained in the slab (Sec.~\ref{sec:model}) with $\xi\geq4$. Dashed lines: the three widest walls, which are not fully contained in the slab. Dotted lines: walls with $\xi<4$.}
  \label{fig:collapse}
\end{figure}

Figure~\ref{fig:collapse} shows the normalized magnetization of all walls, i.e.\ divided by $N_0/\xi^2$ for $M_\rho$ and $M_z$ and by $\lambda N_0/\xi^2$ for $M_\psi$. GL theory then predicts a single curve in each panel (gray).
The solid lines, the walls with $\xi\geq4$, approach it as the walls become wider.

\begin{figure}[htb]
  \centering
  \includegraphics[width=\linewidth]{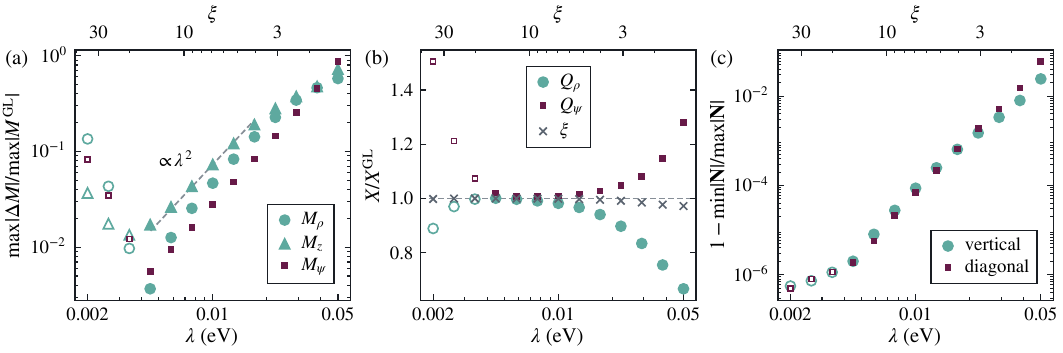}
  \caption{Mean-field walls compared with GL theory for the coefficients of Table~\ref{tab:couplings}. The upper axes give $\xi=0.0690/\lambda$. Open symbols: walls that are not fully contained in the slab (Sec.~\ref{sec:model}). (a) Largest difference $\Delta M=M-M^\mathrm{GL}$ between the mean-field magnetization and Eqs.~(7) and (9) of the main text, relative to the largest $|M^\mathrm{GL}|$ of the same component. The dashed line is $\propto\lambda^2$. (b) Ratio of the mean-field value $X$ to the prediction $X^\mathrm{GL}$, which is given by Eqs.~(8) and (10) of the main text for the net moments
  and by $\sqrt{\kappa/\alpha}$ for the width of the vertical wall. (c) Variation $1-\min|\N|/\max|\N|$ of the amplitude within a wall.}
  \label{fig:fits}
\end{figure}

Figure~\ref{fig:fits}(a) shows the relative error of the predicted profiles, i.e.\ the largest difference between the mean-field and the predicted magnetization of a wall, divided by the largest predicted $|M|$ of the same component.
For the walls contained in the slab (filled symbols) it grows approximately as $\lambda^2$ (dashed line) down to $\xi\approx4$. This is expected, since the terms left out of Eq.~\eqref{eq:Fwall} have two more gradients, each of order $1/\xi\propto\lambda$, or two more powers of $\lambda$.
Towards the smallest $\lambda$ (open symbols) the walls are not fully contained in the slab, and the error rises again.
At $\lambda=0.00765$, the value of Fig.~2 of the main text, the error is $2.5\,\%$ for $M_\rho$, $4.3\,\%$ for $M_z$ and $1.6\,\%$ for $M_\psi$.

Figure~\ref{fig:fits}(b) compares the width and the net moments per unit length, $Q=\int M\,du$, with GL theory.
Power-law fits for $\xi\geq6$ give the exponents quoted in the main text, $\xi\propto\lambda^{-1.00}$, $Q_\rho\propto\lambda^{0.98}$ and $Q_\psi\propto\lambda^{1.99}$.
For $\xi\geq4$ the energy of the walls, i.e.\ half the difference between the free energy of the slab, which contains two walls, and that of the uniform state, agrees with Eq.~\eqref{eq:Ewall} at both orientations as well.

\subsection{Range of the continuum description}
For the three smallest $\lambda$ the walls are $20$ to $34$ lattice constants wide, and the two walls of the slab are only $5$ to $13$ widths apart, so that their tails overlap.
These walls are not contained in the slab and are the open symbols in Fig.~\ref{fig:fits} and in Fig.~3 of the main text.

Towards larger $\lambda$ the wall narrows to the scale of the lattice.
 Below $\xi\approx4$ only a few rows of sites are left per width $\xi$, and the expansion in gradients no longer applies.
At the two largest $\lambda$, $\N$ at the vertical wall changes so quickly that it can no longer be separated cleanly from $\M$ (Sec.~\ref{sec:model}). This causes the oscillations of the dotted lines in Figs.~\ref{fig:collapse}(a) and (b).

\subsection{Amplitude of \texorpdfstring{$\N$}{N}}
The solution of Sec.~\ref{sec:walls} assumes a constant amplitude $|\N|=N_0$.
Figure~\ref{fig:fits}(c) shows by how much the amplitude varies within the mean-field walls.
The relative variation is below $10^{-3}$ for the walls with $\xi\geq4$.
For the narrowest walls, at $\lambda=0.05$, it reaches $2\,\%$ at the vertical and $6\,\%$ at the diagonal wall.
At even stronger SOC a wall whose amplitude vanishes at the center becomes favorable, as we show in Sec.~\ref{sec:amplitude}.

\section{Domain wall with a free amplitude}
\label{sec:amplitude}

The energy of the rotating wall, Eq.~\eqref{eq:Ewall}, grows linearly with $\lambda$, since the in-plane $\N$ at its center costs anisotropy energy.
A wall can avoid this cost if $\N$ stays along $\zhat$ and its amplitude passes through zero instead.
Such a wall is known as an Ising wall and carries no net moment. We call it the amplitude wall here, as opposed to the rotating wall, and compare the two in this section.
In the mean field the amplitude wall has the lower energy above $\lambda\approx0.061$, where both walls are about one lattice constant wide.

\subsection{Rotating wall and amplitude wall in GL theory}
To allow for a variable amplitude, we return to the Landau form of $\mathcal{F}_N$ in the End Matter of the main text and keep the terms with $\alpha_N$ and $\beta_N$.
For $\N=N_\rho\rhohat+N_z\zhat$ we write the anisotropy as $-\frac\alpha2N_z^2=\frac\alpha2N_\rho^2-\frac\alpha2|\N|^2$ and complete the square in $|\N|^2$. Up to a constant this gives
\begin{equation}
  \mathcal{F}_N=\frac{\kappa}{2}|\N'|^2+\frac{\alpha}{2}N_\rho^2+\frac{\beta_N}{4}\left(|\N|^2-N_0^2\right)^2 ,
  \label{eq:Fsoft}
\end{equation}
where $N_0^2=(\alpha-\alpha_N)/\beta_N$ is the square of the amplitude in the domains.
The Euler--Lagrange equations have two types of wall as solutions, which are known from ferromagnets near the Curie temperature~\cite{Bulaevskii_Temperature_1964}.
In the amplitude wall $\N$ stays along $\zhat$,
\begin{equation}
  N_z=N_0\tanh(u/w) ,\qquad N_\rho=0 ,\qquad w=\sqrt{\frac{2\kappa}{\beta_NN_0^2}} .
  \label{eq:ising}
\end{equation}
Inserting it into Eq.~\eqref{eq:Fsoft} and integrating gives the energy per unit length $E_\mathrm{amp}=4\kappa N_0^2/(3w)$.
The generalized rotating wall with a free amplitude
\begin{equation}
  N_z=N_0\tanh(u/\xi) ,\qquad N_\rho=\eta N_0\sech(u/\xi) ,\qquad \eta=\sqrt{1-\frac{w^2}{\xi^2}}
  \label{eq:soft}
\end{equation}
exists for $\xi>w$ and has the energy $E_\mathrm{rot}=(2\kappa N_0^2/\xi)\left[1-w^2/(3\xi^2)\right]$.
For $\xi\gg w$ we have $\eta\to1$, and it is the wall of \maineq{4} with constant amplitude.
The difference
\begin{equation}
  E_\mathrm{amp}-E_\mathrm{rot}=\frac{2\kappa N_0^2}{3w}\left(1-\frac w\xi\right)^2\left(2+\frac w\xi\right)
  \label{eq:Ediff}
\end{equation}
is positive, so the rotating wall has the lower energy wherever it exists.
As the SOC grows, $\xi$ decreases and with it the in-plane component $\eta N_0$ at the center. At $\xi=w$ it vanishes, and the rotating wall turns continuously into the amplitude wall. For $\xi<w$ only the amplitude wall remains.
The condition $\xi<w$ is met at strong SOC, where $\xi$ is small, or close to the ordering temperature, where $N_0\to0$ and $w$ becomes large~\cite{Baryakhtar_Magnetic_1984}.

\subsection{Mean-field walls at strong SOC}
\begin{figure}[htb]
  \centering
  \includegraphics[width=\linewidth]{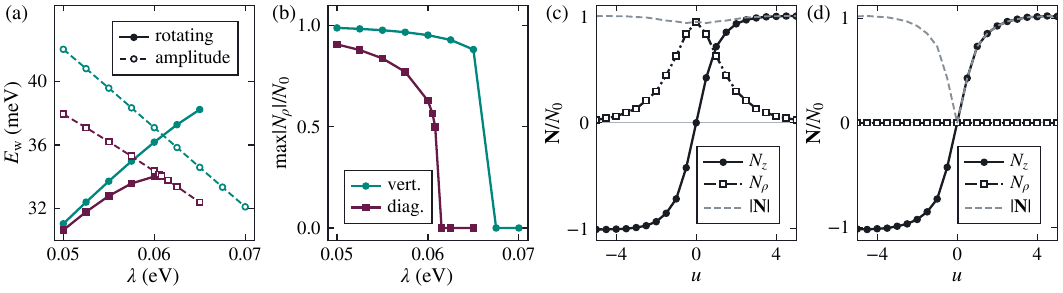}
  \caption{Rotating wall and amplitude wall in the mean field, for the parameters of the main text. (a) Energy per unit length of the rotating wall and of the amplitude wall for the vertical (vert.)\ and the diagonal (diag.)\ orientation, with the free energy counted per site. (b) Largest in-plane component of $\N$ on the rows of sites, in the wall that is reached from a rotating initial profile. It is zero where the iteration ends in the amplitude wall. The colors in (a) and (b) are the same. (c) The rotating wall and (d) the amplitude wall at $\phi=0$ and $\lambda=0.06$. Symbols are the staggered moments $(-1)^j\mathbf{m}_j$ at each site, along $\zhat$ (circles) and along $\rhohat$ (squares), and the dashed line is their length $|\N|$.}
  \label{fig:amplitude}
\end{figure}

Equation~\eqref{eq:Fsoft} is an expansion for small $|\N|$ and slow variations, while the walls considered here are far below the ordering temperature and about one lattice constant wide.
We therefore calculate both walls self-consistently for $\lambda$ between $0.05$ and $0.07$, compare their energies and test for which $\lambda$ the amplitude wall is stable against small in-plane moments.
A short slab is enough for such narrow walls, with $N_r=64$ for the vertical and $N_r=32$ for the diagonal wall.

The energy of the rotating wall increases with $\lambda$ [Fig.~\ref{fig:amplitude}(a)], while that of the amplitude wall decreases, since $N_0$ becomes smaller and the wall wider.
The two cross at $\lambda\approx0.061$ at both orientations, which is the value $\lambda\approx0.06$ of the main text.
Both walls are then about one lattice constant wide, $1.1$ at the vertical and $0.9$ at the diagonal wall, close to the GL condition $\xi=w$.

In GL theory the in-plane component goes to zero continuously.
In the mean field $|\N|$ stays close to $N_0$ almost up to the collapse, since the order is strong and Eq.~\eqref{eq:Fsoft} holds only for small $|\N|$.
In Eq.~\eqref{eq:Fsoft} the stiffness and the anisotropy energy are proportional to $|\N|^2$, so a smaller amplitude in the wall saves energy. The equation leaves out terms like $|\N|^2|\N'|^2$ and $|\N|^2N_\rho^2$, which are small only for small $|\N|$. For strong order they make both energies nearly independent of $|\N|$ close to $N_0$, and the wall gains little from a smaller amplitude.
At the vertical wall the in-plane component is still $0.94N_0$ where the energies cross, so the wall of lowest energy changes abruptly.
The amplitude wall becomes stable at $\lambda\approx0.05$, and the rotating wall is a solution up to $\lambda=0.065$ [Fig.~\ref{fig:amplitude}(b)]. Between these values both walls are locally stable solutions of the self-consistent equations, and Figs.~\ref{fig:amplitude}(c) and (d) show them at $\lambda=0.06$.

At the diagonal wall the in-plane component decreases to $0.50N_0$ before the energies cross. It then jumps as well, in a much narrower range of $\lambda$.

\subsection{Absence of a net moment}
The amplitude wall has no in-plane magnetization, at any orientation and at every order in $\lambda$.
A rotation of the spins about $\zhat$ is a symmetry of the model (Sec.~\ref{sec:model}) and leaves $\N=N_z\zhat$ unchanged.
The induced magnetization is then unchanged as well, which requires $M_\rho=M_\psi=0$.
The walls computed here are centered on a V or O site. Inversion about this site combined with time reversal maps the wall onto itself and takes $M_z(u)$ to $-M_z(-u)$. $M_z$ is therefore odd in $u$ and integrates to zero.
In the rotating wall the in-plane component $N_\rho$ breaks the rotation symmetry and allows the net moments $Q_\rho$ and $Q_\psi$.

\section{Dependence on parameters}
\label{sec:parameters}

\begin{figure}[htb]
  \centering
  \includegraphics[width=\linewidth]{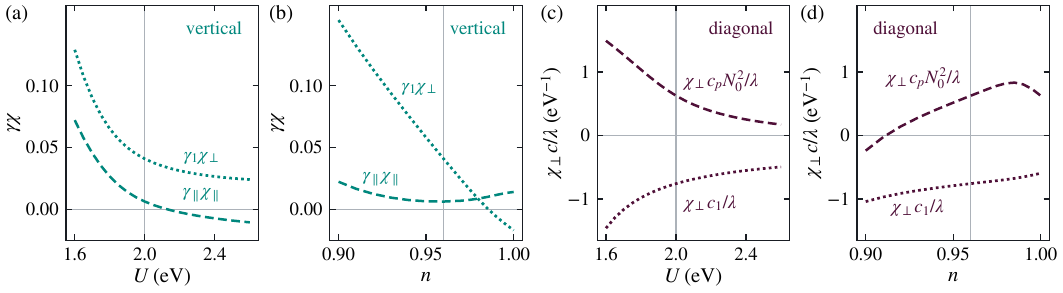}
  \caption{The four products of couplings and susceptibilities from the uniform state, (a, c) against the interaction $U$ at $n=0.96$ and (b, d) against the filling $n$ at $U=2$. (a, b) $\gamma_1\chi_\perp$ and $\gamma_\parallel\chi_\parallel$, which determine the vertical wall, in lattice constants squared. (c, d) $\chi_\perp c_1/\lambda$ and $\chi_\perp c_pN_0^2/\lambda$, which determine the diagonal wall, in lattice constants squared per eV and in the limit $\lambda\to0$. Vertical lines mark the parameters of the main text.}
  \label{fig:parameters}
\end{figure}

So far we have used one set of parameters.
By symmetry, the form of the magnetization, Eqs.~(7) to (10) of the main text, and the powers of $\lambda$ are the same for all parameters, but the size and the sign of the couplings are not fixed.
Figure~\ref{fig:parameters} shows how they change with the interaction $U$ and the filling $n$, calculated as in Sec.~\ref{sec:couplings} at the same temperature.
Over the whole range $\kappa$ and $\alpha$ stay positive, and $\zhat$ remains the easy axis.

With increasing $U$ the exchange splitting $UN_0$ grows. The coupling $c_1$ comes from virtual transitions across it and becomes weaker, and so do $\gamma_1$ and $c_p$ [Figs.~\ref{fig:parameters}(a) and (c)].
The net moment of the diagonal wall, $Q_\psi\propto-\chi_\perp c_p$, becomes smaller as well.
The net moment of the vertical wall, $Q_\rho\propto-(\gamma_1\chi_\perp-\gamma_\parallel\chi_\parallel)$, is set by the difference between the two curves in Fig.~\ref{fig:parameters}(a) and changes less.

The coupling $\gamma_p$ changes sign close to $U=2$. It is therefore small at the parameters of the main text (Sec.~\ref{sec:couplings}), where $Q_\rho$ is almost entirely due to $\chi_\perp-\chi_\parallel$ (Sec.~\ref{sec:walls}).
At other parameters it contributes to $Q_\rho$ as well.

The filling has a stronger effect, although $N_0$ changes little with it.
$Q_\psi$ changes sign at $n=0.91$, where $c_p$ does [Fig.~\ref{fig:parameters}(d)], and $Q_\rho$ at $n=0.98$, where $\gamma_1\chi_\perp=\gamma_\parallel\chi_\parallel$ [Fig.~\ref{fig:parameters}(b)].
At these fillings the wall still has a local magnetization, but no net moment to leading order in $\lambda$.
Doping can change the size of the net moment and even reverse it.
A vanishing net moment along certain directions is thus fine-tuned, and a finite net moment is expected in general.

We have seen that the gradient couplings are enabled by the hopping anisotropy $t_{z,\kv}$ and the SOC.
A shift by half a unit cell exchanges the two sublattices. It reverses $\N$, $t_{z,\kv}$ and $\lambda$, but not $\M$.
All four couplings multiply an odd number of factors $\N$, and they therefore change sign when $t_{z,\kv}$ and $\lambda$ are reversed together.
Without hopping anisotropy and SOC they vanish, as in a conventional antiferromagnet.
The nonrelativistic couplings $\gamma_1$ and $\gamma_p$ are even in $\lambda$ (End Matter) and therefore odd in $t_{z,\kv}$. They need the hopping anisotropy, and reversing $t_{z,\kv}$ reverses the magnetization of the vertical wall, as a rotation of the lattice by $90^\circ$ does.
The couplings $c_1$ and $c_p$ are odd in $\lambda$ and even in $t_{z,\kv}$. They need only the SOC, and reversing $t_{z,\kv}$ leaves the magnetization of the diagonal wall unchanged.
That $c_1$ and $c_p$ can be finite at $t_{z,\kv}\equiv 0$ does not mean that a conventional antiferromagnet has them. There, the symmetry that relates its two sublattices also forbids the SOC term $\lambda_{z,\kv}$ (Sec.~\ref{sec:couplings}).

\bibliography{AM_Lieb}